\documentclass[aps, prb, notitlepage, citeautoscript, superscriptaddress, eqsecnum, reprint]{revtex4-2}

\usepackage{xr}
\usepackage{amsmath}
\usepackage{amsthm}
\usepackage{amsfonts, amssymb,amsxtra}
\usepackage[]{graphicx}
\usepackage{grffile}
\usepackage{amsfonts}
\usepackage{framed}
\usepackage{bbm}
\usepackage{braket}
\usepackage{xcolor}
\usepackage{mathtools}
\usepackage{LatexCommands}
\usepackage{booktabs}
\usepackage{array}

\usepackage{tikz}
\usetikzlibrary{arrows.meta,calc}
\usepackage{float}
\usetikzlibrary{decorations.pathreplacing}
\definecolor{tealBorder}{HTML}{0B5394}
\definecolor{tealFill}{HTML}{DCEBFA}
\definecolor{tealText}{HTML}{083A66}
\definecolor{tealBar}{HTML}{2E75C4}
\definecolor{tealBarLight}{HTML}{7FB2E0}
\definecolor{coralBorder}{HTML}{993C1D}
\definecolor{coralFill}{HTML}{FAECE7}
\definecolor{coralText}{HTML}{712B13}
\definecolor{grayBorder}{HTML}{5F5E5A}
\definecolor{grayText}{HTML}{444441}
\definecolor{yellowBorder}{HTML}{B8860B}
\definecolor{yellowFill}{HTML}{FFF2B2}
\definecolor{yellowText}{HTML}{6B4E00}

\usepackage{xcolor}
\definecolor{pjz}{RGB}{0,102,204}

\tikzset{
  nbox/.style={draw=grayBorder, line width=0.4pt, rounded corners=2pt,
               align=center, inner xsep=8pt, inner ysep=6pt, font=\small},
  tbox/.style={nbox, draw=tealBorder, fill=tealFill, text=tealText},
  cbox/.style={nbox, draw=coralBorder, fill=coralFill, text=coralText},
  ybox/.style={nbox, draw=yellowBorder, fill=yellowFill, text=yellowText},
  flow/.style={-{Straight Barb[length=5pt]}, line width=0.5pt, draw=grayText},
  lab/.style={font=\scriptsize, text=grayText, inner sep=2pt},
}

\usepackage[colorlinks=true]{hyperref}
\hypersetup{
    unicode=false,          
    pdftoolbar=true,        
    pdfmenubar=true,        
    pdffitwindow=false,     
    pdfstartview={FitH},    
    pdftitle={},    
    pdfauthor={},     
    pdfsubject={},   
    pdfcreator={},   
    pdfproducer={}, 
    pdfkeywords={} {} {}, 
    pdfnewwindow=true,      
    colorlinks=true,       
    linkcolor=blue, 
    citecolor=blue,        
    filecolor=blue,      
    urlcolor=blue           
}

\begin{document}

\title{Projective Quantum Phase Estimation and Corresponding Fault Tolerant Cost
}

\author{Hussain Ali Razvi}
\affiliation{Department of Computer Science, University of Illinois Urbana-Champaign, Urbana, IL, USA}

\author{Vysakh Sajeevkumar}
\affiliation{Department of Photonics, Cochin University of Science and Technology, Kerala, India}

\author{I-Chi Chen}
\email{ichen@lanl.gov}
\affiliation{Los Alamos National Laboratory, Computing, Algorithms, and Inference Division, Los Alamos, NM, USA}

\author{Ivana Miháliková}
\email{ivana.mihalikova@vsb.cz}
\affiliation{IT4Innovations, VSB~-~Technical University of Ostrava, Ostrava, Czech Republic}
\affiliation{Institute of Physics, Slovak Academy of Sciences, Bratislava, Slovakia}
\affiliation{Matej Bel University, Bansk\'a Bystrica, Slovakia}

\begin{abstract}
In this work, we combine symmetry projection with quantum phase estimation (QPE) and its iterative version (IQPE) to estimate the ground-state energies of many-body systems. The projection algorithm was originally formulated for spin systems. Here, we extend it to fermionic systems, where both spin and charge degrees of freedom need to be considered. The extension includes modified spin filters and rotations as well as an additional particle-number projection. The resulting algorithm is formulated using both the Jordan-Wigner and Derby-Klassen encodings. For the antiferromagnetic Heisenberg model on a $2\times4$ lattice, the probability of obtaining the ground-state energy in QPE increases from $35.7\%$ to $89.3\%$ after successful projection. For the half-filled Fermi-Hubbard model on a $2\times2$ lattice, this probability increases from $13.6\%$ to $95.5\%$. A comparison of QPE and IQPE under depolarizing noise on the estimation register shows that both algorithms yield identical energy distributions when noise is restricted to the active estimation qubit, while IQPE avoids the additional noise accumulated by idle estimation qubits in standard QPE. We also estimate the physical-qubit requirements and execution times of projective QPE for both models on $6\times6$ lattices using surface-code and bivariate bicycle code architectures. The results show that not all parts of the circuit need to be executed in parallel. By combining serial symmetry projection and inverse quantum Fourier transform with parallel STAR-based controlled time evolution, the estimated number of physical qubits is reduced by approximately $71$-$84\%$ compared to the fully parallel STAR-based implementation, with execution times of a few seconds per accepted shot under the considered architectural assumptions.
\end{abstract}
\date{\today}

\maketitle

\section{Introduction}

\quad Estimating the ground-state energy of a many-body Hamiltonian is one of the most anticipated applications of quantum computers. The problem underlies the prediction of the properties of correlated materials, molecules, and nuclear systems, and it is believed to be intractable for classical methods in the highly correlated regime~\cite{Stanisic2022}. Since the dimension of the Hilbert space grows exponentially with the system size~\cite{Feynman1982,Lloyd1996}, exact diagonalization is restricted to relatively small systems~\cite{LeBlanc2015}. The standard quantum tool for this task is quantum phase estimation (QPE), which extracts the eigenphases of a unitary $U=e^{-iH\tau}$ and therefore the eigenvalues of $H$~\cite{kitaev1995quantummeasurementsabelianstabilizer,AbramsLloyd1999, AspuruGuzik2005,Cleve_1998,NielsenChuang2010}. QPE uses an $m$-qubit estimation register and an inverse quantum Fourier transform to decode the phase, at a cost of $2^m$ controlled applications of $U$ for $m$ bits of precision. Iterative QPE (IQPE) performs the same logical task with a single reusable ancilla, measurement, and classical feed-forward, which reduces the width of the circuit at the cost of additional sequential rounds~\cite{Dob_ek_2007,Corcoles2021}. Both variants reach the Heisenberg-limited scaling in precision, and both therefore rely on long coherent controlled time evolution. 

However, phase estimation returns an eigenvalue with a probability determined by the squared overlap between the input state and the corresponding eigenstate~\cite{LinTong2020,Lee2023}. Therefore, the quality of the initial state directly determines the number of repetitions, and thus the total cost, of the algorithm. For a generic trial state spread over many symmetry sectors, the ground-state overlap can be small, and the energy distribution returned by QPE is dominated by excited states. Preparing a state with large ground-state overlap is itself a hard problem, and it is often treated as a separate black box in resource estimates.

\begin{figure*}[t]
\centering
\resizebox{\textwidth}{!}{%
\begin{tikzpicture}[x=1cm, y=1cm]
\node[nbox] (init) at (0,0) {%
  \textbf{Initial state}\\[2pt]
  {\scriptsize $|\psi_0\rangle$ spreads over}\\
  {\scriptsize many sectors}};
\node[tbox] (sym) at (4.0,0) {%
  \textbf{Symmetry sector}\\[2pt]
  {\scriptsize $[H,P]=0$ (e.g.\ $J=0$)}\\
  {\scriptsize iterated $e^{-i \tau_n J_z}$ filters}\\
  {\scriptsize with post-selection}};
\node[ybox, minimum height=1.1cm] (qpe) at (8.0,0) {\textbf{QPE / IQPE}};
\node[nbox, minimum width=3.1cm, minimum height=2.4cm] (res) at (12.0,0) {};
\node[font=\small\bfseries, anchor=north] at ($(res.north)+(0,-0.12)$)
  {Energy estimate};
\coordinate (base) at ($(res.south west)+(0.35,0.55)$);
\draw[grayBorder, line width=0.4pt] (base) -- ++(2.4,0);
\fill[tealBar]      ($(base)+(0.15,0)$) rectangle ++(0.30,1.30);
\fill[tealBarLight] ($(base)+(0.75,0)$) rectangle ++(0.30,0.45);
\fill[tealBarLight] ($(base)+(1.30,0)$) rectangle ++(0.30,0.28);
\fill[tealBarLight] ($(base)+(1.85,0)$) rectangle ++(0.30,0.18);
\node[lab] at ($(base)+(0.30,-0.25)$) {$E_0$};
\draw[flow] (init.east) -- (sym.west);
\draw[flow] (sym.east) -- (qpe.west);
\draw[flow] (qpe.east) -- (res.west);
\end{tikzpicture}%
}
\caption{Workflow of the projective phase estimation approach considered
in this work. The initial state $|\psi_0\rangle$, which spreads over many
symmetry sectors, is projected onto the exact symmetry sector relevant to
the ground state (e.g.\ $J=0$), where $[H,P]=0$ and post-selected
projection suffices. The projected state is then used as the input to
QPE/IQPE under the full Hamiltonian $H$, which provides an estimate of
the ground-state energy $E_0$.}
\label{fig:workflow}
\end{figure*}
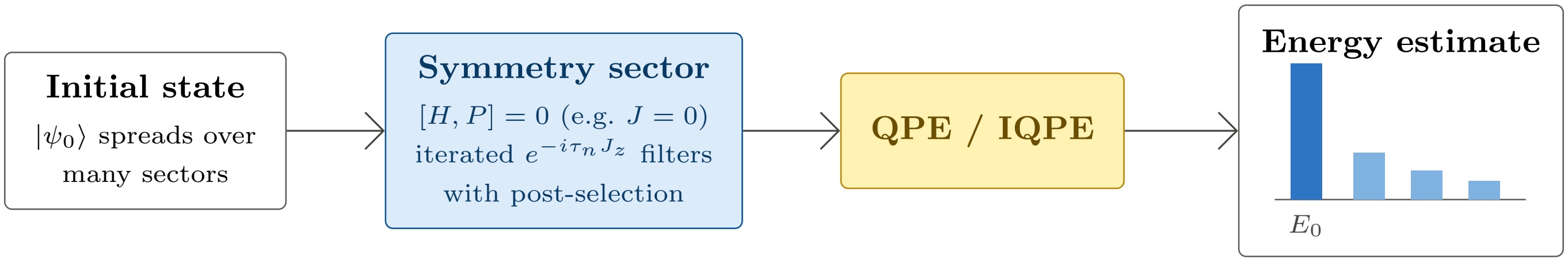

Different approaches have been proposed for the preparation of an initial state for QPE~\cite{Fomichev2024,Berry2025}, including adiabatic state preparation~\cite{AspuruGuzik2005} and variational quantum algorithms~\cite{Peruzzo2014,Cerezo2021,PelofskeEidenbenz2026}. In the former case, the required evolution time depends on the energy gap along the adiabatic path, while in the latter case, the preparation requires the optimization of a parametrized quantum circuit. This optimization can become computationally demanding with increasing system size~\cite{McClean2018,Larocca2025}. However, for many physical systems, some properties of the ground state are known in advance and can be used in the state preparation procedure. In particular, if the Hamiltonian conserves a physical quantity, its eigenstates can be classified according to the corresponding quantum numbers. While a simple initial state can contain contributions from several symmetry sectors, the ground state belongs to a specific sector. The contributions from the other sectors can therefore be removed before performing QPE, provided that the quantum numbers of the ground state are known~\cite{Khinevich2026}. 

Several methods have been proposed to prepare quantum states with well-defined symmetries using quantum circuits~\cite{Lowdin1955,BonetMonroig2018,Tsuchimochi2020,Lacroix2020, SiwachLacroix2021,RuizGuzman2023,PhysRevC.108.L031306,PhysRevC.110.064003}. In the previous work~\cite{Mihalikova2026}, authors studied the importance of symmetries in variational quantum algorithms and showed that the convergence of the variational optimization can be substantially improved by restricting the state to the symmetry sector of the desired eigenstate. In particular, they used the projection algorithm~\cite{PhysRevC.108.L031306,PhysRevC.110.064003} to prepare an initial state with well-defined total spin before the variational optimization. 

In this work, we combine the projection algorithm directly with QPE and its iterative version (IQPE)~\cite{Dob_ek_2007}, without performing a variational optimization. The overall procedure is illustrated in Fig.~\ref{fig:workflow}. The projection removes the contributions from the unwanted symmetry sectors using time evolution under the conserved quantities together with ancilla qubits and postselection. The resulting state does not necessarily correspond to the ground state, since the target symmetry sector also contains excited states. However, its overlap with the ground state can be increased. The projection does not increase the overall probability of obtaining the ground state in the ideal limit. Instead, it allows us to reject the runs that cannot lead to the ground state before performing phase estimation. Since the controlled time evolution under the full Hamiltonian can be more computationally demanding than the symmetry projection, rejecting unsuccessful runs before QPE may reduce the overall computational cost. The reduction depends on both the success probability and the cost of the projection. 

We first consider the antiferromagnetic Heisenberg model on bipartite lattices, for which the ground state belongs to the total spin $J=0$ sector~\cite{Marshall1955,LiebMattis1962}. We then extend the projection algorithm to fermionic systems using the Fermi-Hubbard model~\cite{Hubbard1963}. Unlike the Heisenberg model, the Fermi-Hubbard model contains both spin and charge degrees of freedom. Therefore, the spin projection must be reformulated and, depending on the choice of the initial state, an additional projection onto a fixed particle number is required. The projection algorithm is formulated using both the Jordan-Wigner transformation~\cite{JordanWigner1928} and the compact fermionic encoding of Derby et al.~\cite{Derby2021,Algaba2024,Nigmatullin2025}, which allows local Hamiltonian terms on two-dimensional lattices to be represented by Pauli operators of constant weight. 

For both models, we study the effect of the projection on the ground state fidelity and compare the results obtained using QPE and IQPE before and after the projection. We also compare QPE and IQPE under depolarizing noise applied to the estimation register. 

Finally, we estimate the physical-qubit requirements and execution times of projective phase estimation for the Heisenberg and Fermi-Hubbard models on fault-tolerant quantum computers~\cite{Kivlichan2020,campbell2022early,yoshioka2024hunting}. We consider both surface-code~\cite{Fowler2012,Horsman_2012,google2025below} and bivariate bicycle (BB)-code architectures~\cite{bravyi2024high,yoder2025tourgrossmodularquantum} and compare different implementations of the controlled time evolution. In particular, we investigate the trade-off between the number of physical qubits and the execution time for serial and parallel implementations~\cite{Litinski2019}. We also consider STAR-based rotations~\cite{akahoshi2024partially,akahoshi2025compilation, toshio2025practical,Ismail2026,ismail2026fastparallelhighratestar} as an alternative to Clifford+$T$ synthesis~\cite{ross2016optimal} in the early fault-tolerant regime.


    

\section{Methodology}

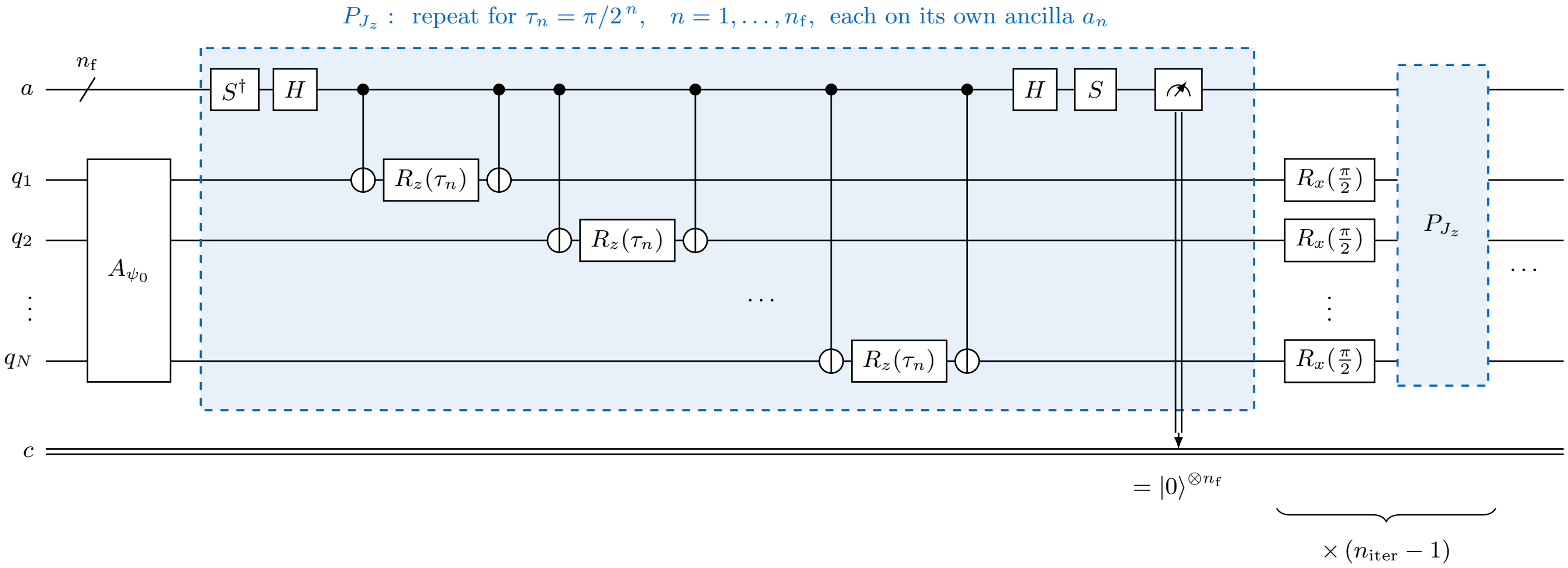
\begin{figure*}[t]
\centering
\resizebox{\textwidth}{!}{
\begin{tikzpicture}[x=1cm,y=1cm,
  gate/.style={draw, fill=white, minimum height=0.55cm, minimum width=0.55cm,
               inner xsep=4pt, line width=0.6pt},
  wire/.style={line width=0.6pt},
  ctrl/.style={circle, fill=black, inner sep=0pt, minimum size=4.5pt},
  targ/.style={circle, draw, fill=white, inner sep=0pt, minimum size=9pt,
               line width=0.6pt},
  every node/.style={font=\small}]
\def\ra{4.4}
\def\rA{3.2}
\def\rB{2.4}
\def\rD{1.6}
\def\rN{0.8}
\def\rc{-0.4}
\def\xq{20.1}
\def\xm{18.9}
\fill[pjz!9] (2.05,\ra+0.55) rectangle (16.0,0.15);
\draw[wire] (0,\ra) -- (\xq,\ra);
\foreach \y in {\rA,\rB,\rN}
  \draw[wire] (0,\y) -- (\xq,\y);
\draw[wire] (0,\rc+0.035) -- (\xq,\rc+0.035);
\draw[wire] (0,\rc-0.035) -- (\xq,\rc-0.035);
\draw[wire] (0.45,\ra-0.16) -- (0.65,\ra+0.16);
\node[anchor=south, font=\footnotesize] at (0.55,\ra+0.14)
  {$n_{\mathrm{f}}$};
\node[anchor=east] at (-0.05,\ra) {$a$};
\node[anchor=east] at (-0.05,\rA) {$q_1$};
\node[anchor=east] at (-0.05,\rB) {$q_2$};
\node[anchor=east] at (-0.05,\rD) {$\vdots$};
\node[anchor=east] at (-0.05,\rN) {$q_N$};
\node[anchor=east] at (-0.05,\rc) {$c$};
\node[gate, minimum height=2.95cm, minimum width=1.1cm] at (1.1,2.0)
  {$A_{\psi_0}$};
\node[gate] at (2.5,\ra) {$S^{\dagger}$};
\node[gate] at (3.3,\ra) {$H$};
\draw[wire] (4.2,\ra) -- (4.2,\rA);
\node[ctrl] at (4.2,\ra) {};
\node[targ] at (4.2,\rA) {};
\draw[wire] (4.2,\rA-0.16) -- (4.2,\rA+0.16);
\node[gate] at (5.1,\rA) {$R_z(\tau_n)$};
\draw[wire] (6.0,\ra) -- (6.0,\rA);
\node[ctrl] at (6.0,\ra) {};
\node[targ] at (6.0,\rA) {};
\draw[wire] (6.0,\rA-0.16) -- (6.0,\rA+0.16);
\draw[wire] (6.8,\ra) -- (6.8,\rB);
\node[ctrl] at (6.8,\ra) {};
\node[targ] at (6.8,\rB) {};
\draw[wire] (6.8,\rB-0.16) -- (6.8,\rB+0.16);
\node[gate] at (7.7,\rB) {$R_z(\tau_n)$};
\draw[wire] (8.6,\ra) -- (8.6,\rB);
\node[ctrl] at (8.6,\ra) {};
\node[targ] at (8.6,\rB) {};
\draw[wire] (8.6,\rB-0.16) -- (8.6,\rB+0.16);
\node at (9.5,\rD) {$\cdots$};
\draw[wire] (10.4,\ra) -- (10.4,\rN);
\node[ctrl] at (10.4,\ra) {};
\node[targ] at (10.4,\rN) {};
\draw[wire] (10.4,\rN-0.16) -- (10.4,\rN+0.16);
\node[gate] at (11.3,\rN) {$R_z(\tau_n)$};
\draw[wire] (12.2,\ra) -- (12.2,\rN);
\node[ctrl] at (12.2,\ra) {};
\node[targ] at (12.2,\rN) {};
\draw[wire] (12.2,\rN-0.16) -- (12.2,\rN+0.16);
\node[gate] at (13.1,\ra) {$H$};
\node[gate] at (13.9,\ra) {$S$};
\draw[dashed, line width=0.8pt, pjz]
  (2.05,\ra+0.55) rectangle (16.0,0.15);
\node[anchor=south, font=\small, pjz] at (9.0,\ra+0.68)
  {$P_{J_z}$\;:\; repeat for $\tau_n=\pi/2^{\,n}$,\quad
   $n=1,\dots,n_{\mathrm{f}}$,\; each on its own ancilla $a_n$};
\node[gate, minimum width=0.62cm] at (15.0,\ra) {};
\draw[line width=0.5pt] (14.85,\ra-0.09) arc (180:0:0.15);
\draw[line width=0.5pt,-latex] (14.95,\ra-0.09) -- (15.11,\ra+0.11);
\draw[wire] (14.96,\ra-0.30) -- (14.96,\rc+0.25);
\draw[wire] (15.04,\ra-0.30) -- (15.04,\rc+0.25);
\draw[wire,-latex] (15.0,\rc+0.25) -- (15.0,\rc+0.03);
\node[anchor=north, font=\small] at (15.0,\rc-0.16)
  {$=\ket{0}^{\otimes n_{\mathrm{f}}}$};
\node[gate] at (17.0,\rA) {$R_x(\tfrac{\pi}{2})$};
\node[gate] at (17.0,\rB) {$R_x(\tfrac{\pi}{2})$};
\node[gate] at (17.0,\rN) {$R_x(\tfrac{\pi}{2})$};
\node at (17.0,\rD) {$\vdots$};
\node[draw=pjz, dashed, line width=0.8pt, fill=pjz!9,
      minimum height=4.25cm, minimum width=1.2cm, inner xsep=4pt]
      at (18.5,2.6) {$P_{J_z}$};
\node at (19.6,2.0) {$\cdots$};
\draw[decorate, decoration={brace, amplitude=5pt, mirror}, line width=0.5pt]
  (16.3,-1.15) -- (19.2,-1.15);
\node[anchor=north, font=\small] at (17.75,-1.45)
  {$\times\,(n_{\mathrm{iter}}-1)$};
\end{tikzpicture}
}
\caption{Circuit for the spin projection algorithm on $N$ sites for the Heisenberg model. $A_{\psi_0}$ prepares the initial state, followed by the $P_{J_z}$ projection using evolution times $\tau_n=\pi/2^n$, each implemented with one ancilla qubit. Runs are kept only when all ancillas are measured in $\ket{0}$. The $R_x(\pi/2)$ rotations redistribute the remaining $J>0$, $M=0$ components to $|M|>0$, after which the $P_{J_z}$ projection is repeated. The block of rotations and projection is applied $n_{\mathrm{iter}}-1$ times.}
\label{fig:projection_circuit}
\end{figure*}

Figure~\ref{fig:workflow} summarizes the projective phase estimation procedure used in this work. The method consists of two steps. First, a simple reference state is prepared, such as a superposition of N\'eel states or a product state. This state is easy to prepare, but it can contain contributions from several symmetry sectors, while the ground state belongs to a sector that is known in advance. For the models considered here, the Hamiltonian conserves the total spin $J^2$ and, for fermionic systems, the particle number $N_e$. The ground state lies in the $J=0$ sector and, for the Fermi-Hubbard model, at half filling $N_e=N$, where $N_e$ is the number of electrons and $N$ the number of lattice sites~\cite{LiebMattis1962,Lieb1989}. The projection removes the components outside the target sector using controlled evolution under the conserved quantities and ancilla qubits. Only the runs in which all ancillas are measured in $\ket{0}$ are kept. The projected state is then used as the input for QPE or IQPE. The projection removes only the other symmetry sectors, so excited states with the same quantum numbers as the ground state remain in the projected state.

The projection algorithm is introduced in Sec.~\ref{sec:projection} for spin models, where it is used to isolate the $J=0$ sector of the Heisenberg model. The extension to fermionic systems is described in Sec.~\ref{sec:projection_fh} for the Fermi-Hubbard model, first using the Jordan-Wigner encoding and then the Derby-Klassen encoding, which is more suitable for two-dimensional lattices.

\subsection{Projection algorithm}
\label{sec:projection}

\quad The projection algorithm~\cite{PhysRevC.108.L031306, PhysRevC.110.064003} is used to prepare a quantum state with well-defined symmetry, specifically with total spin $J = 0$. The initial state typically contains a superposition of components with different values of total spin $J$ and magnetic quantum number $M$. The goal of the algorithm is to iteratively remove all unwanted contributions and isolate the $J = 0, M = 0$ component.

The procedure starts with a projection onto $J_z$, in a basis where this operator is diagonal. In this step, all components with $M \neq 0$ are removed. The projection is implemented using unitary evolution of the form $\exp(-i \tau J_z)$, together with ancilla qubits and measurements. The evolution of the state under $J_z$ can be written as

\begin{equation}
\ket{\psi(\tau_n)}= e^{-i \tau_n J_z \otimes Y_a} \, \ket{\psi} \otimes \ket{0}_a.
\label{eq:jz}
\end{equation}

Only outcomes corresponding to a successful projection are kept. However, this step does not fully isolate the desired state, since components with $J > 0$ and $M = 0$ remain unchanged. To remove these contributions, a rotation $R_x(\pi/2)$ is applied to all system qubits. These rotations redistribute the amplitudes of the state, transforming components with $J > 0$ and $M = 0$ into states with $J > 0$ and $|M| > 0$. After this transformation, the projection onto $J_z$ is applied again. Since the unwanted components now have nonzero $M$, they are partially removed in this step. Formally, a similar transformation can be written using $J_x$

\begin{equation}
\ket{\psi(\tau_n)} = e^{-i \tau_n J_x \otimes Y_a} \, \ket{\psi} \otimes \ket{0}_a.
\label{eq:jx}
\end{equation}

In practice it is implemented via basis rotations followed by the same projection onto $J_z$. The procedure then continues by alternating between projections onto $J_z$ and rotations. With each iteration, more unwanted components are removed, and the state gradually converges to the desired subspace. The filtering process is controlled by a sequence of evolution times

\begin{equation}
\tau_n = \frac{\pi}{2^n}, \qquad n = 1,2,3,\dots , n_{\mathrm{f}}
\end{equation}

Each value of $\tau_n$ removes a specific subset of magnetic quantum numbers $M$, starting with odd values and gradually eliminating smaller subsets, until only $M = 0$ remains. Since $|M| \le N/2$, this requires $n_{\mathrm{f}} = \lfloor \log_2 (N/2) \rfloor + 1$ steps. After several iterations, only the $J = 0, M = 0$ component survives. The resulting state has the correct symmetry and can be used as an accurate initial state for further quantum simulations, particularly in systems where the ground state is expected to lie in the $J = 0$ subspace.

\subsection{Extension to fermionic models: the~Fermi-Hubbard case}
\label{sec:projection_fh}

\begin{figure*}[t]
\centering
\resizebox{\textwidth}{!}{%
\begin{tikzpicture}[x=1cm,y=1cm,
  gate/.style={draw, fill=white, minimum height=0.55cm, minimum width=0.55cm,
               inner xsep=4pt, line width=0.6pt},
  wire/.style={line width=0.6pt},
  ctrl/.style={circle, fill=black, inner sep=0pt, minimum size=4.5pt},
  targ/.style={circle, draw, fill=white, inner sep=0pt, minimum size=9pt,
               line width=0.6pt,
               path picture={\draw[line width=0.6pt]
                 (path picture bounding box.north) --
                 (path picture bounding box.south)
                 (path picture bounding box.west) --
                 (path picture bounding box.east);}},
  every node/.style={font=\small}]
\def\ra{6.4}
\def\yAu{5.3} \def\yAd{4.6} \def\yBu{3.9} \def\yBd{3.2}
\def\yCu{2.5} \def\yCd{1.8} \def\yDu{1.1} \def\yDd{0.4}
\def\rc{-0.5}
\def\xend{26.7}
\def\trip#1#2#3{%
  \draw[wire] (#1,\ra) -- (#1,#2);
  \node[ctrl] at (#1,\ra) {}; \node[targ] at (#1,#2) {};
  \node[gate] at ({#1+1.1},#2) {#3};
  \draw[wire] ({#1+2.2},\ra) -- ({#1+2.2},#2);
  \node[ctrl] at ({#1+2.2},\ra) {}; \node[targ] at ({#1+2.2},#2) {};}
\def\meas#1{%
  \node[gate, minimum width=0.62cm] at (#1,\ra) {};
  \draw[line width=0.5pt] ({#1-0.15},\ra-0.09) arc (180:0:0.15);
  \draw[line width=0.5pt,-latex] ({#1-0.05},\ra-0.09) -- ({#1+0.11},\ra+0.11);
  \draw[wire] ({#1-0.04},\ra-0.30) -- ({#1-0.04},\rc+0.25);
  \draw[wire] ({#1+0.04},\ra-0.30) -- ({#1+0.04},\rc+0.25);
  \draw[wire,-latex] (#1,\rc+0.25) -- (#1,\rc+0.03);}
\fill[pjz!9] (4.55,\ra+0.55) rectangle (21.55,0.1);
\draw[wire] (0,\ra) -- (\xend,\ra);
\foreach \y in {\yAu,\yAd,\yBu,\yBd,\yCu,\yCd,\yDu,\yDd}
  \draw[wire] (0,\y) -- (\xend,\y);
\draw[wire] (0,\rc+0.035) -- (\xend,\rc+0.035);
\draw[wire] (0,\rc-0.035) -- (\xend,\rc-0.035);
\draw[wire] (0.45,\ra-0.16) -- (0.65,\ra+0.16);
\node[anchor=south, font=\footnotesize] at (0.55,\ra+0.14) {$n_{\mathrm{f}}$};
\node[anchor=east] at (-0.05,\ra)  {$a$};
\node[anchor=east] at (-0.05,\yAu) {$q_{1\uparrow}$};
\node[anchor=east] at (-0.05,\yAd) {$q_{1\downarrow}$};
\node[anchor=east] at (-0.05,2.85) {$\vdots$};
\node[anchor=east] at (-0.05,\yDu) {$q_{N\uparrow}$};
\node[anchor=east] at (-0.05,\yDd) {$q_{N\downarrow}$};
\node[anchor=east] at (-0.05,\rc)  {$c$};
\node[gate, minimum height=5.45cm, minimum width=0.95cm] at (1.15,2.85)
  {$A_{\psi_0}$};
\node[draw=coralBorder, dashed, line width=0.8pt, fill=coralFill,
      text=coralText, minimum height=6.85cm, minimum width=1.3cm]
      at (2.55,3.47) {$P_{N_e}$};
\node[anchor=south, font=\footnotesize, coralText, align=center]
      at (2.55,\ra+0.62) {$R_z(\tau_n)$ on all\\ $n=1,\dots,n_{\mathrm{f}}$};
\meas{3.8}
\node[anchor=north, font=\small] at (3.8,\rc-0.16) {$=\ket{0}^{\otimes n_{\mathrm{f}}}$};
\node[gate] at (5.15,\ra) {$S^{\dagger}$};
\node[gate] at (5.95,\ra) {$H$};
\trip{6.8}{\yAu}{$R_z(-\tau_n/2)$}
\trip{9.55}{\yAd}{$R_z(+\tau_n/2)$}
\foreach \y in {\yBu,\yBd,\yCu,\yCd}
  \node at (12.45,\y+0.22) {$\cdots$};
\trip{13.1}{\yDu}{$R_z(-\tau_n/2)$}
\trip{15.85}{\yDd}{$R_z(+\tau_n/2)$}
\node[gate] at (18.85,\ra) {$H$};
\node[gate] at (19.65,\ra) {$S$};
\draw[dashed, line width=0.8pt, pjz] (4.55,\ra+0.55) rectangle (21.55,0.1);
\node[anchor=south, font=\small, pjz] at (13.05,\ra+0.68)
  {$P_{J_z}$\;:\; opposite phases on $i\!\uparrow$ and $i\!\downarrow$;\;
   repeat for $\tau_n=\pi/2^{\,n}$, $n=1,\dots,n_{\mathrm{f}}$, each on its own ancilla $a_n$};
\meas{20.95}
\node[anchor=north, font=\small] at (20.95,\rc-0.16) {$=\ket{0}^{\otimes n_{\mathrm{f}}}$};
\foreach \yc in {4.95,3.55,2.15,0.75}
  \node[gate, minimum height=1.15cm, minimum width=1.95cm] at (23.0,\yc)
    {$R_{XY}(\tfrac{\pi}{2})$};
\node[draw=pjz, dashed, line width=0.8pt, fill=pjz!9,
      minimum height=6.85cm, minimum width=1.3cm]
      at (24.9,3.47) {$P_{J_z}$};
\node at (26.1,2.85) {$\cdots$};
\draw[decorate, decoration={brace, amplitude=5pt, mirror}, line width=0.5pt]
  (21.95,-1.35) -- (25.6,-1.35);
\node[anchor=north, font=\small] at (23.78,-1.65)
  {repeat until $\langle J^2\rangle = 0$};
\end{tikzpicture}%
}
\caption{Circuit for the projection algorithm for the Fermi-Hubbard
model using the Jordan-Wigner transformation. After $A_{\psi_0}$
prepares the initial state, the particle-number projection $P_{N_e}$ is
applied once using the same $R_z(\tau_n)$ rotation on all orbitals. The
spin projection $P_{J_z}$ uses rotations with opposite signs,
$R_z(\pm\tau_n/2)$, on the $i\!\uparrow$ and $i\!\downarrow$ orbitals.
After each projection, the ancillas are measured and only the runs in
which all ancillas are found in $\ket{0}$ are kept. The
$R_{XY}(\pi/2)$ gates act on the two orbitals of each site and realize
the spin rotation $\exp(-i\frac{\pi}{2}J_x)$.}
\label{fig:fh_proj_circ}
\end{figure*}
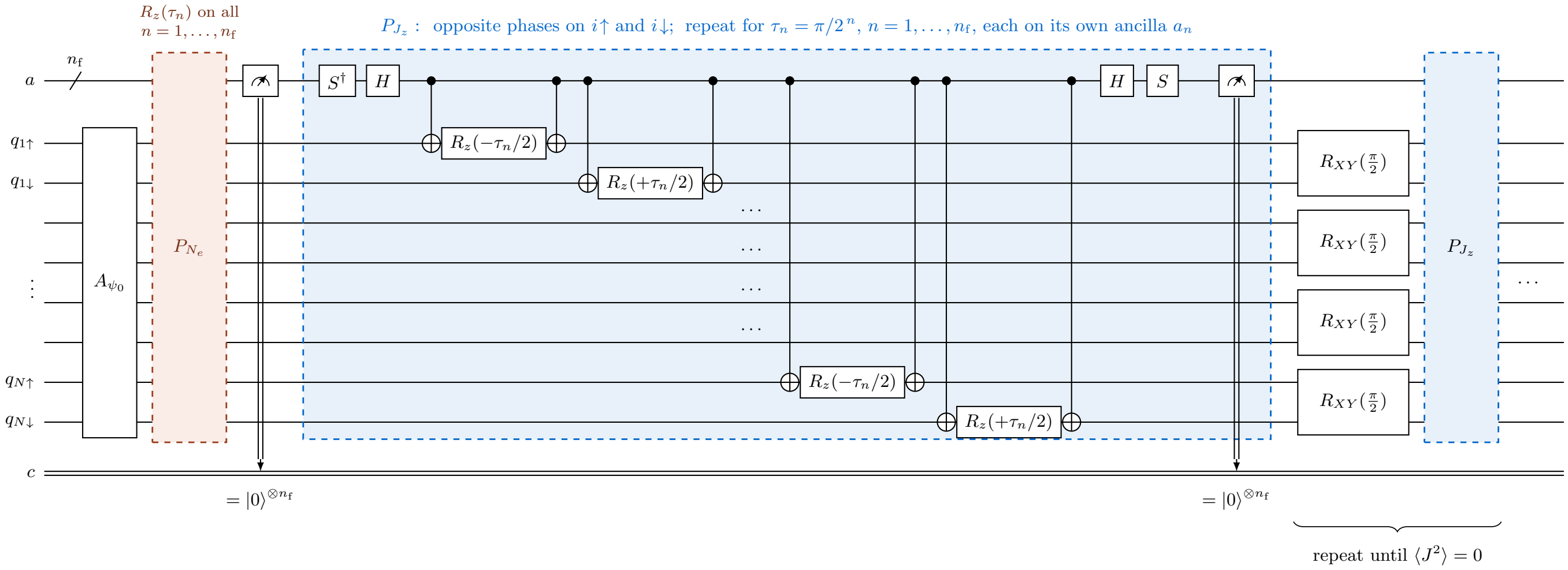

\quad The projection algorithm of Sec.~\ref{sec:projection} was formulated for spin models, where one qubit represents one spin. Under the Jordan-Wigner transformation, a qubit represents the occupation of a spin orbital, so every site carries both a spin and a charge degree of freedom. Because of this, two operations entering the algorithm must be reformulated, and an additional particle-number projection
may be required.

For spin models, the total spin projection is $J_z = \frac{1}{2}\sum_i Z_i$. Therefore, the identical controlled phases applied to all qubits realize the filter of Eq.~(\ref{eq:jz}). However, in the Jordan-Wigner encoding, we get

\begin{equation}
\sum_{p} Z_p = 2N - 2N_e ,
\end{equation}
where $N_e$ is the number of electrons and the sum runs over all $2N$ spin orbitals. Uniform phases therefore filter the particle number rather than the spin, and at half filling, where $N_e = N$ is fixed, the resulting projector reduces to the identity. 

For fermions, the total spin projection is given by
\begin{equation}
J_z = \frac{1}{4}\sum_{i=1}^{N} \left( Z_{i\downarrow} - Z_{i\uparrow} \right),
\end{equation}
so that the controlled phases must carry opposite signs on the two spins.

The rotation between projection axes requires a similar reformulation. For spin models, the global rotation $\exp(-i\frac{\pi}{2}J_x)$ is factorized into the single-qubit rotations $R_x(\pi/2)$ of Sec.~\ref{sec:projection}. However, acting with $X_p$ on a Jordan-Wigner qubit creates or annihilates an electron and thus changes the charge rather than the spin. The physical spin flip $a^\dagger_{i\uparrow}a_{i\downarrow}$ moves an electron between the two orbitals of the same site and is therefore intrinsically a two-qubit operation. When the orbitals are ordered such that $\ket{i\uparrow}$ and $\ket{i\downarrow}$ are adjacent, the parity string between them cancels and

\begin{equation}
J_x = \frac{1}{4}\sum_{i=1}^{N}
\left( X_{i\uparrow}X_{i\downarrow} + Y_{i\uparrow}Y_{i\downarrow} \right).
\end{equation}

The individual terms act on disjoint pairs of qubits and hence commute, so the rotation factorizes into one two-qubit gate per site. We define

\begin{equation}
R_{XY}^{(i)}(\theta) = \exp\left[-\frac{i\theta}{4}\left(X_{i\uparrow}X_{i\downarrow} + Y_{i\uparrow}Y_{i\downarrow}\right)\right],
\end{equation}
so that
\begin{equation}
e^{-i\theta J_x} =\prod_{i=1}^{N}R_{XY}^{(i)}(\theta).
\end{equation}
Unlike single-qubit rotations of the Jordan-Wigner qubits, which would
change $N_e$, this global rotation commutes with both $N_e$ and $J^2$.
 
A further projection is needed whenever the reference state is not an eigenstate of the total particle-number operator, as is the case for the product state introduced below. The particle-number filter is obtained from the same ancilla construction with uniform phases

\begin{equation}
\ket{\psi(\tau_n)} = e^{-i\tau_n (N - N_e) \otimes Y_a}\, \ket{\psi}\otimes\ket{0}_a.
\end{equation}

At step $n$, the time $\tau_n=\pi/2^n$ eliminates components for which $|N_e-N|$ is an odd multiple of $2^{n-1}$. With sufficiently many steps, only the half-filled sector survives. The spin rotations and the $J_z$ filters all conserve $N_e$. The complete particle-number projection therefore needs to be applied only once, at the beginning of the sequence.

For $U>0$ at half filling on a bipartite lattice with equal sublattices, the Hubbard model has a unique ground state with total spin $J=0$~\cite{Lieb1989}. This applies for both open and periodic boundary conditions, so we target the $J=0$ sector. 
With these modifications, the algorithm converges to the $J=0$, $M=0$ component, provided that the reference state after particle-number projection has a nonzero overlap with the singlet sector and that the filters eliminate all nonzero spin projections supported by the state. However, reaching this subspace is not enough to obtain a physically useful result, and the choice of a suitable initial state is also required. The N\'eel state $\ket{{\uparrow\downarrow}\cdots}$, which is the natural reference for the antiferromagnetic Heisenberg chain, carries exactly one electron per site. Double occupancy cannot arise from either the $J_z$ filter or the spin rotation $\exp(-i\frac{\pi}{2}J_x)$, since these operations only modify phases or exchange the two orbitals of a site. The iteration therefore remains restricted to the single-occupancy subspace. Within this subspace, the interaction term vanishes identically, and every hopping process creates a doubly occupied and an empty site, leading out of the subspace. Therefore $\bra{\psi}\mathcal{H}\ket{\psi} = 0$ at every step. The projection converges correctly to $J = 0$, and the energy never moves. A suitable reference state must therefore already contain charge fluctuations. We use the tensor-product state

\begin{equation}
\ket{\psi_0} \propto \bigotimes_{i=1}^{N}
\left( \ket{\sigma_i} + \varepsilon_i\,\alpha
\left( \ket{0}_i + \ket{{\uparrow\downarrow}}_i \right) \right),
\label{eq:psi0_fh}
\end{equation}
where

\begin{equation}
\alpha = \frac{4t}{U + \sqrt{U^2 + 16t^2}},
\end{equation}
in which each site of the N\'eel configuration $\sigma_i$ is enriched with an admixture of the empty and doubly occupied states. The parameter $\alpha$ is chosen as the exact amplitude ratio of the normalized symmetric doublon-holon state to the normalized singly occupied singlet in the ground state of the symmetric two-site Hubbard dimer~\cite{Carrascal2015}. This provides a physically motivated choice for the local charge-mixing parameter of the product ansatz. The signs $\varepsilon_i=\pm1$ specify the relative phases of the local charge admixtures and form part of the choice of reference state. Their choice affects the kinetic-energy expectation value after projection. State $\ket{\psi_0}$ can be prepared by a single layer of two-qubit unitaries acting on the disjoint orbital pairs $(i\uparrow,i\downarrow)$.

The situation therefore differs from the spin models. For the Heisenberg model, the Hamiltonian acts entirely within the spin degrees of freedom, and there is no charge degree of freedom in the reference state that could influence the result. For the Fermi-Hubbard model, the spin projection cannot generate charge configurations absent from the reference state. The reference must therefore already contain the relevant empty-site and double-occupancy configurations, although postselection can change their relative weights.

\subsubsection{Projection in the Derby–Klassen encoding}

\quad The construction above does not depend specifically on the Jordan-Wigner transformation, but only on two properties of the encoding. First, the occupation of each spin orbital must be represented by a single qubit operator $n_p=\frac{1-Z_p}{2}$, so that the filters $P_{N_e}$ and $P_{J_z}$ can still be implemented using controlled phase gates. Second, the on-site spin flip $a^\dagger_{i\uparrow}a_{i\downarrow}$ must remain local, so that the rotation $\exp(-i\frac{\pi}{2}J_x)$ can be decomposed into commuting gates acting on individual sites.

For two dimensional lattices, the Jordan-Wigner transformation is less suitable for the following phase estimation because hopping terms between distant orbitals in the one dimensional ordering lead to long Pauli strings. One possible alternative is the compact encoding of Derby and Klassen~\cite{Derby2021}. It is defined using the Majorana operators

\begin{equation}
\gamma_j=a_j+a_j^\dagger, \quad \gamma'_j=\frac{a_j-a_j^\dagger}{i},
\end{equation}
and the vertex and edge operators
\begin{equation}
V_j=-i\gamma_j\gamma'_j=1-2n_j, \quad E_{jk}=-i\gamma_j\gamma_k.
\end{equation}

These operators generate all parity preserving fermionic operators. The fermionic modes are placed on the vertices of a square lattice, where the faces are divided into even and odd faces. Each mode is represented by one vertex qubit and each odd face by one additional face qubit. With a suitable orientation of the edges, the encoded operators are

\begin{equation}
\tilde V_j = Z_j, \quad \tilde E_{jk} = X_j Y_k P_{f(j,k)},
\end{equation}
where $P_{f(j,k)}\in\{\pm X_f,Y_f\}$ acts on the face qubit next to the edge $(j,k)$. For boundary edges without an adjacent odd face, this operator is absent. The product of edge operators around each even face defines a stabilizer, and physical states belong to the common $+1$ eigenspace of these stabilizers.

The hopping and occupation operators can then be written as

\begin{equation}
a^\dagger_j a_k + a^\dagger_k a_j
= -\frac{i}{2} \left( \tilde E_{jk}\tilde V_k + \tilde V_j\tilde E_{jk} \right), \quad n_j=\frac{1}{2}(1-Z_j).
\end{equation}

The encoding uses fewer than $1.5$ qubits per fermionic mode, while the hopping and on site terms remain Pauli operators of constant weight. Since $\tilde V_j=Z_j$ acts only on the vertex qubit of mode $j$, the first condition is satisfied directly. The filters $P_{N_e}$ and $P_{J_z}$ therefore have the same form as in Fig.~\ref{fig:fh_proj_circ}, with the controlled phase gates applied only to the vertex qubits. The face qubits are not involved. The vertex operators commute with the stabilizers, so the filters preserve the physical subspace.

The second condition is satisfied when the two spin orbitals of each site are nearest neighbours on the lattice. This can be achieved by doubling one lattice direction, so that the spin up and spin down orbitals of each site are placed in neighbouring columns. The spin flip term is then represented by a single encoded edge and is given by

\begin{equation}
J_x = \frac{1}{4}\sum_{i=1}^{N} \left( X_{i\uparrow}X_{i\downarrow} + Y_{i\uparrow}Y_{i\downarrow} \right) P_{f(i)},
\end{equation}
which differs from the Jordan-Wigner expression only by the face qubit operator $P_{f(i)}$. Terms belonging to different sites commute and within each term $X X P_f$ and $Y Y P_f$ also commute. The rotation can therefore be written as

\begin{equation}
e^{-i\theta J_x} = \prod_{i=1}^{N} \exp\left[ -\frac{i\theta}{4} \left( X_{i\uparrow}X_{i\downarrow} + Y_{i\uparrow}Y_{i\downarrow} \right) P_{f(i)} \right].
\end{equation}

For sites whose spin-flip edge has no adjacent odd face, this reduces to
$R_{XY}^{(i)}(\theta)$. In this layout, hopping along the doubled
direction connects modes two edges apart. It is represented by the
product of the two edge operators along the path, since the Majorana
operator of the intermediate mode cancels, and therefore still has
constant weight.

The only additional step is the preparation of the reference state. In the compact encoding, a Fock state is not described only by the computational basis state of the vertex qubits, because the face qubits must also satisfy the stabilizer conditions. The product state of Eq.~(\ref{eq:psi0_fh}) is therefore first prepared on the vertex qubits as in the Jordan-Wigner encoding and then mapped to the physical subspace using a Clifford encoding circuit. Such a circuit exists because both encodings represent every parity-preserving fermionic operator by a Pauli operator. The circuit sets the face qubits consistently with the stabilizers and includes the occupation dependent signs resulting from the different ordering of the fermionic modes.

\section{Numerical results}


We simulate the complete projection and QPE/IQPE procedures for two models. The antiferromagnetic Heisenberg model on a $2\times 4$ lattice represents a spin model, where the projection acts directly on the physical spins and uses the spin filters and rotations. The Fermi-Hubbard model on a $2\times 2$ lattice contains both spin and charge degrees of freedom. In this case, the method also requires the modified spin filters and rotations, the particle number projection, and a reference state with charge fluctuations.

The simulations are performed using an exact state-vector simulator. The projection is simulated at the gate level, with the filters implemented using explicit ancilla qubits and postselection on the ancilla outcomes. QPE/IQPE are performed using a Trotterized time evolution operator, whose controlled powers are applied as exact matrix powers, and the measured phases are converted into energies. The QPE outcome distributions are evaluated exactly, whereas the IQPE distributions are estimated from $4000$ independent runs, each consisting of the full sequence of adaptive single-ancilla measurements. For comparison, we also diagonalize the Hamiltonians exactly and calculate the eigenvalues $E_n$ and the fidelities $|\langle E_n|\psi\rangle|^2$ before and after the projection.

For each model, we first study the projection process and show which symmetry sectors are removed and how the energy changes during the iterations. We then show the QPE results obtained from the initial and projected states, and compare QPE and IQPE for both models. Since the probability of obtaining the ground state energy in QPE and IQPE depends on the ground state fidelity of the input state, increasing this fidelity reduces the number of required QPE/IQPE repetitions. The system sizes are limited by the classical simulation of the system qubits together with the phase register or the IQPE ancilla.

\subsection{Heisenberg model}

\begin{figure}[h]
\centering
\includegraphics[width=1.0\linewidth]{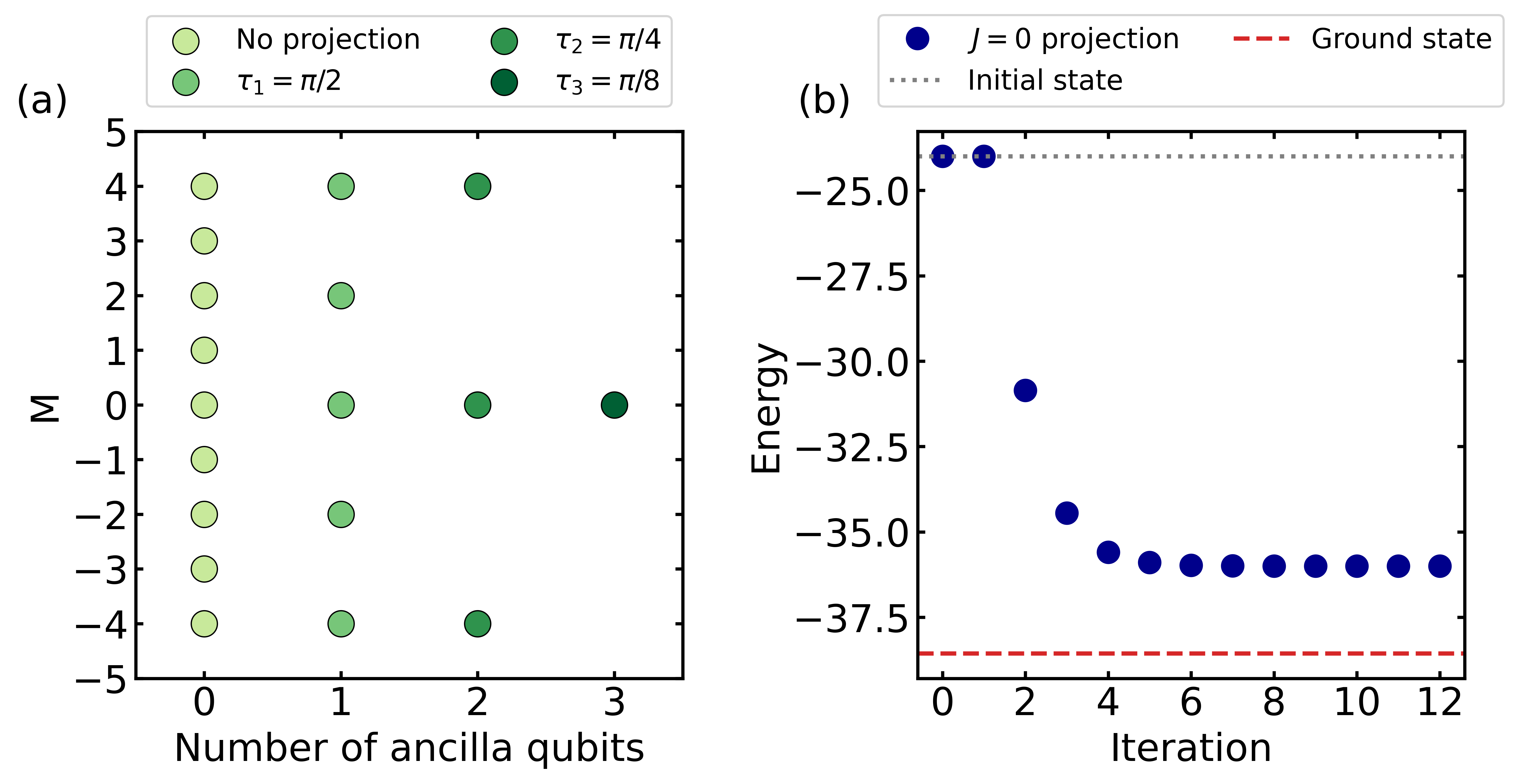}
\caption{\textbf{Spin projection for the antiferromagnetic Heisenberg model on a $2\times 4$ lattice with $N=8$ spins.} (a) Magnetic quantum numbers $M$ remaining after successive filters with $\tau_n=\pi/2^n$, each using one ancilla qubit. For $N=8$, three ancillas are sufficient to isolate $M=0$. (b) Energy expectation value during the projection. Iteration 0 corresponds to the initial superposition of N\'eel states and iteration 1 to the first $J_z$ projection. Since the initial state already has $M=0$, the energy remains unchanged. Each following iteration applies $R_x(\pi/2)$ followed by the $J_z$ projection.}
\label{fig:heisenberg_proj}
\end{figure}

Figure~\ref{fig:heisenberg_proj} shows the projection algorithm for the antiferromagnetic Heisenberg model on a $2\times 4$ lattice with $N=8$ spins, periodic boundary conditions along the long direction and open boundary conditions along the short one. Along a direction of length two, periodic boundaries would only connect each pair of neighbours twice. The lattice is bipartite, so that the ground state lies in the $J=0$ sector~\cite{LiebMattis1962}. The projection starts from a superposition of the two N\'eel states of the lattice. In Figure~\ref{fig:heisenberg_proj}(a), since $|M|\leq N/2=4$, three filters with $\tau_n=\pi/2,\pi/4,\pi/8$ are sufficient to remove all components with $M\neq 0$. Figure~\ref{fig:heisenberg_proj}(b) shows the energy during the projection. The initial state already has $M=0$, so the first $J_z$ projection does not change the state and the energy remains at $E=-24.0$. The energy starts to decrease after the first rotation. After about six iterations, it converges to $E\approx -36.0$. This value is above the ground-state energy $E_0=-38.56$ because the projection isolates the $J=0$ sector, which also contains excited states. The total success probability of the projection is $0.40$.

\begin{figure}[h]
\centering
\includegraphics[width=1.0\linewidth]{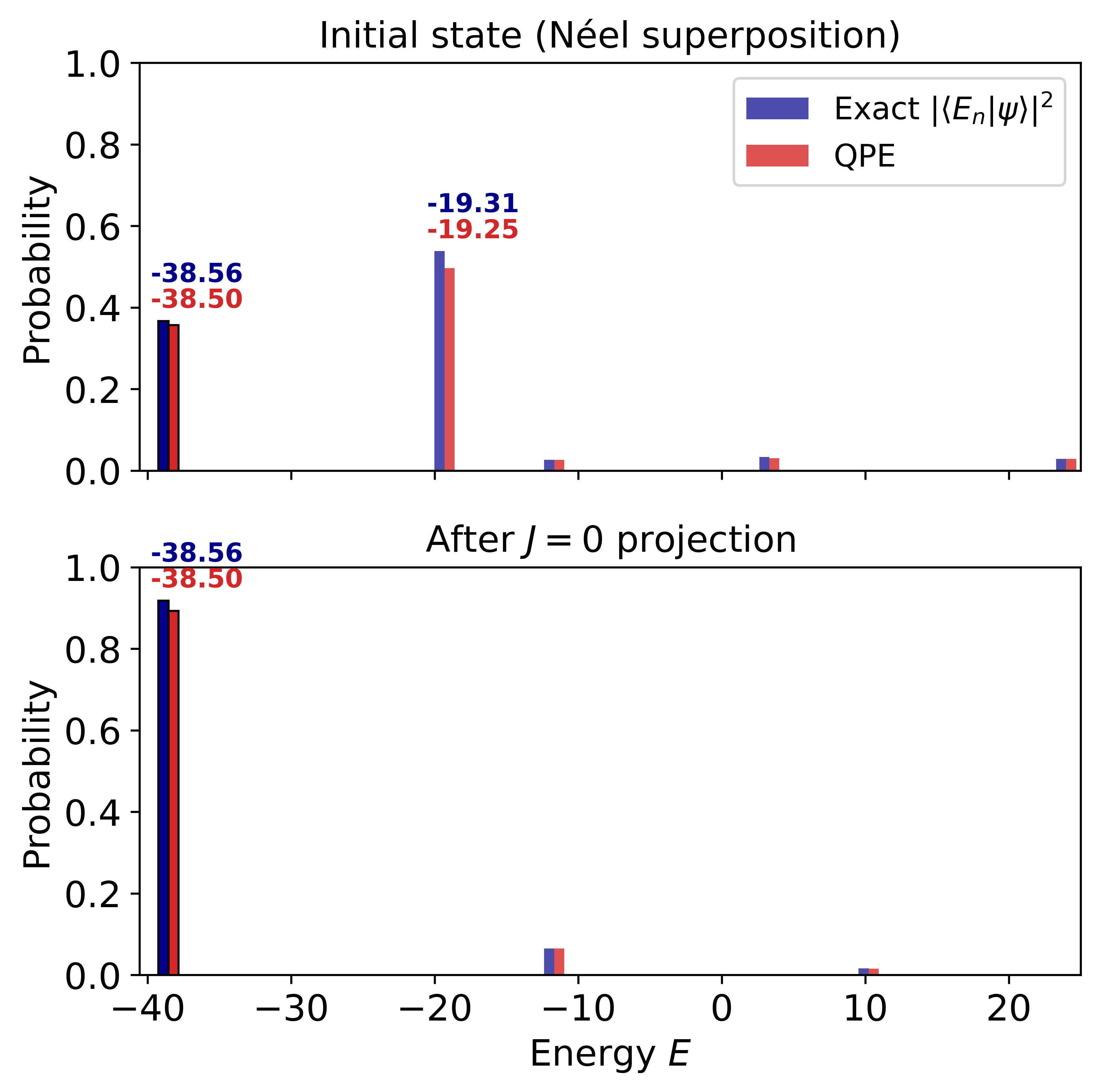}
\caption{\textbf{Effect of the $J=0$ projection on quantum phase estimation for the antiferromagnetic Heisenberg model on a $2\times 4$ lattice with $N=8$ spins.} The top graph shows the initial superposition of N\'eel states and the bottom graph the state after the $J=0$ projection. Blue bars show the exact fidelities $|\langle E_n|\psi\rangle|^2$, while red bars show the probabilities obtained from QPE with $m=10$ estimation qubits, $\tau=\pi/64$, and four first-order Trotter steps. For the dominant levels, the values above the bars correspond to the exact eigenvalues $E_n$ and the energies of the QPE peaks.} 
\label{fig:heisenberg_qpe}
\end{figure}

The QPE results before and after the projection are shown in Fig.~\ref{fig:heisenberg_qpe}. In the initial state, the ground state fidelity is $0.37$, while the largest contribution, $0.54$, comes from a $J=2$ state at $E=-19.31$. The projection removes all components with $J>0$, including this state and the $J=4$ state at $E=24.00$ and increases the ground state fidelity to $0.92$. The remaining fidelity belongs to excited $J=0$ states, mainly at $E=-11.67$ and $E=10.24$. The QPE probabilities agree with the exact fidelities, giving the ground-state energy with probability $0.36$ before and $0.89$ after the projection, and the peak positions agree with the exact eigenvalues within $0.06$, consistent with the phase resolution $2\pi/(2^m\tau)=0.125$.

\subsection{Fermi-Hubbard model}

\begin{figure}[h]
\centering
\includegraphics[width=1.0\linewidth]{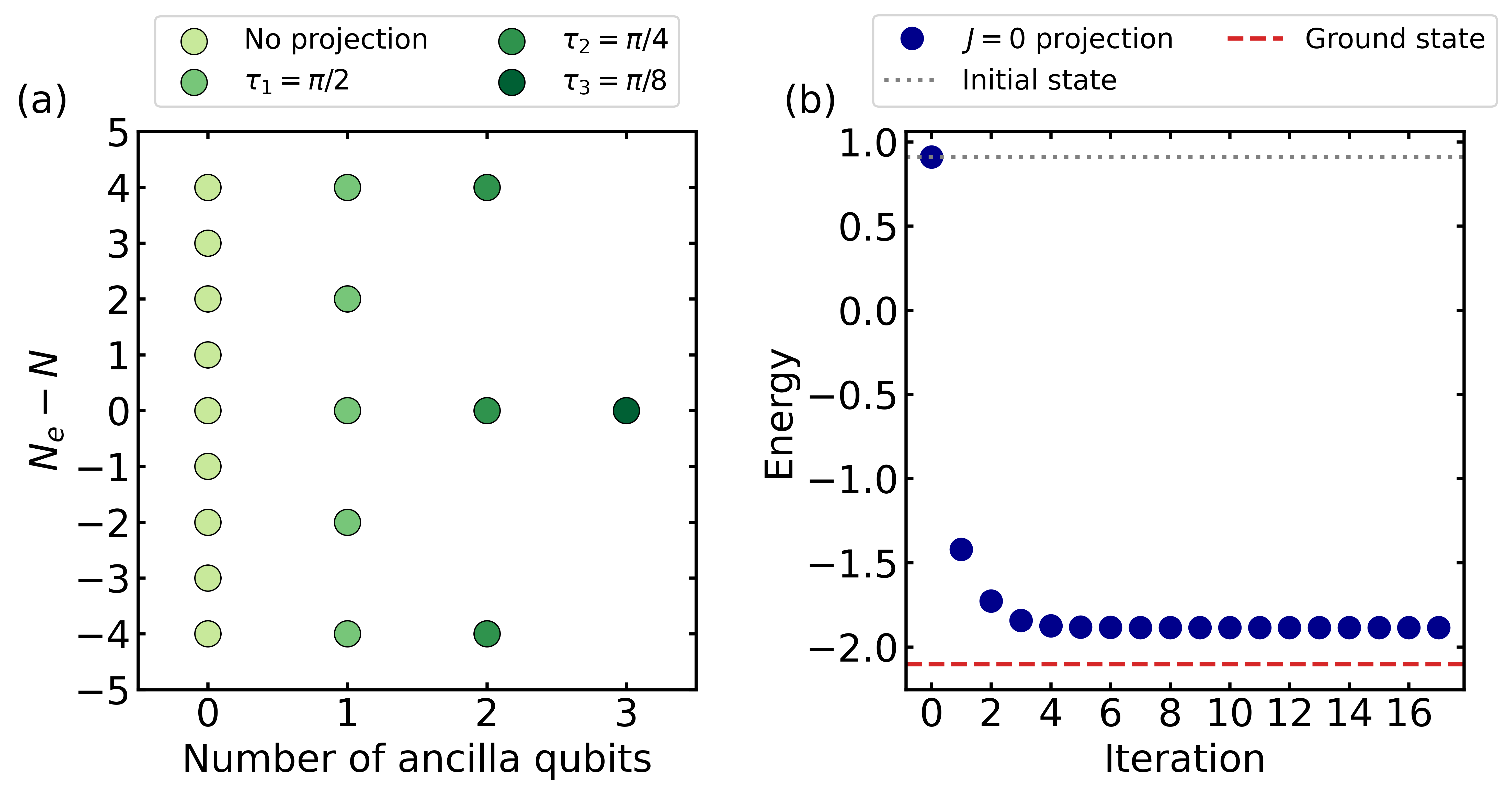}
\caption{\textbf{Projection for the $2\times 2$ Fermi-Hubbard model with open boundary conditions, $U=4$ and $t=1$.} (a) Values of $N_e-N$ remaining after different particle number filters with $\tau_n=\pi/2^n$, each using one ancilla qubit. Three ancillas are sufficient to isolate half filling. (b) Energy expectation value during the projection. Iteration 0 corresponds to the initial product state, while iteration 1 includes the particle number projection followed by the first $J_z$ projection. Each following iteration applies $R_{XY}(\pi/2)$ followed by the $J_z$ projection.}
\label{fig:fh_proj}
\end{figure}

For the $2\times 2$ Fermi-Hubbard lattice with open boundary conditions, $U=4$ and $t=1$, the reference product state is prepared with $\alpha = 4t/(U+\sqrt{U^2+16t^2}) = 0.414$ and signs $\varepsilon_i=(+1,+1,-1,+1)$. Only $42\%$ of this state belongs to the half filled sector. Figure~\ref{fig:fh_proj}(a) shows that three particle number filters are sufficient to isolate this sector. The spin projection is then applied, and Fig.~\ref{fig:fh_proj}(b) shows that the energy reaches $E=-1.885$ after about five iterations. The exact ground state energy is $E_0=-2.103$, while the final projected state has a ground state fidelity of $0.978$. The total success probability of the projection is $0.14$.

\begin{figure}[h]
\centering
\includegraphics[width=1.0\linewidth]{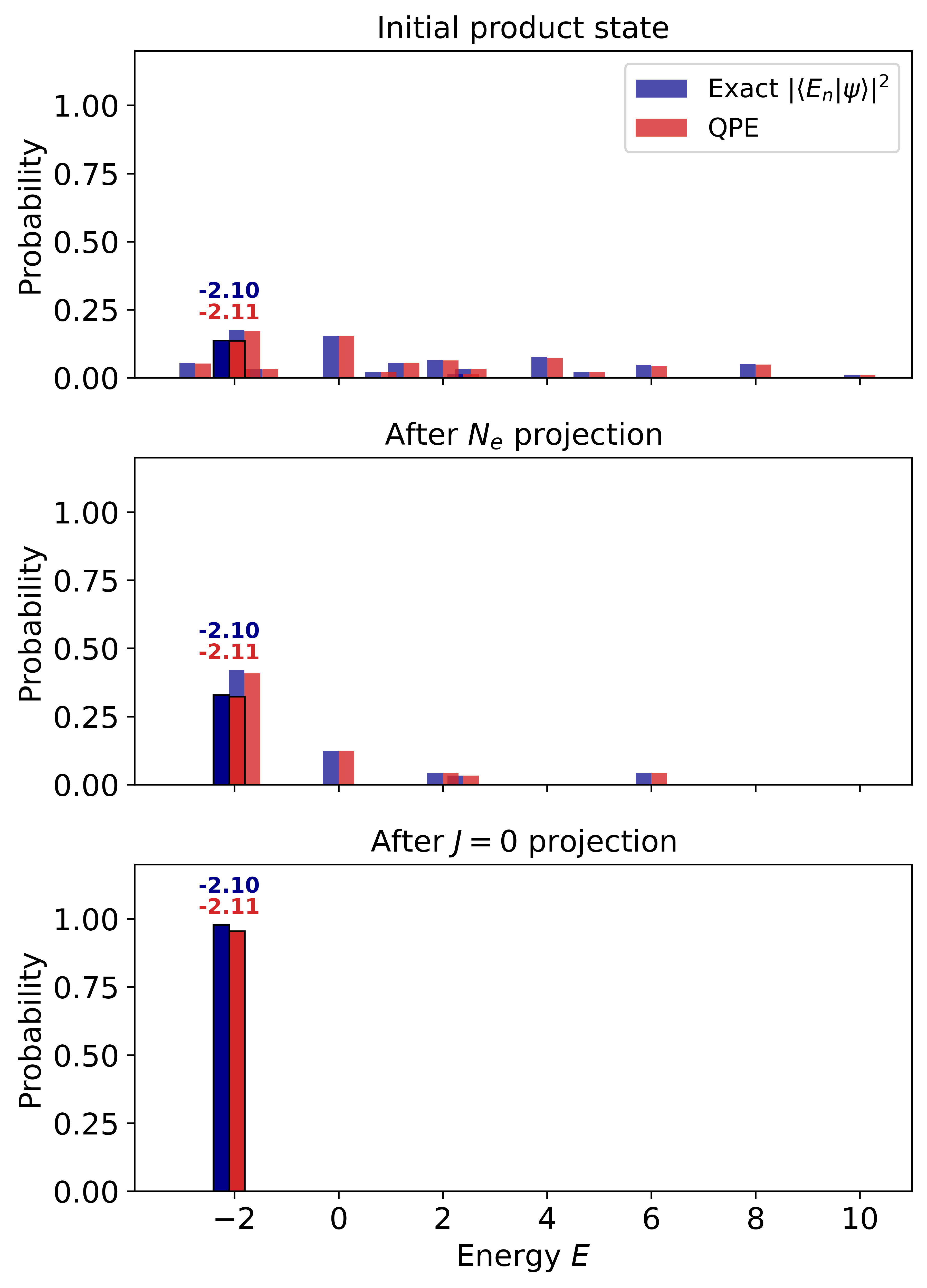}
\caption{\textbf{Quantum phase estimation for the $2\times 2$ Fermi-Hubbard model before and after the projections.} The three graphs correspond to the initial product state, the state after the particle number projection, and the final state after the $J=0$ projection. The exact spectral fidelities $|\langle E_n|\psi\rangle|^2$ are shown in blue and the QPE probabilities in red. QPE is performed using $m=10$ estimation qubits, $\tau=\pi/20$, and sixteen first order Trotter steps. Each phase register outcome is assigned to the closest eigenvalue. The black outline indicates the ground state at half filling, with its exact energy and QPE estimate shown above the corresponding bars. Levels below $E_0$ in the top panel belong to sectors with $N_e \neq N$ and are removed by the particle-number projection.}
\label{fig:fh_qpe}
\end{figure}

Figure~\ref{fig:fh_qpe} compares the eigenstate fidelities before and after the two projection steps. The ground state fidelity increases from $0.14$ in the initial state to $0.33$ after the particle number projection and to $0.98$ after the $J=0$ projection. The corresponding QPE results give the ground state energy with probability $0.96$, and the estimated value $-2.11$ agrees with the exact energy within the phase resolution $2\pi/(2^m\tau)=0.04$. The remaining contribution comes from excited states, which increases the projected energy above the exact ground state energy.

We repeated the complete projection using the Derby-Klassen encoding, with the two orbitals of each site placed next to each other and the encoding map applied exactly to the reference state. For the $2\times2$ lattice, the compact encoding requires two additional face qubits with one stabilizer constraint, giving $10$ qubits instead of $8$. The projected state agrees with the Jordan-Wigner result to numerical precision, and the energies, fidelities, and success probabilities remain unchanged.

The probability of obtaining $E_0$ in a single attempt is the success probability times the ground state fidelity after projection, $0.140 \times 0.978 \approx 0.137$, which is equal to the initial ground state fidelity. The advantage of the projection is that unsuccessful runs are rejected before QPE, reducing the number of full QPE executions by a factor of $1/p_{\mathrm{succ}}$. The projection also removes states from other sectors, such as the $N_e=3$ state at $E=-2.75$, which lies below $E_0$.

\subsection{Comparison of QPE and IQPE}

Table~\ref{tab:qpe-iqpe} summarizes the energies and ground state fidelities for both models, together with the probabilities of obtaining the ground state energy using QPE and IQPE. In the ideal case, IQPE with classical feed forward gives the same outcome distribution as QPE with an inverse quantum Fourier transform. The difference is therefore mainly in the required resources. QPE uses an $m$ qubit phase register, while IQPE uses a single ancilla qubit and $m$ sequential rounds with mid circuit measurements.

The QPE probabilities are calculated exactly, while the IQPE probabilities are estimated from $4000$ runs. For a probability $P$ of the ground-state
outcome, the corresponding statistical uncertainty is $\sqrt{P(1-P)/4000}$,
which ranges from $0.003$ to $0.008$ for the values in
Table~\ref{tab:qpe-iqpe}. Within about two standard deviations, the IQPE results agree with QPE for all states. In both cases, the probabilities are slightly lower than or equal to the exact fidelities because of the finite phase resolution and the Trotter error in the time evolution.

For both models, the projection increases the probability of obtaining the ground state energy in a single phase estimation run. The product of the projection success probability and the ground state fidelity after the projection is equal to the initial ground state fidelity, because the ground state component passes through all filters unchanged. The projection therefore does not increase the total probability of obtaining $E_0$, but it removes unsuccessful runs before the more expensive phase estimation step.

\begin{table}[h]
\centering
\renewcommand{\arraystretch}{1.2}
\begin{ruledtabular}
\begin{tabular}{lcccc}
State & $\langle \mathcal{H}\rangle$ & Exact & QPE & IQPE \\
\hline
\multicolumn{5}{l}{\textbf{Heisenberg, $2\times 4$, $E_0=-38.56$}} \\
Initial state & $-24.00$ & $0.367$ & $0.357$ & $0.345$ \\
After $J=0$ projection & $-36.00$ & $0.918$ & $0.893$ & $0.885$ \\
\hline
\multicolumn{5}{l}{\textbf{Fermi-Hubbard, $2\times 2$, $E_0=-2.103$}} \\
Initial state & $0.911$ & $0.137$ & $0.136$ & $0.137$ \\
After $N_e$ projection & $-0.950$ & $0.329$ & $0.323$ & $0.319$ \\
After $J=0$ projection & $-1.885$ & $0.978$ & $0.955$ & $0.961$ \\
\end{tabular}
\end{ruledtabular}
\caption{Energy expectation value $\langle \mathcal{H}\rangle$ and
ground-state fidelity $|\langle E_0|\psi\rangle|^2$ before and after
the projection steps. The fidelity is given as the exact value, the
probability of the ground-state outcome in QPE, and in IQPE estimated
from $4000$ runs. The Fermi-Hubbard results are obtained in the Jordan-Wigner encoding ($8$ qubits). The Derby-Klassen encoding ($10$ qubits) gives identical values. For the Heisenberg model, the QPE and IQPE probabilities include outcomes within two grid spacings of $E_0$. For the Fermi-Hubbard model, each outcome is assigned to the closest eigenvalue. These values therefore differ from $P_\delta$ in Fig.~\ref{fig:phase_noise} at $p=0$.}
\label{tab:qpe-iqpe}
\end{table}

\subsubsection{QPE and IQPE under depolarizing noise}

We further investigate the effect of depolarizing noise on
QPE and IQPE before and after symmetry projection. In
particular, we examine how noise affecting the estimation
register influences the probability of obtaining an energy
estimate close to the ground-state energy.

For both the $2\times4$ Heisenberg and $2\times2$
Fermi--Hubbard models, we use $m=10$ estimation bits and
the same time-evolution parameters as in Figs.~5 and~7.
We define the probability of obtaining an energy estimate
within one energy grid spacing of the ground-state energy
$E_0$ as
\begin{equation}
    P_{\delta}
    = \Pr\left(
    \left|E_{\mathrm{est}}-E_0\right|
    \leq \delta
    \right),
    \qquad
    \delta = \frac{2\pi}{2^m\tau},
    \label{eq:phase_window}
\end{equation}
where $\tau$ is the evolution time. This corresponds to
$\delta=0.125$ and $\delta=0.0390625$ for the Heisenberg
and Fermi--Hubbard models, respectively. For the
Fermi--Hubbard model, $E_0$ denotes the ground-state
energy at half filling. For the projected states,
$P_{\delta}$ is conditioned on successful symmetry
projection.

We consider an operation-level depolarizing noise model
in which each controlled time-evolution operation is
treated as a single logical block. Following each block,
a depolarizing channel of strength $p$ is applied to the
active estimation qubit. In standard QPE, we additionally
apply an independent depolarizing channel of strength
$q$ to each idle estimation qubit. In contrast, IQPE
employs a single reusable ancilla, with the previously
measured bits stored classically.

Noise in the state preparation, symmetry projection
circuits, system register, inverse quantum Fourier
transform, measurement, reset, and classical feedback
is excluded from this comparison. Further details of
the noise model are provided in Appendix~D.

\begin{figure*}[t]
    \centering
    \includegraphics[width=\textwidth]{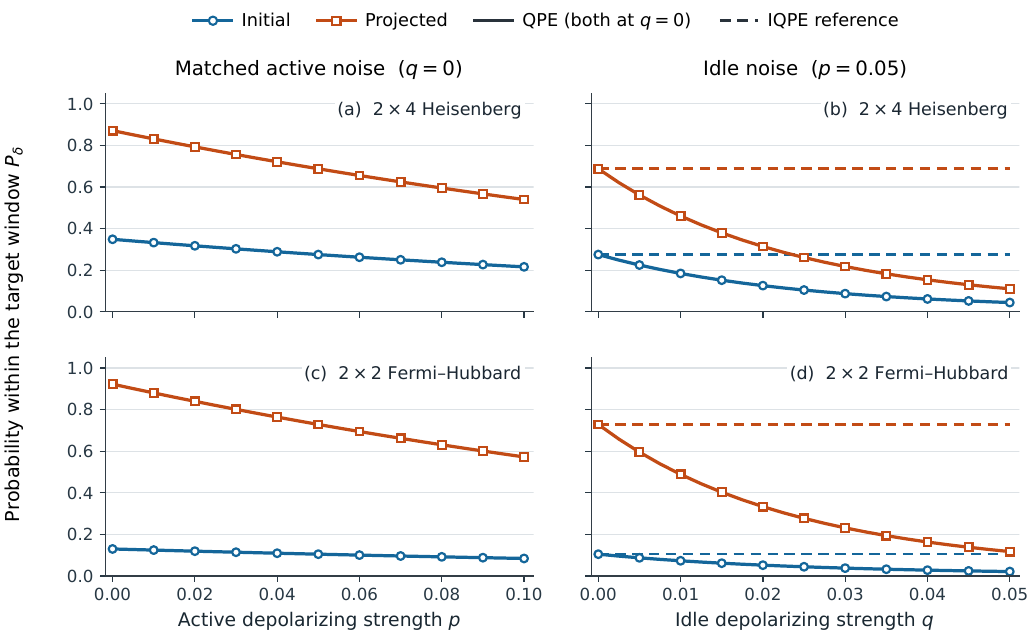}
    \caption{\textbf{QPE and IQPE under depolarizing
    noise before and after symmetry projection.}
    Probability $P_{\delta}$ of obtaining an energy
    estimate within one energy grid spacing of the
    ground-state energy for the $2\times4$ Heisenberg
    model (top) and the $2\times2$ Fermi--Hubbard model
    (bottom). Panels (a) and (c) show the dependence
    on the active-qubit depolarizing strength $p$ in
    the absence of idle-qubit noise ($q=0$), for
    which the QPE and IQPE curves coincide. Panels
    (b) and (d) show the dependence on the idle-qubit
    depolarizing strength $q$ at fixed $p=0.05$.
    Solid and dashed lines represent QPE and IQPE,
    respectively. Circles and squares correspond to
    the initial and projected states, respectively.
    Both algorithms use $m=10$ estimation bits.
    The projected-state probabilities are conditional
    on successful projection.}
    \label{fig:phase_noise}
\end{figure*}

As shown in Figs.~\ref{fig:phase_noise}(a)
and~\ref{fig:phase_noise}(c), QPE and IQPE yield
identical energy distributions when depolarizing
noise is restricted to the active estimation qubit
($q=0$). For both models, symmetry projection
substantially increases $P_{\delta}$ throughout the
range of depolarizing strengths considered. At
$p=0.05$, the probability increases from $27.5\%$
to $68.7\%$ for the Heisenberg model and from
$10.5\%$ to $72.9\%$ for the Fermi--Hubbard model.

The effect of idle-qubit depolarization is shown in
Figs.~\ref{fig:phase_noise}(b)
and~\ref{fig:phase_noise}(d). As $q$ increases,
the probability of resolving the ground-state energy
decreases for standard QPE. At $p=0.05$ and $q=0.01$,
the projected-state probabilities decrease to
$46.0\%$ and $48.9\%$ for the Heisenberg and
Fermi--Hubbard models, respectively. Under the
noise model considered here, IQPE is independent
of $q$ because previously measured phase information
is stored classically.

These results demonstrate that the relative performance
of QPE and IQPE depends on the noise accumulated by
the estimation register during controlled time
evolution. The reuse of a single ancilla in IQPE
eliminates the contribution from idle estimation
qubits in this model. The magnitude of this advantage
on quantum hardware will depend on the duration of
the controlled time-evolution operations, as well
as the errors associated with mid-circuit measurement,
reset, and classical feedback.

Importantly, the improvement obtained through symmetry
projection is conditional on successful projection.
For example, accounting for the projection acceptance
probability of approximately $14.0\%$ in the
Fermi--Hubbard model gives an overall probability of
approximately $10.2\%$ per initial state preparation
at $p=0.05$ and $q=0$. The benefit of symmetry
projection therefore lies in reducing the number
of computationally expensive phase-estimation
executions required to obtain the target energy.

\subsection{Success probability for larger lattices} 

As the system size increases, the probability of successful projection decreases. For the symmetric superposition of the two N\'eel states with even $N/2$, the weight of the $J=0$ sector is given by 

\begin{equation} 
p_{\mathrm{succ}} = \frac{2}{N/2+1}, 
\end{equation} 
which corresponds to $0.40$ for $N=8$ and $0.105$ for the $6\times6$ lattice. For the Fermi-Hubbard product state defined in Eq.~(\ref{eq:psi0_fh}), each charge configuration with $n$ singly occupied sites of each spin has a weight of $1/(n+1)$ in the $J=0$ sector. By summing over all half-filled configurations for $U/t=4$, we obtain a success probability of $0.140$ for the $2\times2$ lattice, which agrees with our numerical simulations and $2.8\times10^{-3}$ for the $6\times6$ lattice. For system sizes between $N=36$ and $N=100$, the success probability decreases approximately as $N^{-2}$. These results indicate that the decrease in the success probability is polynomial for both reference states over the considered range of system sizes. 

The average number of attempts needed to obtain a successfully projected state is given by $1/p_{\mathrm{succ}}$. For the $6\times6$ Heisenberg and Fermi-Hubbard models, this corresponds to approximately $10$ and $360$ attempts, respectively. However, this does not represent an additional reduction in the overall probability of obtaining the ground state. Without the projection, the same factor would enter the number of required QPE executions. The difference is that with the projection, unsuccessful runs can be rejected before performing the controlled time evolution. Moreover, the projection does not need to be completed if one of the ancilla qubits is measured in the $\ket{1}$ state. 

For the Fermi-Hubbard model, the success probability could be increased to approximately $2\%$ by using a reference state with a fixed particle number and the same distribution of half-filled configurations. However, the preparation of such a state would require a more complex quantum circuit. The success probability does not determine the ground-state fidelity after the projection, which needs to be investigated separately for larger lattices.

\section{Fault Tolerant Resource Estimation}
We estimate the physical-qubit requirements and execution
times of projective quantum phase estimation (QPE) for the
$6\times6$ Heisenberg and Fermi--Hubbard models using
rotated surface-code and bivariate bicycle (BB)-code
architectures. For the BB-code implementation, we
adopt the modular architecture proposed in
Ref.~\cite{yoder2025tourgrossmodularquantum}.
To facilitate a comparison between the two architectures,
we select quantum error-correcting codes with comparable
code distances, namely the $[[121,1,11]]$ rotated surface
code and the $[[144,12,12]]$ gross code. We investigate
the trade-off between physical-qubit requirements and
execution time in both the early fault-tolerant quantum
computation (FTQC) and fully fault-tolerant quantum
computation regimes.

For the Heisenberg model, we consider an antiferromagnetic
exchange coupling of $\mathcal{J}=-2$ and a vanishing
longitudinal magnetic field, $h=0$, with open boundary
conditions, consistent with the Hamiltonian defined in
Appendix~A. We employ a first-order Trotter decomposition
with a time step of $\delta t=\pi/2048$ and a base
evolution time of $t_0=\pi/32$. Consequently, each
application of the base time-evolution operator
$U=e^{-iHt_0}$ requires 64 Trotter steps. For a
seven-bit phase-estimation precision, the complete
controlled time evolution requires
\begin{equation}
    N_{\mathrm{Trotter}}
    = \frac{t_0}{\delta t}
    \sum_{k=0}^{6} 2^k
    = 64(2^7-1)
    = 8{,}128
\end{equation}
Trotter steps. The corresponding logical circuit
implementations for both models are described in
Appendix~C. 

In the early FTQC regime, we adopt the transversal STAR architecture~\cite{Ismail2026,ismail2026fastparallelhighratestar} to implement the logical rotations required for Trotterized
controlled time evolution. We estimate the resulting execution time and physical-qubit overhead. In the FTQC regime, we approximate the required rotations using sequences of fault-tolerantly implemented Clifford and $T$ gates and compare implementations of controlled time evolution with and without fanout circuits. A full logical error budget is not included, and the code distance required in practice depends on the physical error rate and the circuit size.

Comparing these implementations allows us to assess the potential runtime savings of STAR-based rotations relative to Clifford+$T$ synthesis, together with the associated physical-qubit overhead. Here, we consider the QPE implementation for the $6\times6$ Heisenberg and Fermi-Hubbard models. The implementation details and resource estimates are presented in the following subsections.

\subsection{Without Fanout Circuit}
In the absence of a fanout circuit, we implement the
controlled rotations in the Trotterized time evolution
sequentially. For both the nearest-neighbor Heisenberg
and Fermi--Hubbard Hamiltonians on a $3N\times3N$
lattice, the number of interaction terms per Trotter
step grows linearly with the number of lattice sites,
$9N^2$. Consequently, at fixed Trotter-step count,
code distance, and synthesis precision, the runtime
of controlled time evolution scales as $O(N^2)$,
assuming that the cost of each logical operation
remains independent of the system size.

For both architectures, we employ magic-state cultivation
as a space-efficient approach to preparing the required
$T$ states~\cite{gidney2024magicstatecultivationgrowing,
chen2025, Vaknin2026, claes2025, Sahay2026}.
In the BB-code architecture, the cultivated surface-code
states must additionally be transferred to the BB-code
modules through a surface-to-BB extractor, which requires
$2d_{\mathrm{factory}}-1$ physical
qubits~\cite{yoder2025tourgrossmodularquantum}.
Since the serial implementation requires at most one
active $T$-state injection at a time, we allocate one
magic-state cultivation factory to each architecture.
The runtime estimates assume that the required magic
states are available upon demand.
Furthermore, the sequential execution of controlled
rotations allows us to implement both Hamiltonians using
the native logical operations and lattice-surgery
gadgets of the BB-code architecture described in
Ref.~\cite{yoder2025tourgrossmodularquantum}, without
requiring additional resource states for parallel
gate teleportation.

Table~\ref{tab: res} summarizes the resource requirements
for projective QPE. In case (i), symmetry projection,
controlled time evolution, and the inverse quantum
Fourier transform (IQFT) are implemented without fanout
using Clifford+$T$ synthesis.
For the $6\times6$ Heisenberg model, the surface-code
implementation requires $26{,}751$ physical qubits and
$11.49$ minutes per accepted shot, whereas the BB-code
implementation requires $2{,}328$ physical qubits and
$43.59$ minutes.
For the half-filled $6\times6$ Fermi--Hubbard model,
we include both particle-number projection and spin
projection targeting the $J=0$ sector.
The corresponding physical-qubit requirements increase
to $59{,}286$ and $5{,}572$, approximately $2.2$ and
$2.4$ times those of the Heisenberg model, for the
surface-code and BB-code architectures, respectively.
The corresponding runtimes increase to $48.43$ and
$158.46$ minutes per accepted shot, respectively.

Although the serial implementation substantially reduces
the physical-qubit requirements, its execution time
remains considerable for both models.
To reduce the circuit depth, we introduce a GHZ-state
fanout circuit that distributes the control of a single
ancilla qubit across multiple ancillary qubits.
This enables controlled operations acting on disjoint
sets of target qubits to be executed simultaneously
within each interaction layer.

\subsection{With Fanout Circuit}
We employ GHZ-state fanout to parallelize controlled
operations that share a common control qubit.
We first entangle the control qubit with a GHZ register
such that each member of the register can independently
control an operation within a given interaction layer.
Controlled operations acting on disjoint sets of target
qubits can then be executed simultaneously.
During controlled time evolution, the GHZ register
remains entangled with the corresponding phase qubit
throughout the implementation of each controlled power
of the time-evolution operator.
Upon completion, we measure the GHZ control qubits
in the $X$ basis and use the parity of the measurement
outcomes to update the Pauli frame of the original
control qubit.

For the BB-code architecture, we supplement the
lattice-surgery instruction set of
Ref.~\cite{yoder2025tourgrossmodularquantum}
with transversal CNOT gates between aligned logical
qubits in different code blocks.
To enable parallel logical operations, we allocate
additional BB-code blocks for the preparation and
storage of Choi resource states implementing logical
permutations and Clifford operations.
The permutation resource states align the logical
qubits participating in each interaction layer,
allowing the corresponding transversal CNOT gates
to be executed simultaneously.
We further employ Clifford-frame tracking whenever
the required Clifford corrections can be absorbed
into subsequent measurement bases.

For both models, we employ Clifford+$T$ fallback
synthesis to approximate single-qubit rotations
with a target average gate infidelity below $10^{-7}$
per rotation.
To minimize the circuit execution time, we assume
that sufficient magic-state factories are available
to sustain the peak $T$-state consumption rate.
Specifically, we assume that a six-patch surface-code
factory delivers one accepted $\lvert T\rangle$ state
every 40 code cycles.
For the BB code, we adapt the parallel magic-state
distillation approach proposed for
$\lvert\mathrm{CCZ}\rangle$-state production in
Ref.~\cite{cain2026} to the $15$-to-$1$ magic-state
distillation protocol.
A six-block BB-code factory implements nine copies
of the distillation protocol in parallel, producing
nine accepted $\lvert T\rangle$ states every
40 code cycles under our assumed factory schedule.
For both architectures, we assume staggered factory
outputs and additional buffers for storing
ready-to-use magic states.

For the $6\times6$ Heisenberg model, the
spin-projection circuit determines the peak
$T$-state demand.
Since all 36 spins can undergo rotation synthesis
simultaneously, the circuit requires up to 36
$\lvert T\rangle$ states per code cycle.
Sustaining this consumption rate requires
$36\times40=1{,}440$ surface-code factories or
$36\times40/9=160$ BB-code factories.
Consequently, magic-state distillation occupies
$8{,}640$ surface-code patches or 960 BB-code blocks.

For the half-filled $6\times6$ Fermi--Hubbard model,
the controlled hopping circuit determines the peak
$T$-state demand. For controlled time evolution, we
employ the Derby--Klassen compact encoding with 36
orbital qubits and 13 face qubits per spin sector.
As illustrated in Fig.~14(b), we partition the 60
nearest-neighbor bonds into four hopping batches,
$H_{\mathrm{L}}$, $H_{\mathrm{U}}$,
$V_{\mathrm{L}}$, and $V_{\mathrm{R}}$.
Each batch contains 15 mutually disjoint bonds per
spin sector, comprising nine bonds within the
$2\times2$ squares and six bonds connecting adjacent
squares. This partition ensures that no two hopping
terms within a batch share an orbital or face qubit,
allowing them to be executed simultaneously.

Executing both spin sectors simultaneously gives
30 controlled hopping terms per batch. Each controlled
hopping term requires four concurrent single-qubit
rotations, resulting in 120 active rotation inputs.
The on-site interaction layer, particle-number
projection, and $J_z$-projection layers each require
up to 72 simultaneous rotation inputs. The intervening
spin-rotation layers act on 36 disjoint pairs of spin
orbitals. Consequently, including the additional spin
projection increases the total $T$-state consumption
and circuit runtime without increasing the peak
magic-state demand.

To facilitate local magic-state delivery as the
active hopping bonds change, our architecture
reserves 144 fixed injection positions, comprising
72 orbital qubits and their corresponding 72 GHZ
control qubits.
Provisioning all 144 injection positions requires
$144\times40=5{,}760$ surface-code factories or
$144\times40/9=640$ BB-code factories, occupying
$34{,}560$ surface-code patches or $3{,}840$ BB-code
blocks, respectively.
The fourfold increase in the factory footprint
relative to the Heisenberg model therefore arises
from both the larger number of simultaneous rotations
and the allocation of magic-state factories to every
fixed injection position.

Table~\ref{tab: res} compares the resource requirements
of projective QPE without GHZ fanout for case~(i)
and with GHZ fanout for case~(ii), using Clifford+$T$
synthesis in both cases.
For the Heisenberg model, GHZ fanout reduces the
runtime per accepted shot from $11.49\,\mathrm{min}$
to $4.478\,\mathrm{s}$ on the surface code and
from $43.59\,\mathrm{min}$ to $6.866\,\mathrm{s}$
on the BB code, corresponding to $0.65\%$ and
$0.26\%$ of the respective serial runtimes.
For the Fermi--Hubbard model, including both
particle-number and spin projection, GHZ fanout
reduces the runtime from $48.43\,\mathrm{min}$
to $6.040\,\mathrm{s}$ on the surface code and
from $158.46\,\mathrm{min}$ to $9.136\,\mathrm{s}$
on the BB code, corresponding to $0.21\%$ and
$0.096\%$ of the respective serial runtimes.

This substantial reduction in circuit depth comes
at the expense of an increased physical-qubit
requirement, primarily due to the additional
magic-state factories required to sustain parallel
$T$-state injections.
Relative to the fanout implementation, the serial
implementation requires $98.75\%$ fewer surface-code
qubits and $99.40\%$ fewer BB-code qubits for the
Heisenberg model.
For the Fermi--Hubbard model, the corresponding
reductions are $99.30\%$ and $99.64\%$, respectively.

With GHZ fanout, the surface-code architecture
achieves approximately $35\%$ and $34\%$ shorter
runtimes than the BB-code architecture for the
Heisenberg and Fermi--Hubbard models, respectively.
However, the BB-code architecture requires only
approximately $18\%$ of the physical qubits required
by the surface-code architecture for either model.
To quantify this space--time trade-off, we define
the spacetime volume as the product of the number
of physical qubits and the online execution time
per accepted shot,
\begin{equation}
    V_{\mathrm{ST}} = N_{\mathrm{phys}} t_{\mathrm{shot}}.
\end{equation}
Under this metric, the BB-code implementation with
GHZ fanout requires only $27.7\%$ and $27.4\%$ of
the corresponding surface-code spacetime volume
for the Heisenberg and Fermi--Hubbard models,
respectively.
Without GHZ fanout, the corresponding fractions
are $33\%$ and $30.8\%$.
These results demonstrate the potential advantage
of high-rate quantum LDPC codes in reducing the
overall spacetime cost of fault-tolerant projective
QPE under the architectural assumptions considered
here.

\subsection{Time Overhead Improvement using STAR}

\begin{figure}[t]
\centering
\includegraphics[width=1.0\linewidth]{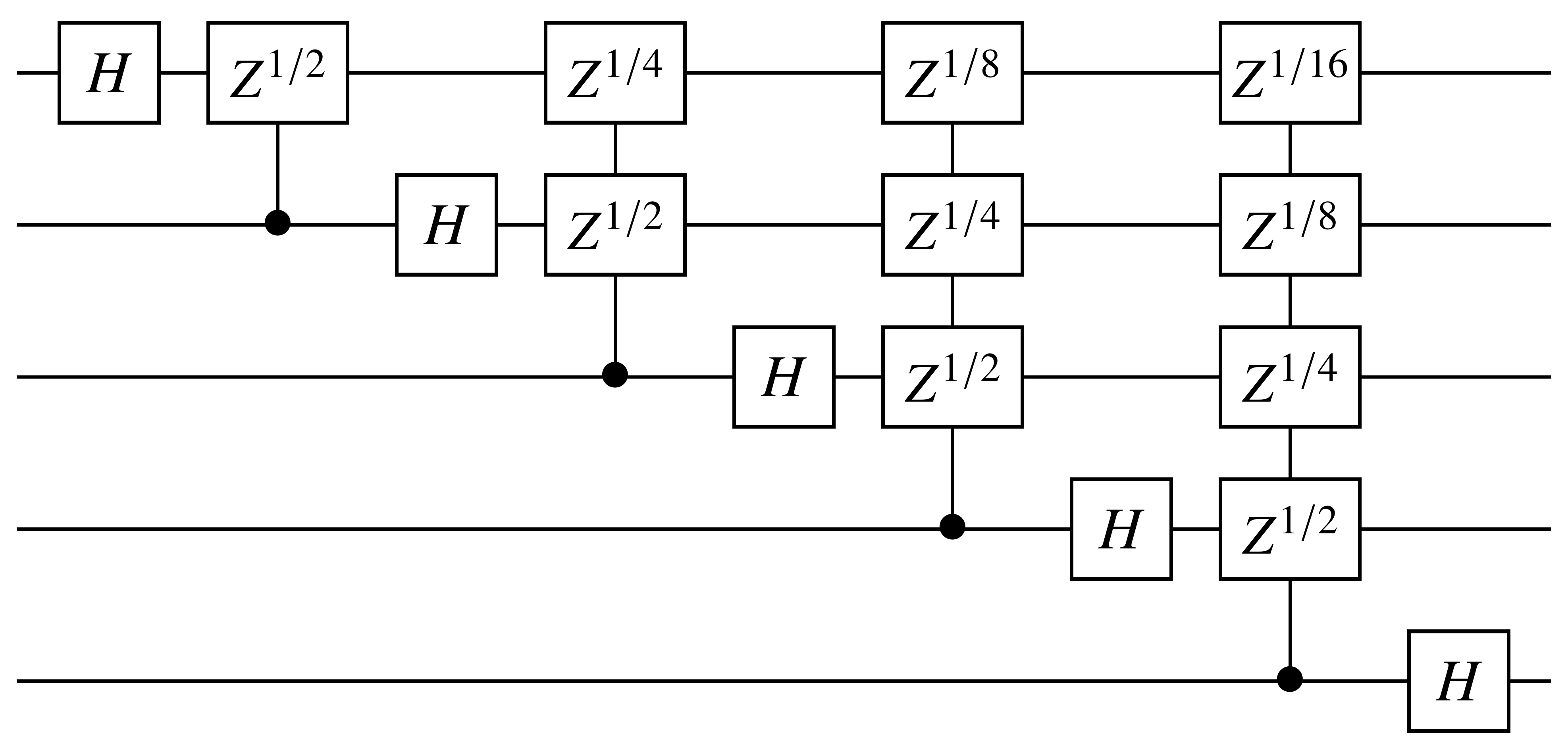}
\caption{\textbf{The quantum Fourier transform
(QFT) with fanout. (Five qubits)} The circuit contains five Hadamard gates and ten
controlled phase gates. In each vertical column, one qubit controls
a phase gate on every target above it. A target $k$ wires above the
control receives $Z^{1/2^k}=\mathrm{diag}(1,e^{i\pi/2^k})$ when the
control is in $\lvert1\rangle$. GHZ fanout allows the gates in each
column to act on their targets in parallel. The final swaps are
omitted, leaving the output in bit-reversed order.}  
\label{fig:qft}
\end{figure}

\begin{figure}[t]
\centering
\includegraphics[width=1.0\linewidth]{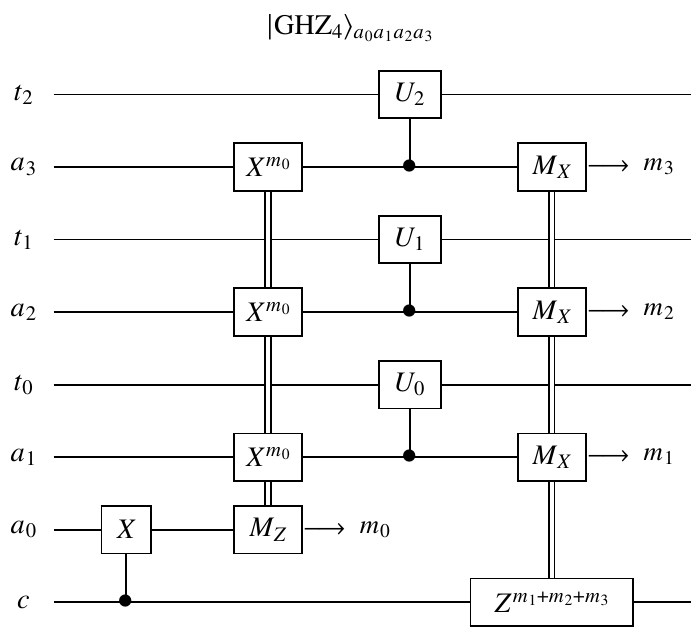}
\caption{\textbf{GHZ-state fanout circuit for parallel implementation of
controlled unitaries.}
Multiple controlled unitaries $U_i$ sharing a common control qubit
$c$ are applied simultaneously to distinct target qubits $t_i$
using a GHZ resource state prepared on the ancilla qubits $a_i$.
A CNOT gate first couples the control qubit $c$ to the ancilla
$a_0$, followed by a $Z$-basis measurement of $a_0$.
The measurement outcome $m_0$ determines the conditional Pauli
corrections $X^{m_0}$ on the remaining ancillas, each of which
subsequently controls a unitary $U_i$ acting on its corresponding
target qubit $t_i$. Finally, the remaining ancillas are measured
in the $X$ basis, and the parity of their measurement outcomes
determines the Pauli correction $Z^{m_1+m_2+m_3}$ on the original
control qubit $c$. This final correction can be incorporated into
the Pauli frame without additional quantum operations.}  
\label{fig:dfan}
\end{figure}

In our Clifford+$T$ implementation of projective QPE,
the synthesis of single-qubit rotations in controlled
time evolution dominates the overall circuit runtime.
The small Trotter step allows us to implement these
rotations using the STAR architecture, whose
repeat-until-success protocol requires approximately
two resource-state injections per rotation on average.
At a fixed physical error rate, the angle-dependent
contribution to the logical error of STAR-based
rotations scales approximately linearly with the
magnitude of the rotation angle in the small-angle
regime. We therefore employ STAR for controlled time
evolution while retaining Clifford+$T$ synthesis for
the larger rotation angles required in symmetry
projection and the inverse quantum Fourier transform
(IQFT).

Although STAR substantially reduces the total number
of $T$ states consumed, the number of required
magic-state factories is determined by the peak
$T$-state consumption rate. For example, the parallel
spin-projection circuit for the 36-spin Heisenberg
model requires up to 36 $T$ states per code cycle,
even when controlled time evolution is implemented
using STAR. Similarly, the particle-number and
spin-projection circuits for the Fermi--Hubbard
model require up to 72 simultaneous $T$-state
injections. To further reduce the physical-qubit
requirements, we therefore consider a partially
serial implementation that retains GHZ-state fanout
and STAR for controlled time evolution while
executing symmetry projection and the IQFT without
fanout. Serializing these two stages increases their
execution time but substantially reduces the peak
$T$-state demand and the corresponding magic-state
factory footprint.

Table~\ref{tab: res} illustrates the effect of
replacing Clifford+$T$ synthesis with STAR for
controlled time evolution while retaining fanout
throughout the circuit [case~(iii) versus case~(ii)].
For the Heisenberg model, STAR reduces the runtime
per accepted shot by $68.6\%$ on the surface code
and $67.1\%$ on the BB code, reaching
$1.407\,\mathrm{s}$ and $2.260\,\mathrm{s}$,
respectively. Since the parallel spin-projection
circuit continues to determine the peak $T$-state
demand, both architectures retain the same number
of $T$-state factories. The additional STAR
angle-state factories slightly increase the total
physical-qubit requirements to $2{,}205{,}873$
and $398{,}034$ for the surface-code and BB-code
architectures, respectively.

For the Fermi--Hubbard model, the controlled hopping
layers determine the peak $T$-state demand in
case~(ii). Replacing Clifford+$T$ synthesis with
STAR for these layers therefore reduces both the
circuit runtime and the number of required
magic-state factories. The runtime per accepted shot
decreases by $81.9\%$ on the surface code and
$81.2\%$ on the BB code, reaching
$1.094\,\mathrm{s}$ and $1.718\,\mathrm{s}$,
respectively. The corresponding physical-qubit
requirements decrease by $41.1\%$ and $39.6\%$,
respectively.

Case~(iv) further reduces the magic-state factory
footprint by executing symmetry projection and the
IQFT serially while retaining fanout and STAR for
controlled time evolution. Relative to case~(iii),
this approach reduces the physical-qubit requirements
of the surface-code and BB-code architectures by
$84.4\%$ and $82.4\%$, respectively, for the
Heisenberg model, and by $74.8\%$ and $70.7\%$,
respectively, for the Fermi--Hubbard model.

Relative to the Clifford+$T$ fanout implementation
in case~(ii), case~(iv) reduces the runtime by
$52.3\%$ on the surface code and $27.4\%$ on the
BB code for the Heisenberg model. For the
Fermi--Hubbard model, the corresponding runtime
reductions are $51.2\%$ and $17.1\%$, respectively.
The smaller runtime improvement for the
Fermi--Hubbard model, particularly on the BB-code
architecture, arises from the additional cost of
serial spin projection. Each spin-projection filter
acts on 72 spin orbitals, and the intervening
spin rotations require two-qubit operations between
the spin-up and spin-down orbitals at each lattice
site. These operations introduce a substantial
runtime overhead when executed serially.

Finally, in case~(iv), the BB-code architecture
requires $79.7\%$ fewer physical qubits than the
surface-code architecture for the Heisenberg model
and $78.4\%$ fewer for the Fermi--Hubbard model.
The corresponding BB-code runtimes are $2.34$
and $2.57$ times those of the surface-code
architecture, respectively. These results highlight
the trade-off between physical-qubit requirements
and execution time, as well as the importance of
selectively parallelizing different stages of
projective QPE.      

\begin{table*}[t]
\label{tab:pqpe-resource-comparison}
\begin{ruledtabular}
\begin{tabular}{ccccc}
    \multicolumn{5}{c}{\textbf{$6 \times6$ $2$D Heisenberg model}}\rule[-6pt]{0pt}{18pt}\\
    \hline
\rule[-6pt]{0pt}{30pt}Case
&
\shortstack{Surface-code\\physical qubits}
&
\shortstack{Surface-code\\runtime (per shot)}
&
\shortstack{BB-code\\physical qubits}
&
\shortstack{BB-code\\runtime (per shot)}
\\
\hline

\rule[-11pt]{0pt}{28pt}$\vcenter{\hbox{\shortstack{(i) No fanout\\Clifford+$T$}}}$
&
26,751
&
$11.49\,\mathrm{mins}$
&
2,328
&
$43.59\,\mathrm{mins}$
\\

\rule[-11pt]{0pt}{28pt}$\vcenter{\hbox{\shortstack{(ii) Fanout\\Clifford+$T$}}}$
&
2,136,465
&
$4.478\,\mathrm{s}$
&
385,938
&
$6.866\,\mathrm{s}$
\\

\rule[-11pt]{0pt}{28pt}$\vcenter{\hbox{\shortstack{(iii) Fanout throughout\\STAR evolution}}}$
&
2,205,873
&
$1.407\,\mathrm{s}$
&
398,034
&
$2.26\,\mathrm{s}$
\\

\rule[-11pt]{0pt}{28pt}$\vcenter{\hbox{\shortstack{(iv) Serial projection/IQFT\\Fanout STAR evolution}}}$
&
344,871
&
$2.135\,\mathrm{s}$
&
69,930
&
$4.985\,\mathrm{s}$
\\
\hline
\multicolumn{5}{c}{\textbf{$6 \times6$ $2$D Fermi Hubbard model}}\rule[-6pt]{0pt}{18pt}\\
    \hline

\rule[-11pt]{0pt}{28pt}$\vcenter{\hbox{\shortstack{(i) No fanout\\Clifford+$T$}}}$
&
59,286
&
$48.43\,\mathrm{mins}$
&
5,572
&
$158.46\,\mathrm{mins}$
\\

\rule[-11pt]{0pt}{28pt}$\vcenter{\hbox{\shortstack{(ii) Fanout\\Clifford+$T$}}}$
&
8,476,211
&
$6.04\,\mathrm{s}$
&
1,535,058
&
$9.136\,\mathrm{s}$
\\

\rule[-11pt]{0pt}{28pt}$\vcenter{\hbox{\shortstack{(iii) Fanout throughout\\STAR evolution}}}$
&
4,988,459	
&
$1.094\,\mathrm{s}$
&
927,234
&
$1.718\,\mathrm{s}$
\\

\rule[-11pt]{0pt}{28pt}$\vcenter{\hbox{\shortstack{(iv) Serial projection/IQFT\\Fanout STAR evolution}}}$
&
1,256,333
&
$2.948\,\mathrm{s}$
&
271,422
&
$7.572\,\mathrm{s}$
\\
\end{tabular}
\caption{
\textbf{Fault tolerant resource estimates for projective QPE on the 36-spin
$6\times6$ Heisenberg model and Fermi Hubbard model.}
Surface-code and BB-code cycle times are
$1\,\mu\mathrm{s}$ and $1.5\,\mu\mathrm{s}$, respectively.
Runtimes include projection, controlled evolution, and IQFT.
STAR is used only for controlled evolution; projection and
IQFT always use Clifford+$T$. The runtime estimation indicates the execution time for each shot. For the Fermi--Hubbard model, all four cases include
particle-number projection onto $N_e=36$ and spin
projection targeting $J=0$. The one-time conversion
from the Jordan--Wigner to the Derby--Klassen encoding
is excluded from the reported runtime. Rejected projection attempts are not included.
}
\label{tab: res}
\end{ruledtabular}

\end{table*}

\section{Conclusion and Outlook}

In this work, we investigated how knowledge of the physical properties of a quantum system can be used to improve ground-state energy estimation on quantum computers. We combined the symmetry projection algorithm with quantum phase estimation and its iterative version. The main idea is that if the symmetry of the ground state is known, there is no need to perform phase estimation on states belonging to other symmetry sectors.

While the projection algorithm was previously formulated for spin systems, in this work we extended it to fermionic systems, where both spin and charge degrees of freedom need to be taken into account. This required a reformulation of the spin filters and rotations, as well as the introduction of an additional particle-number projection for initial states that do not have a definite particle number.

We demonstrated this approach for two many-body systems, the antiferromagnetic Heisenberg model and the Fermi-Hubbard model. For the Heisenberg model on a $2\times4$ lattice, the projection onto the total spin $J=0$ sector increased the ground-state fidelity from $36.7\%$ to $91.8\%$. For the Fermi-Hubbard model on a $2\times2$ lattice, the combination of particle-number and spin projections increased the fidelity from $13.7\%$ to $97.8\%$. Our extension to fermionic systems also showed that the choice of the initial state remains important. While the projection can remove unwanted symmetry contributions, it cannot generate charge configurations that are absent from the initial state. We further showed that the projection for the Fermi-Hubbard model can be implemented using both the Jordan-Wigner and Derby-Klassen encodings, obtaining equivalent numerical results.

An important observation is that the projection does not increase the overall probability of obtaining the ground state in the ideal limit. Instead, it allows us to identify and reject unsuccessful runs before performing the computationally more demanding phase estimation. The benefit of the projection therefore depends on its success probability and computational cost relative to the cost of phase estimation. We also found that QPE and IQPE yield identical energy distributions when depolarizing noise is restricted to the active estimation qubit. For both physical systems, additional depolarization of idle estimation qubits reduces the probability of resolving the ground-state energy in standard QPE, both before and after projection. IQPE avoids this contribution through the reuse of a single ancilla, suggesting a potential advantage in quantum architectures where maintaining coherence across multiple estimation qubits is challenging.

To investigate the feasibility of the proposed approach on future quantum computers, we estimated the physical-qubit requirements and execution times for both models on $6\times6$ lattices using surface-code and bivariate bicycle (BB)-code architectures. Our results show that parallelizing controlled time evolution through GHZ-state fanout can reduce the execution time per accepted shot from tens of minutes to a few seconds, although at the cost of a substantially larger number of physical qubits. Replacing Clifford+$T$ synthesis with STAR-based rotations during controlled time evolution further reduces the execution time. However, parallelizing every part of the algorithm is not necessarily the most efficient approach. Performing the symmetry projection and inverse quantum Fourier transform serially, while retaining parallel STAR-based controlled time evolution, provides a more balanced trade-off between execution time and physical-qubit requirements. Across the considered implementations, the BB code requires fewer physical qubits than the surface code, but leads to longer execution times.

These results show that improving quantum algorithms for many-body simulations is not only a matter of reducing the number of gates or qubits. The physical properties of the system, the choice of the initial state, the fermionic encoding, and the underlying quantum computing architecture all play an important role. In future work, it would be interesting to study the ground-state fidelity after projection for larger systems and investigate how noise throughout the entire circuit affects the results. The total computational cost should also be evaluated, taking into account unsuccessful projection attempts. It would also be interesting to extend the approach to other many-body systems for which the symmetry of the desired eigenstate is known. Moreover, it would be also interesting to explore other Fault tolerant techniques or architectures~\cite{ismail2026fastparallelhighratestar,bhardwaj2026highrateqldpcprocessors}. For instance, the fault tolerant $\sqrt{T}$ gate could speed up $50\%$~\cite{Kliuchnikov2023shorterquantum,chen2026efficientmagicstatecultivation}.  

\section{Author contributions and large language model disclosure}

All authors contributed to the research, discussion of the results, and preparation of the manuscript. All authors reviewed and approved the final manuscript. The idea for this project was created by humans. ChatGPT 5.6 Sol and ChatGPT 6 Astra were used for fault-tolerant resource estimation.

\section{Acknowledgement}
We would like to gratefully acknowledge Minjoon Park for his contributions at the beginning of the project. This work resulted from a collaboration within the Qiskit Advocate Mentorship Program (QAMP) 2025, an initiative of the Qiskit Advocate Program that supports community growth and collaboration through three month projects carried out under the guidance of mentors. This work was supported by the Ministry of Education, Youth and Sports of the Czech Republic through the e-INFRA CZ (ID:90254). IM acknowledges financial support from the Research and Innovation Authority projects 09I03-03-V04-00425 and 09I03-03-V04-00685.

\appendix  

\section{Many Body Physics Models}
Here, we give more details about each many body physics model simulated for projective QPE. 

\subsection{Heisenberg Model}

The quantum Heisenberg model, introduced by Werner Heisenberg in 1928~\cite{Heisenberg1928ZurTD}, describes spin interactions in all three spatial directions ($X, Y, Z$). The Hamiltonian for a lattice of $N$ spins with nearest-neighbour bonds is
\[
H = -\sum_{\langle i,j\rangle}
\left(
\mathcal{J}_x \sigma_i^x \sigma_j^x
+ \mathcal{J}_y \sigma_i^y \sigma_j^y
+ \mathcal{J}_z \sigma_i^z \sigma_j^z
\right)
- h \sum_{i=1}^{N} \sigma_i^z .
\]
 Here, $\mathcal{J}_x, \mathcal{J}_y, \mathcal{J}_z$ are the coupling strengths between neighboring spins, and $h$ is the strength of an external magnetic field applied along the $Z$ axis.

\subsubsection{XXX Heisenberg Model}

When all coupling constants are equal ($\mathcal{J}_x = \mathcal{J}_y = \mathcal{J}_z = \mathcal{J}$), the system is called the XXX model or isotropic Heisenberg model. The Hamiltonian simplifies to
\[
H_{\mathrm{XXX}} = -\mathcal{J}\sum_{\langle i,j\rangle} \vec{\sigma}_i\cdot\vec{\sigma}_j - h\sum_{i=1}^{N}\sigma_i^z ,
\]
where $\vec{\sigma}_i = (\sigma_i^x, \sigma_i^y, \sigma_i^z)$ is the vector of Pauli matrices acting on the $i$-th qubit. 

The XXX model at $h = 0$ exhibits continuous
$SU(2)$ symmetry, meaning it is invariant under any identical rotation
applied to all qubits. This symmetry implies conservation of the total spin $J^2$ and its projection $J_z = \frac{1}{2}\sum_i \sigma_i^z$, so that the eigenstates can be classified by the quantum numbers $J$ and $M$. This is the property used by the projection algorithm.

The $J=0$ projection is meaningful only for the antiferromagnetic case.
For ferromagnetic coupling ($\mathcal{J} > 0$), the ground state lies in
the maximal-spin sector $J = N/2$, so projecting onto $J = 0$ would
remove the ground state itself. For antiferromagnetic coupling
($\mathcal{J} < 0$) on a bipartite lattice with equal sublattices, the ground state at
$h = 0$ is a total-spin singlet with $J = 0$~\cite{LiebMattis1962}.


Throughout this work, we consider the isotropic
antiferromagnetic Heisenberg model with
$\mathcal{J}=-2$ and $h=0$. Accordingly, the
Hamiltonian reduces to
\begin{equation}
    H_{\mathrm{XXX}}
    = 2\sum_{\langle i,j\rangle}
    \left(X_iX_j+Y_iY_j+Z_iZ_j\right).
    \label{eq:heisenberg_xxx}
\end{equation}
We adopt the same exchange coupling and zero-field
condition for both the numerical simulations and the
fault-tolerant resource estimates presented in
Sec.~IV.

\subsection{Fermi-Hubbard Model}

The Fermi-Hubbard model, introduced by John Hubbard in 1963, describes interacting electrons on a lattice and serves as a fundamental model for strongly correlated systems. 

The Hamiltonian is given by

\begin{equation}
\mathcal{H} = -t \sum_{\langle i,j \rangle, \sigma} \left(a_{i\sigma}^\dagger a_{j\sigma} + a_{j\sigma}^\dagger a_{i\sigma} \right) + U \sum_{i} n_{i\uparrow} n_{i\downarrow},
\label{eq: fh_md}
\end{equation}
where $a_{i\sigma}^\dagger$ and $a_{i\sigma}$ are fermionic creation and annihilation operators, and $n_{i\sigma} = a_{i\sigma}^\dagger a_{i\sigma}$ is the number operator. The first term describes hopping between neighboring sites with amplitude $t$, while the second term represents the on-site interaction of strength $U$.

The interplay between electron hopping and on-site interactions leads to various physical behaviors, including a transition from a metallic to a Mott insulating phase at half-filling. Due to strong correlations, the model is difficult to solve classically for large systems and is therefore a key target for quantum simulation~\cite{Stanisic2022}.

To simulate the Fermi-Hubbard model on a quantum computer, fermionic operators must be mapped to qubits. A common approach is the Jordan--Wigner transformation, where fermionic operators are expressed in terms of Pauli matrices.

\section{Quantum Phase Estimation Algorithms}

\subsection{Quantum Phase Estimation (QPE)}

Quantum Phase Estimation (QPE) is a fundamental quantum algorithm used to estimate the eigenvalues of a unitary operator. It has wide-ranging applications in quantum simulation, quantum chemistry, and algorithms such as Shor’s factoring. The central objective of QPE is to determine the phase associated with an eigenvalue of a unitary operator.

Consider a unitary operator $U$ and one of its eigenstates $|\psi\rangle$, satisfying
\begin{equation}
U|\psi\rangle = e^{2\pi i \phi}|\psi\rangle,
\end{equation}
where $\phi \in [0,1)$ is the phase to be estimated. The QPE algorithm extracts this phase and expresses it as a binary fraction with finite precision.

The standard implementation of QPE employs two quantum registers: a control register consisting of $m$ qubits initialized in the state $|0\rangle^{\otimes m}$, and a target register initialized in the eigenstate $|\psi\rangle$. The algorithm begins by applying Hadamard gates to all qubits in the control register, creating an equal superposition of computational basis states. This superposition enables parallel phase accumulation across all basis states.

Subsequently, a sequence of controlled unitary operations of the form controlled-$U^{2^j}$ is applied, which entangles the control register with the phase of the eigenvalue. As a result, the combined system evolves into a state in which the phase information is encoded in the relative phases of the control register amplitudes. An inverse Quantum Fourier Transform (QFT$^{-1}$) is then applied to the control register, effectively converting the phase information into a measurable binary representation.

Upon measurement, the control register yields an $m$-bit approximation of the phase $\phi$, which can be expressed in binary form as
\begin{equation}
\phi = 0.\phi_1 \phi_2 \phi_3 \dots \phi_m.
\end{equation}
The precision of the estimate increases with the number of qubits in the control register, although this also increases the circuit depth and resource requirements.

QPE is particularly useful in quantum simulation, where one is interested in determining eigenvalues of a Hamiltonian $H$. In such cases, a unitary operator is constructed as
\begin{equation}
U = e^{-iH\tau}.
\end{equation}
Applying QPE to this operator allows the extraction of the corresponding energy eigenvalue through the relation
\begin{equation}
E = - \frac{2\pi \phi}{\tau}.
\end{equation}
This establishes QPE as a powerful tool for estimating physical observables such as energy spectra.

\subsection{Iterative Quantum Phase Estimation (IQPE)}

Iterative Quantum Phase Estimation (IQPE) is a resource-efficient variant of the standard QPE algorithm that significantly reduces the number of required qubits. Instead of using an $m$-qubit control register, IQPE utilizes a single control qubit and determines the phase iteratively, one bit at a time. This makes the algorithm particularly suitable for near-term quantum devices with limited qubit availability.

The key idea behind IQPE is to decompose the phase into its binary representation,
\begin{equation}
\phi = 0.\phi_1 \phi_2 \dots \phi_m,
\end{equation}
and extract each bit sequentially through repeated circuit executions. Each iteration is designed to determine a specific bit of the phase, with classical feedback incorporated from previously measured bits to refine subsequent measurements.

In each iteration, the control qubit is initialized in an equal superposition state. A controlled unitary operation of the form controlled-$U^{2^k}$ is then applied, where the exponent depends on the bit being estimated. This step encodes the phase information onto the control qubit through the phase kickback mechanism. To isolate the desired bit, a phase correction rotation is applied, which compensates for the contributions of previously determined bits. This correction ensures that earlier measurement outcomes do not interfere with the current estimation.

After the phase correction, a Hadamard gate is applied to the control qubit, followed by measurement. The measurement outcome yields one bit of the phase, and the process is repeated for subsequent bits until the desired precision is achieved. The final phase estimate is reconstructed from the sequence of measured bits as
\begin{equation}
\phi \approx 0.\phi_1 \phi_2 \dots \phi_n.
\end{equation}

IQPE relies fundamentally on the phase kickback effect, where the eigenphase of the unitary operator is transferred to the control qubit during controlled operations. The iterative structure of the algorithm allows for a reduction in quantum resources, but introduces a trade-off in the form of increased circuit repetitions and sensitivity to accumulated errors.

Despite these limitations, IQPE offers several practical advantages. It requires only a single ancilla qubit, reduces circuit width, and enables hybrid quantum-classical processing through iterative feedback. These features make it especially attractive for implementation on noisy intermediate-scale quantum (NISQ) devices.

In the context of quantum simulation, the phase obtained from IQPE can be directly related to physical observables such as energy eigenvalues through the relation established previously. Consequently, IQPE serves as a practical and scalable alternative for phase estimation in resource-constrained quantum computing environments.

\begin{figure}[t]
\centering
\includegraphics[width=\linewidth]{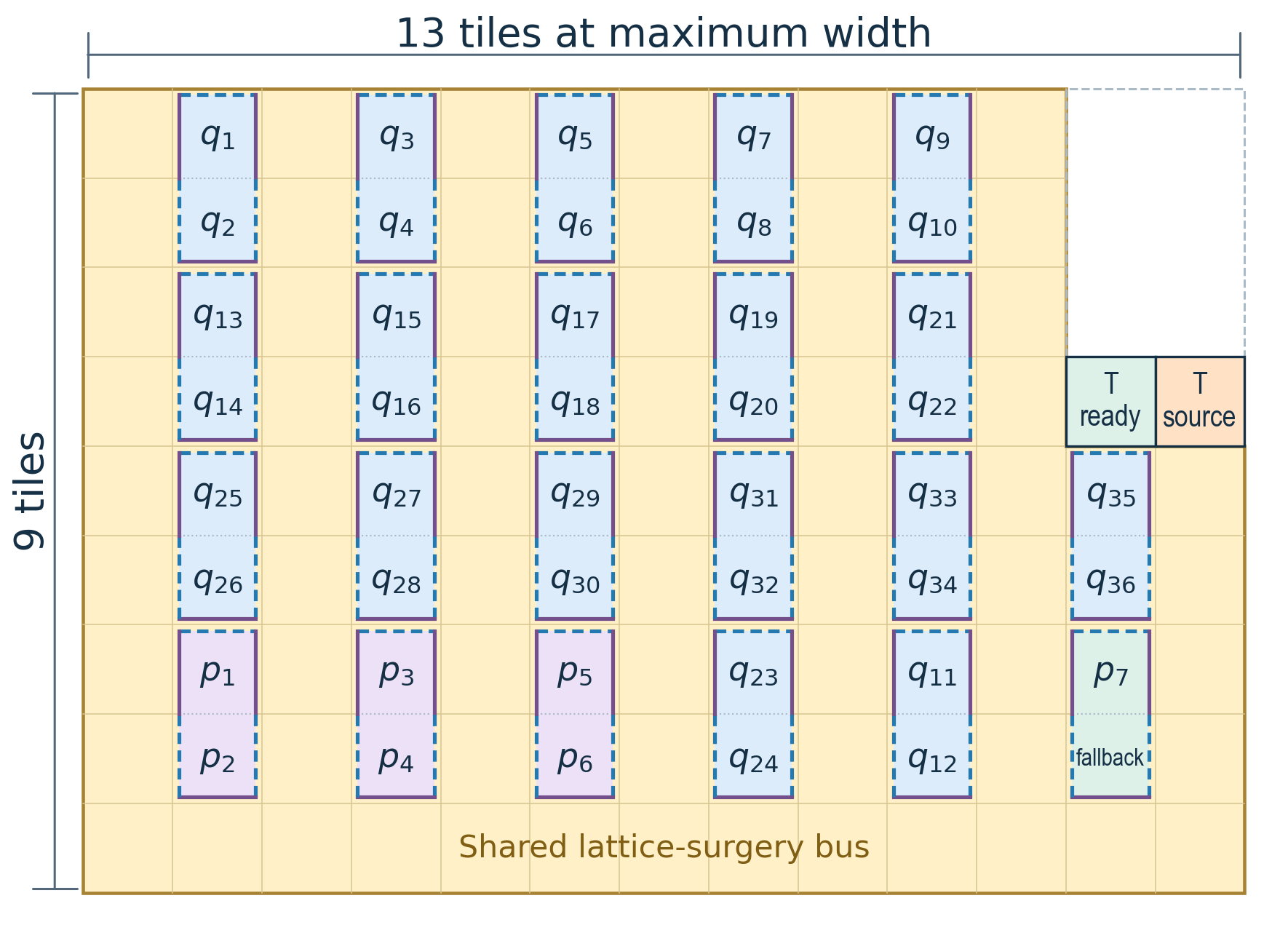}
\caption{\textbf{The surface-code layout for projective QPE without fanout on the \(6\times6\) Heisenberg lattice.} Adapted from Litinski’s fast data block, the layout uses 22 two-qubit patches to encode 36 spins $(q_1,\ldots,q_{36})$, seven ancillas $(p_1,\ldots,p_7)$ shared between spin projection and phase estimation, and one ancilla for fallback rotation synthesis. Dashed blue and solid purple edges mark \(X\) and \(Z\) boundaries, respectively. Yellow corridors connect the patches to the shared lattice-surgery bus. The core occupies 109 tiles, with 44 for the encoded registers and 65 for surgery and routing. The upper-right cutout holds a \(T\)-state cultivation source and a buffer for one ready \(T\) state. Allocating one tile to each gives 111 tiles, corresponding to an estimated 26,751 physical qubits at 241 qubits per tile.}  
\label{fig:Sf_layer_1}
\end{figure}

\section{Detailed fault tolerant resource estimation}
Here, we provide more details about how the fault tolerant resource of projective QPE implementation is estimated for the surface code and BB code architecture respectively.
\subsection{Surface code}
The rotated surface code is a planar CSS code with alternating $X$- and $Z$-type checks on a square array of data qubits. Bulk checks have weight four while boundary checks have weight two. Appropriate open boundaries leave one encoded qubit. Logical X and Z can be represented by crossing strings connecting their respective boundary pairs; they anticommute because their supports intersect an odd number of times \cite{Fowler2012,Horsman_2012}. For the odd-distance square patch used here,
\[
n_{\rm data}=d^2,
\qquad
n_{\rm checks}=d^2-1,
\qquad
[[n,k,d]]=[[d^2,1,d]].
\]

At \(d=11\), there are 121 data qubits and 120 independent checks, 60 of each Pauli type. Assigning one dedicated syndrome qubit per check gives \(121+120=241\) physical qubits per memory patch. Additional patches, routing space, injection hardware, and resource storage must be counted separately. The local parity checks on the surface code enable us to implement a syndrome measurement cycle on the square lattice structure with nearest neighbor coupling. 
\cite{Fowler2012,Horsman_2012}.

Lattice surgery temporarily modifies checks along patch
boundaries so that a joint logical parity, such as
\(\bar Z_A\bar Z_B\) or \(\bar X_A\bar X_B\), can be inferred
while preserving the unmeasured logical information.
Combining parity measurements with an ancilla patch and
feedforward implements entangling logical operations
\cite{Horsman_2012}. In time-based surface-code accounting, surgery
commonly occupies order \(d\) syndrome rounds to protect its
outcome against measurement faults \cite{Litinski2019}.

We consider a fast surface code block architecture based on ref~\cite{Litinski2019} for the serial operation implementation. As Fig~\ref{fig:Sf_layer_1} shows, there are $36$ logical qubits representing the $6 \times 6$ Heisenberg model lattice and $7$ logical qubits for the phase estimation calculation. Since we consider Clifford+T fallback synthesis~\cite{Kliuchnikov2023shorterquantum}, which has empirical mean $T$-count $\log(\frac{1}{\epsilon})$ which is better than only Clifford+$T$ with $T$ count around $3\log(\frac{1}{\epsilon})$, an additional logical qubit is required to do fallback synthesis. Moreover, we also consider $65$ additional logical qubits for the lattice surgery route, additional one for cultivation, and one buffer. 

For the parallel QPE (with fanout circuit), we consider the transversal CNOT gates with one following cycle of stabilizer measurement. We also use transversal CNOTs to teleport magic states. Moreover, with the GHZ state and feed-forward fanout circuit, we can parallelize many controlled time evolving unitaries. However, implementation of this circuit on the superconducting hardware is very challenging due to its fixed connectivity. In contrast, the trapped ion and neutral atom devices are more favorable for this implementation. The corresponding moving time or transporting time is dependent on the atom or ion layout. Thus, we do not include these times in our runtime estimation.   

\begin{table*}[t]
\label{tab:pqpe-surface-qubit-breakdown}
\renewcommand{\arraystretch}{1.15}

\begin{ruledtabular}
\begin{tabular}{lrrrr}
\multicolumn{5}{c}{\textbf{2D Heisenberg model}} \\
\hline
\rule[-6pt]{0pt}{28pt}Resource
& \shortstack{(i) No fanout\\Clifford+$T$}
& \shortstack{(ii) Fanout\\Clifford+$T$}
& \shortstack{(iii) Fanout\\STAR evolution}
& \shortstack{(iv) Partially serial\\Fanout + STAR} \\
\hline
System register                    & 36  & 36    & 36    & 36    \\
Phase register       & 7   & 7     & 7     & 7     \\
Fallback-synthesis ancillas        & 1   & 36    & 36    & 1     \\
Other serial-core tiles            & 65  & ---   & ---   & 89    \\
GHZ output banks ($2\times37$)     & 0   & 74    & 74    & 74    \\
Reusable GHZ parity-check ancillas & 0   & 36    & 36    & 36    \\
Ready-$T$ buffer                   & 1   & 36    & 36    & 36    \\
Direct $T$ cultivation source      & 1   & 0     & 0     & 0     \\
15-to-1 factory cores              & 0   & 8,640 & 8,640 & 864   \\
STAR angle-state supply ($36\times8$)
                                   & 0   & 0     & 288   & 288   \\
\hline
Total tile equivalents             & 111 & 8,865 & 9,153 & 1,431 \\
\textbf{Physical qubits}
& \textbf{26,751}
& \textbf{2,136,465}
& \textbf{2,205,873}
& \textbf{344,871} \\
\hline
\multicolumn{5}{c}{\textbf{$6 \times 6$ $2$D Fermi Hubbard model}} \\
\hline
\rule[-6pt]{0pt}{28pt}Resource
& \shortstack{(i) No fanout\\Clifford+$T$}
& \shortstack{(ii) Fanout\\Clifford+$T$}
& \shortstack{(iii) Fanout\\STAR evolution}
& \shortstack{(iv) Partially serial\\Fanout + STAR} \\
\hline
System register                    & 72  & 72    & 72    & 72    \\
Face qubits (13 per spin sector)   & 26  & 26    & 26    & 26    \\
Phase register       & 7   & 7     & 7     & 7     \\
Fallback-synthesis ancillas        & 1   & 144    & 72    & 1     \\
Other serial-core tiles            & 138  & ---   & ---   & 137    \\
GHZ output banks ($2\times73$)     & 0   & 146    & 146  & 146    \\
Reusable GHZ parity-check ancillas & 0   & 72    & 72    & 72    \\
Ready-$T$ buffer                   & 1   & 144    & 144    & 144    \\
Direct $T$ cultivation source      & 1   & 0     & 0     & 0     \\
15-to-1 factory cores              & 0   & 34,560 & 19,008 & 3,456   \\
STAR angle-state supply ($144\times8$)
                                   & 0   & 0     & 1,152   & 1,152   \\
\hline
Total tile equivalents             & 246 & 35,171 & 20,699 & 5,213 \\
\textbf{Physical qubits}
& \textbf{59,286}
& \textbf{8,476,211}
& \textbf{4,988,459}
& \textbf{1,256,333} \\
\end{tabular}
\end{ruledtabular}
\caption{\textbf{Surface-code resource requirements for projective QPE
on the $6\times6$ Heisenberg and Fermi--Hubbard models.}
Resource counts are expressed in distance-$11$ tile equivalents,
with each tile contributing $2d^2-1=241$ physical qubits.
The Heisenberg model requires 36 system qubits, whereas the
half-filled Fermi--Hubbard model requires 72 spin-orbital qubits
and 26 additional face qubits for the Derby--Klassen compact
encoding. Both models use seven phase-estimation qubits.
In cases (iii) and (iv), STAR is employed exclusively for
controlled time evolution. Symmetry projection and the inverse
QFT use Clifford+$T$ synthesis in all four cases and are
implemented serially in cases (i) and (iv).
The additional serial-core allocations in cases (i) and (iv)
are 65 and 89 tiles for the Heisenberg model and 138 and 137
tiles for the Fermi--Hubbard model, respectively.
Dashes indicate that no separate routing area is allocated.
Each $15$-to-$1$ magic-state factory occupies six tiles and
is assumed to produce one accepted $\lvert T\rangle$ state
every 40 code cycles. Accordingly, cases (ii)--(iv) allocate
1,440, 1,440, and 144 factories for the Heisenberg model
and 5,760, 3,168, and 576 factories for the Fermi--Hubbard
model, respectively. The STAR angle-state supply assumes
an eight-cycle refill period for both models.}
\end{table*}
\subsection{Bivariate Bicycle code}
We use the coordinate convention of Yoder et al.~\cite{yoder2025tourgrossmodularquantum}.
Label the cells of a periodic $12\times6$ grid by
$(i,j)\in\mathbb{Z}_{12}\times\mathbb{Z}_6$ and place two data qubits,
$L_{i,j}$ and $R_{i,j}$, in each cell. This gives $2\times12\times6=144$
data qubits in one BB block. Let $x$ and $y$ denote the binary permutation
matrices for unit shifts along the two coordinates. In a check row, a
monomial $x^a y^b$ selects the qubit at displacement $(a,b)$ from the
cell labeling that row. The shifts commute and satisfy $x^{12}=y^6=I$.
Define the $72\times72$ binary matrices
\[
  A=I+y+x^3y^{-1},\qquad B=I+x+x^{-1}y^{-3}.
\]
Ordering the data qubits by their $L$ and $R$ labels gives the two
stabilizer check matrices
\[
  H_X=[\,A\mid B\,],\qquad
  H_Z=[\,B^{\mathsf T}\mid A^{\mathsf T}\,].
\]
Each row of $H_X$ specifies a product of Pauli $X$ operators. For
example, the check at $(0,0)$ is
\[
\begin{aligned}
  S^X_{0,0}={}&X_{L_{0,0}}X_{L_{0,1}}X_{L_{3,5}}\\[-2pt]
              &{}\times X_{R_{0,0}}X_{R_{1,0}}X_{R_{11,3}} .
\end{aligned}
\]
Translations give the other $X$ checks. Each row of $H_Z$ specifies a
product of Pauli $Z$ operators, with the transposes reversing the
shifts. Every check acts on six data qubits. All $X$ checks commute
with all $Z$ checks because $H_XH_Z^{\mathsf T}=AB+BA=0$ over
$\mathbb{F}_2$. The code space is their common $+1$ eigenspace.

Each check matrix has 72 rows and binary rank 66, hence giving
$k=144-66-66=12$ encoded logical qubits. The minimum weight of a nontrivial
logical Pauli operator is $d=12$, yielding the gross-code parameters
$[[144,12,12]]$~\cite{bravyi2024high, yoder2025tourgrossmodularquantum}.

\begin{table}[t]
\label{tab:bb-shift-automorphisms}

\begin{ruledtabular}
\begin{tabular}{ccc}
\multicolumn{3}{c}{\textbf{ Native shifts at port $q_1$}} \\
Shift $\delta$ & $X$ support & $Z$ support \\
\hline
$x$            & $\{4,6\}$         & $\{2,3,6\}$       \\
$x^{-1}$       & $\{2,5,6\}$       & $\{2,4\}$         \\
$y$            & $\{1,2\}$         & $\{2,5\}$         \\
$y^{-1}$       & $\{3,6\}$         & $\{1,6\}$         \\
$x^3y^{-1}$    & $\{2\}$           & $\{2,3,4,5,6\}$   \\
$x^{-3}y$      & $\{2,3,4,5,6\}$   & $\{6\}$           \\
$xy^3$         & $\{1,3,5\}$       & $\{1,2,4\}$       \\
$x^{-1}y^{-3}$ & $\{1,4,6\}$       & $\{1,3,5\}$       \\
$x^3y^{-2}$    & $\{1,3,6\}$       & $\{1,2,3,4,5,6\}$ \\
$x^{-3}y^2$    & $\{1,2,3,4,5,6\}$ & $\{1,2,5\}$       \\
$x^2y^3$       & $\{3,5\}$         & $\{1,2,3,6\}$     \\
$x^{-2}y^{-3}$ & $\{1,2,5,6\}$     & $\{3,5\}$         \\

\end{tabular}
\end{ruledtabular}
\caption{\textbf{Shift automorphisms of the $[[144,12,12]]$ BB code.}
A shift $\delta=x^a y^b$ translates both data sublattices by $(a,b)$ on
the $12\times6$ torus. The 72 physical translations induce 36 distinct
logical actions because $x^6$ acts trivially on the encoded state.
The columns give the supports of $U_\delta\bar X_1U_\delta^\dagger$
and $U_\delta\bar Z_1U_\delta^\dagger$. For example, $\{4,6\}$ in the
$X$ column denotes $\bar X_4\bar X_6$. Adding six to every index gives
the action at port $q_7$ in the compiler ordering~\cite{ref12}, where
lanes 7--12 correspond to $(7,12,11,10,9,8)$ in Eq.~(34) of
Ref.~\cite{yoder2025tourgrossmodularquantum}.
}
\end{table}

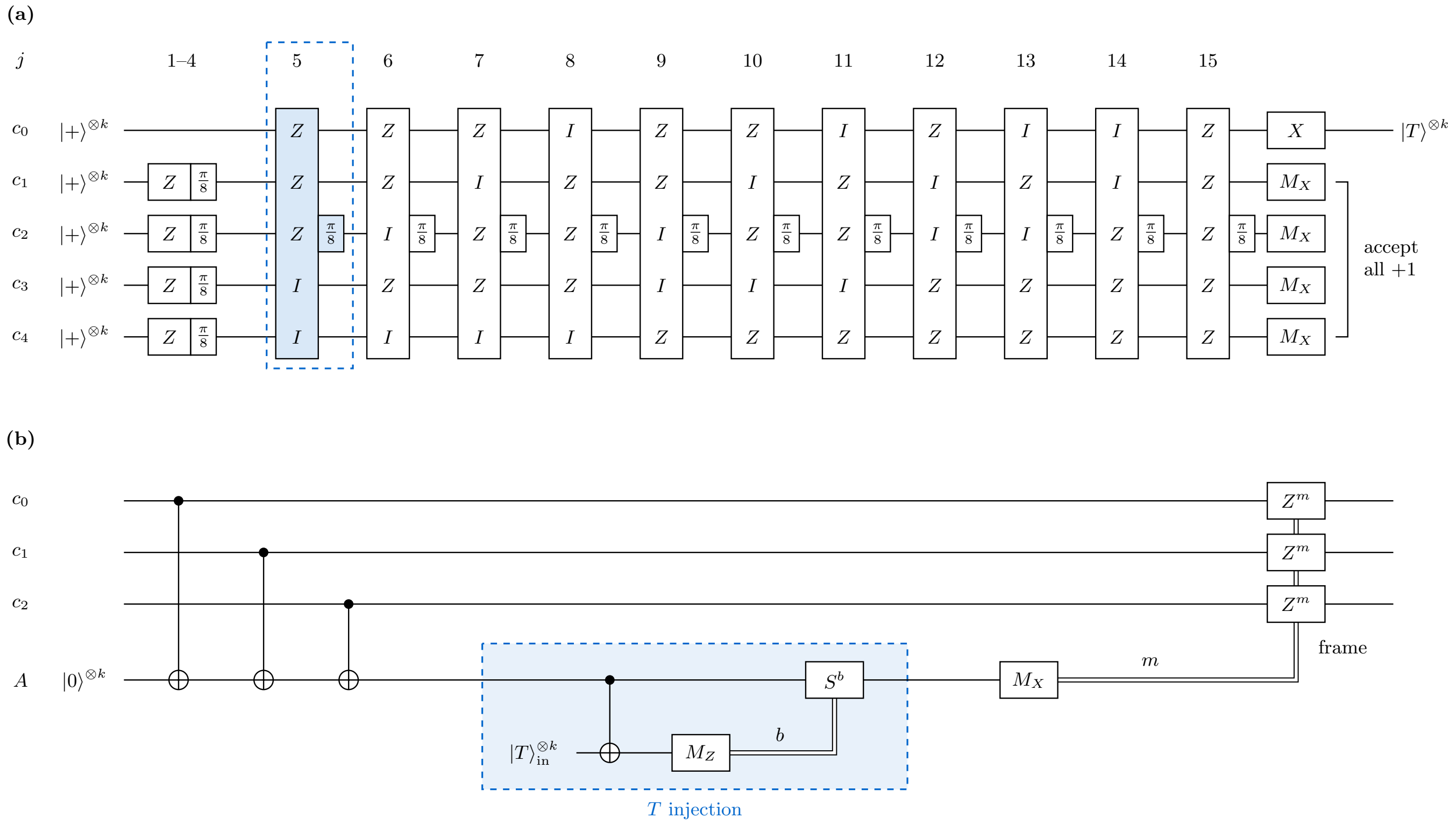
\begin{figure*}[t]
\centering
\resizebox{\textwidth}{!}{%
\begin{tikzpicture}[x=1cm,y=1cm,
  gate/.style={draw, fill=white, minimum height=0.60cm, minimum width=0.70cm,
               inner sep=2pt, line width=0.6pt},
  phase/.style={draw, fill=white, minimum height=0.60cm, minimum width=0.42cm,
                inner sep=1pt, line width=0.6pt},
  wire/.style={line width=0.6pt},
  cwire/.style={line width=0.5pt, double, double distance=1.4pt},
  ctrl/.style={circle, fill=black, inner sep=0pt, minimum size=4.5pt},
  targ/.style={circle, draw, fill=white, inner sep=0pt, minimum size=9pt,
               line width=0.6pt,
               path picture={\draw[line width=0.6pt]
                 (path picture bounding box.north) --
                 (path picture bounding box.south)
                 (path picture bounding box.west) --
                 (path picture bounding box.east);}},
  every node/.style={font=\small}]
\node[font=\bfseries] at (0,1.9) {(a)};
\node at (0,1.15) {$j$};
\foreach \i in {0,...,4} {
  \node at (0,-0.85*\i) {$c_{\i}$};
  \node at (1.05,-0.85*\i) {$\ket{+}^{\otimes k}$};
}
\draw[wire] (1.70,0) -- (22.60,0);
\foreach \i in {1,...,4} \draw[wire] (1.70,-0.85*\i) -- (21.0,-0.85*\i);
\node at (2.65,1.15) {$1$--$4$};
\foreach \i in {1,...,4} {
  \node[gate] at (2.45,-0.85*\i) {$Z$};
  \node[phase] at (3.01,-0.85*\i) {$\frac{\pi}{8}$};
}
\foreach \j/\pa/\pb/\pc/\pd/\pe in {
  5/Z/Z/Z/I/I, 6/Z/Z/I/Z/I, 7/Z/I/Z/Z/I, 8/I/Z/Z/Z/I,
  9/Z/Z/I/I/Z, 10/Z/I/Z/I/Z, 11/I/Z/Z/I/Z, 12/Z/I/I/Z/Z,
  13/I/Z/I/Z/Z, 14/I/I/Z/Z/Z, 15/Z/Z/Z/Z/Z} {
  \pgfmathsetmacro{\xx}{4.55+1.5*(\j-5)}
  \ifnum\j=5 \colorlet{colfill}{pjz!15}\else\colorlet{colfill}{white}\fi
  \node at (\xx,1.15) {$\j$};
  \draw[line width=0.6pt, fill=colfill]
    (\xx-0.35,0.36) rectangle (\xx+0.35,-3.76);
  \node[phase, fill=colfill] at (\xx+0.56,-1.70) {$\frac{\pi}{8}$};
  \foreach \p [count=\r from 0] in {\pa,\pb,\pc,\pd,\pe}
    \node at (\xx,-0.85*\r) {$\p$};
}
\draw[dashed, line width=0.8pt, pjz] (4.05,1.45) rectangle (5.47,-3.92);
\node[gate, minimum width=0.95cm] at (21.0,0) {$X$};
\foreach \i in {1,...,4}
  \node[gate, minimum width=0.95cm] at (21.0,-0.85*\i) {$M_X$};
\node[anchor=west] at (22.60,0) {$\ket{T}^{\otimes k}$};
\draw[line width=0.6pt] (21.65,-0.85) -- (21.85,-0.85)
  -- (21.85,-3.40) -- (21.65,-3.40);
\node[anchor=west, align=left] at (22.0,-2.12) {accept\\all $+1$};
\begin{scope}[yshift=-6.1cm]
\node[font=\bfseries] at (0,1.0) {(b)};
\foreach \i in {0,1,2} {
  \node at (0,-0.85*\i) {$c_{\i}$};
  \draw[wire] (1.70,-0.85*\i) -- (22.6,-0.85*\i);
}
\node at (0,-2.95) {$A$};
\node at (1.05,-2.95) {$\ket{0}^{\otimes k}$};
\draw[dashed, line width=0.8pt, pjz, fill=pjz!9]
  (7.6,-2.35) rectangle (14.6,-4.75);
\node[pjz] at (11.1,-5.10) {$T$ injection};
\draw[wire] (1.70,-2.95) -- (16.6,-2.95);
\foreach \i/\x in {0/2.6,1/4.0,2/5.4} {
  \draw[wire] (\x,-0.85*\i) -- (\x,-2.95);
  \node[ctrl] at (\x,-0.85*\i) {};
  \node[targ] at (\x,-2.95) {};
}
\node at (8.45,-4.15) {$\ket{T}_{\mathrm{in}}^{\otimes k}$};
\draw[wire] (9.15,-4.15) -- (11.2,-4.15);
\draw[wire] (9.7,-2.95) -- (9.7,-4.15);
\node[ctrl] at (9.7,-2.95) {};
\node[targ] at (9.7,-4.15) {};
\draw[cwire] (11.2,-4.15) -- (13.4,-4.15) -- (13.4,-2.95);
\node[gate, minimum width=0.95cm] at (11.2,-4.15) {$M_Z$};
\node[gate, minimum width=0.95cm] at (13.4,-2.95) {$S^{b}$};
\node at (12.5,-3.85) {$b$};
\draw[cwire] (16.6,-2.95) -- (21.0,-2.95) -- (21.0,0);
\node[gate, minimum width=0.95cm] at (16.6,-2.95) {$M_X$};
\node at (18.6,-2.65) {$m$};
\foreach \i in {0,1,2}
  \node[gate, minimum width=0.95cm] at (21.0,-0.85*\i) {$Z^{m}$};
\node[anchor=west] at (21.25,-2.40) {frame};
\end{scope}
\end{tikzpicture}%
}
\caption{\textbf{The circuit of Parallel 15-to-1 magic state distillation.} (a) Each register $(c_0,\ldots,c_4)$ holds $k$ logical qubits within one QLDPC code block for the Magic state distillation (MSD) circuit. In each $j$, a multi-Pauli $P_j$ rotation gate is applied with $\exp(-i\pi P_j/8)$ and consumes one input T state. Rotations $1–4$ share a column in the diagram and use the helper in succession. A copy is accepted when all four frame-corrected X measurements on $c_1,\ldots,c_4$ give $+1$. The final X on $(c_0)$ converts the ideal output $T^\dagger|+\rangle$ to $|T\rangle=T|+\rangle$ up to a global phase. The rotation sequence follows Litinski's paper~\cite{Litinski2019}. (b) Implementation of the highlighted rotation, $P_5=Z_{c_0}Z_{c_1}Z_{c_2}$. Three successive transversal CNOTs take the parity of these registers into the reusable ancilla A, one parity bit per copy. Within the dashed line box, the $Z$-measurement bit $b$ determines the injection correction $S^b$ on A, ancilla codeblock. Measuring A in the X basis then gives the bit $m$ that determines the Pauli-frame update $P_5^m$ on the three work code blocks.}  
\label{fig:Sf_layer}
\end{figure*}

\begin{table*}[t]
\label{tab:pqpe-bb-qubit-breakdown}
\renewcommand{\arraystretch}{1.15}
\begin{ruledtabular}
\begin{tabular}{lrrrr}
\multicolumn{5}{c}{\textbf{2D Heisenberg model}} \\
\hline
\rule[-6pt]{0pt}{28pt}Resource
& \shortstack{(i) No fanout\\Clifford+$T$}
& \shortstack{(ii) Fanout\\Clifford+$T$}
& \shortstack{(iii) Fanout\\STAR evolution}
& \shortstack{(iv) Partially serial\\Fanout + STAR} \\
\hline
\multicolumn{5}{l}{\textbf{BB processing modules}} \\
System register (36 spins)                 & 4 & 4   & 4   & 4  \\
Shared phase/filter register               & 1 & 1   & 1   & 1  \\
Additional fallback-synthesis modules      & 0 & 4   & 4   & 0  \\
10-qubit GHZ states ($4$ banks of $4$)     & 0 & 16  & 16  & 16 \\
Bell pairs for fanout attachment (8 pairs) & 0 & 16  & 16  & 16 \\
Choi states for permutations (8 copies)    & 0 & 16  & 16  & 16 \\
Ready-$T$ buffers                          & 0 & 4   & 4   & 4  \\
15-to-1 factory cores                      & 0 & 960 & 960 & 96 \\
STAR angle-state supply ($4\times8$)       & 0 & 0   & 32  & 32 \\
\hline
\textbf{Total BB modules}
& \textbf{5} & \textbf{1,021} & \textbf{1,053} & \textbf{185} \\
\hline
\multicolumn{5}{l}{\textbf{Additional hardware (physical qubits)}} \\
Direct $T$ cultivation source    & 241 & 0   & 0   & 0   \\
Surface-to-BB extractor          & 21  & --- & --- & --- \\
BB-to-BB adapters ($8\times22$)  & 176 & --- & --- & --- \\
\hline
\textbf{Total physical qubits}
& \textbf{2,328} & \textbf{385,938}
& \textbf{398,034} & \textbf{69,930} \\
\hline
\multicolumn{5}{c}{\textbf{2D Fermi Hubbard model}} \\
\hline
\rule[-6pt]{0pt}{28pt}Resource
& \shortstack{(i) No fanout\\Clifford+$T$}
& \shortstack{(ii) Fanout\\Clifford+$T$}
& \shortstack{(iii) Fanout\\STAR evolution}
& \shortstack{(iv) Partially serial\\Fanout + STAR} \\
\hline
\multicolumn{5}{l}{\textbf{BB processing modules}} \\
Orbital register (72 spin orbitals)           & 8 & 8     & 8     & 8   \\
Face register (26 face qubits)                & 4 & 4     & 4     & 4   \\
Shared phase/filter and work register         & 1 & 1     & 1     & 1   \\
Additional fallback-synthesis modules         & 0 & 16    & 8     & 0   \\
10-qubit GHZ states ($4$ banks of $8$)        & 0 & 32    & 32    & 32  \\
Choi states for fanout attachment (16 copies) & 0 & 32    & 32    & 32  \\
Choi states for permutations (24 copies)      & 0 & 48    & 48    & 48  \\
Choi states for Clifford layers (32 copies)   & 0 & 64    & 64    & 64  \\
Ready-$T$ buffers                             & 0 & 16    & 16    & 16  \\
15-to-1 factory cores (6 modules per core)    & 0 & 3,840 & 2,112 & 384 \\
STAR angle-state supply ($16\times8$)         & 0 & 0     & 128   & 128 \\
\hline
\textbf{Total BB modules}
& \textbf{13} & \textbf{4,061} & \textbf{2,453} & \textbf{717} \\
\hline
\multicolumn{5}{l}{\textbf{Additional hardware (physical qubits)}} \\
Direct $T$ cultivation source    & 241 & 0   & 0   & 0   \\
Surface-to-BB extractor          & 21  & --- & --- & --- \\
BB-to-BB adapters ($18\times22$)  & 396 & --- & --- & 396 \\
\hline
\textbf{Total physical qubits}
& \textbf{5,572} & \textbf{1,535,058}
& \textbf{927,234} & \textbf{271,422} \\
\end{tabular}
\end{ruledtabular}
\caption{\textbf{BB-code resources for projective QPE on the 36-spin
$6\times6$ Heisenberg model and Fermi Hubbard model.} Each $[[144,12,12]]$ processing module
contains 144 data qubits, 144 syndrome qubits, and 90 qubits for
logical operations. Four system modules each hold nine spins.
Cases (i) and (iv) reuse a spare logical qubit for serial fallback
synthesis. Cases (ii) and (iii) reserve four additional modules for
36 simultaneous fallback operations. STAR is used only for controlled
evolution in (iii) and (iv). Projection and the inverse QFT use
Clifford+$T$ throughout and run serially in (i) and (iv).
Cases (ii)--(iv) reserve 160, 160, and 16 six-module 15-to-1 factory
cores, respectively, assuming one accepted batch every 40 cycles
per core. The STAR supply assumes an eight-cycle refill period.
Case (i) budgets one cultivation source with unverified throughput.
Dashes indicate adapter costs with no separate allowance in the
fanout estimates.}
\end{table*}

\subsection{Parallel Magic State Factory}
For cases (ii)–(iv) in Table~\ref{tab: res} , we supply T states using Litinski’s 15-to-1 distillation circuit with the arrangement of code blocks proposed by Cain et al. for parallel CCZ-state distillation. Our factory uses five work registers ($5$ QLDPC code blocks) and one reusable parity ancilla code block. The total circuit consumes $15$ noisy injected T states, one for each of $15$ successive Pauli rotations. In the BB implementation, a transversal CNOT acts on matching logical qubits in two blocks, so a single block operation computes the same parity step across all active copies. We accept each copy separately when its four frame-corrected (X) measurements all give (+1). A final Pauli (X), recorded in the output frame, gives the convention $\lvert T\rangle=T\lvert+\rangle$.

Six surface-code patches implement $15$-to-$1$ magic state distillation. Six $[[144,12,12]]$ BB modules can run up to 12 logical qubits in parallel, one at each logical position across the blocks. For our $6\times6$ Heisenberg layout, we count the nine output positions aligned with the nine spins stored in each BB data module. With one cycle per transversal CNOT layer and at least one cycle per combined ancilla injection and readout stage, the illustrated circuit requires at least (39+15=54) cycles before the final checks. The 40-cycle batch period used in the resource tables is an assumption for an optimized factory.

\subsection{Preparation of Other Resource States for the BB Code}
\label{sec:bb-other-resource-states}

In addition to the magic states used for non-Clifford rotations, the
fanout implementation of projective quantum phase estimation uses four
types of logical stabilizer state. For the \(6\times6\) Heisenberg
lattice, we distribute the 36 spins across four \([[144,12,12]]\)
bivariate bicycle (BB) modules, with nine spins per module.

\begin{enumerate}
\item \textbf{GHZ states for control fanout.}
A 10-qubit GHZ state provides one attachment port and nine control
qubits aligned with the nine spins in one module. Four such states
distribute a single filter or phase control across all 36 spins.
Smaller GHZ states distribute the control over selected phase lanes
in the fanout inverse quantum Fourier transform (IQFT). 

\item \textbf{Bell pairs for selective CNOTs.}
A Bell pair on selected lanes of two auxiliary modules attaches the
original control to one GHZ port. The remaining auxiliary lanes are
prepared in product states so that the transversal CNOTs leave the
spectator data undisturbed.

\item \textbf{Choi states for permutations.}
A forward permutation aligns the endpoints of the even horizontal or
vertical bonds on matching logical lanes for transversal CNOTs.
After the interaction, a fresh Choi state for the inverse permutation
restores the spin ordering.

\item \textbf{Choi states for selected Hadamard gates.}
Each Hadamard in the seven-qubit fanout IQFT acts on one phase lane.
The Choi state applies that Hadamard and transfers the other six phase
qubits coherently to the output module.
\end{enumerate}

A \emph{lane} is one logical qubit encoded in a BB module.
Thus \(G_1\) denotes lane 1 of module \(G\), and
\(Z_{G_1}Z_{G_7}\) is the joint parity observable on its
lanes 1 and 7. When the module is clear, we omit its name
and write \(Z_1Z_7\). We denote a measurement of a logical
Pauli product \(P\) by \(M_P(m)\), where \(m\) is the
classical outcome bit and \((-1)^m\) is the measured
eigenvalue. The symbols \(M_X\) and \(M_Z\) denote
destructive block readouts in the \(X\) and \(Z\) bases,
respectively, whose results are decoded into logical
outcome vectors. We accept either outcome in ideal
stabilizer preparation and track the corresponding
correction in a classical Pauli frame. For example,
\(Z_i^{a\oplus b}\) records a \(Z\) correction on lane
\(i\) when \(a\) and \(b\) differ. Here \(\oplus\)
denotes addition modulo two, with \(P^0=I\) and \(P^1=P\).

The permutation and Hadamard resources use a common
full-block Choi construction. Let the input module
\(D\), reference module \(R\), and output module \(O\)
each encode \(k\) logical qubits. We write a Clifford
operation on selected lanes \(\mathcal A\) as
\[
 C=C_{\mathcal A}\otimes I_{\mathcal B},
\]
where \(\mathcal B\) contains the remaining lanes.
Using the logical Bell pair
\[
 \lvert\Phi^+\rangle
 = \frac{\lvert00\rangle+\lvert11\rangle}{\sqrt{2}},
\]
we prepare the resource
\[
 \lvert\chi_C\rangle_{RO}
 = (I_R\otimes C_O)
   \bigotimes_{i=1}^{k}
   \lvert\Phi^+\rangle_{R_iO_i}.
\]
The Bell-pair product extends over the entire block,
including the lanes in \(\mathcal B\), on which \(C\)
acts as the identity. For the \(k=12\) modules considered
here, the resource occupies two auxiliary BB modules
containing 24 logical qubits.

For a Hadamard on lane \(j\), the required resource is
\[
 \lvert\chi_{H_j}\rangle_{RO}
 =
 \lvert\chi_H\rangle_{R_jO_j}
 \otimes
 \bigotimes_{i\ne j}
 \lvert\Phi^+\rangle_{R_iO_i},
\]
where
\[
 \lvert\chi_H\rangle
 = (I\otimes H)\lvert\Phi^+\rangle
 = \frac{\lvert0+\rangle+\lvert1-\rangle}{\sqrt{2}}.
\]
The selected pair is stabilized by
\(X_{R_j}Z_{O_j}\) and \(Z_{R_j}X_{O_j}\).
Every other lane has an ordinary Bell pair, stabilized
by \(X_{R_i}X_{O_i}\) and \(Z_{R_i}Z_{O_i}\).

For a permutation unitary \(\Pi_\pi\) that maps input
lane \(i\) to output lane \(\pi(i)\), the resource is
\[
 \lvert\chi_{\Pi_\pi}\rangle_{RO}
 =
 \bigotimes_{i=1}^{k}
 \lvert\Phi^+\rangle_{R_iO_{\pi(i)}}.
\]
Thus the permutation is encoded in the pairing between
reference and output lanes. Unchanged lanes satisfy
\(\pi(i)=i\) and retain their corresponding Bell pairs.

Both resource modules are prepared jointly offline.
To use the resource, we apply a transversal CNOT from
\(D\) to \(R\), followed by \(M_X\) on \(D\) and \(M_Z\)
on \(R\). Let \(\mathbf a\) and \(\mathbf b\) denote
the respective decoded logical outcome vectors,
after accounting for existing Pauli frames.
The output correction is
\[
 F_C(\mathbf a,\mathbf b)
 =
 C_O
 \left[
   \prod_{i=1}^{k} Z_{O_i}^{a_i}X_{O_i}^{b_i}
 \right]
 C_O^\dagger.
\]
Since \(C\) is Clifford, this correction is a Pauli
operator up to an irrelevant global phase and can be
tracked in the Pauli frame. The complete input state
is transferred to \(O\), where it represents
\(C\lvert\Psi\rangle_O\) in the corrected frame.
The readouts consume \(D\) and \(R\). Even when \(C\)
acts on only one lane, all other logical lanes are
teleported coherently to \(O\).

To address a parity through the native BB ports
\(q_1,q_7\), we use a shift
automorphism~\cite{yoder2025tourgrossmodularquantum}.
If
\[
 P=UQ_{\mathrm{port}}U^\dagger,
\]
where \(Q_{\mathrm{port}}\) is measurable at a native
port, we apply \(U^\dagger\), measure
\(Q_{\mathrm{port}}\), and apply \(U\) to restore the
logical basis. In our rounded schedule, a native
measurement takes 15 cycles and a basic shift takes
two. When two modules can shift concurrently, a
parity requiring at most two shifts per module in
each direction costs at most
\[
 15+4(2)=23\ \text{cycles}.
\]
The preparation times below count these measurement
and shift operations. Initialization, reset, decoding,
verification, and delivery can add latency when they
cannot be overlapped with other operations.
The one-cycle online teleportation estimate assumes
that the resource is ready and that readout and
feedforward fit within the schedule.

\subsubsection{10-qubit GHZ states for control fanout}

In module \(G\), lane 1 is the port that couples to the filter or
phase control. The nine remaining members of the GHZ state, called
its leaves, occupy \(\mathcal S=\{2,3,4,7,8,9,10,11,12\}\),
matching the nine spin lanes of one data module. We initialize all
twelve lanes in \(\lvert0\rangle\). In the following circuit, \(x\)
and \(y\) denote one-cell translations east and north on the periodic
BB lattice, and \(U_\delta\) denotes the logical Clifford induced by
the translation \(\delta\). In our logical-lane convention, the three
shifts are
\[
 \delta_1=x^{-1}y^{-3},\qquad
 \delta_2=y,\qquad
 \delta_3=x^{-3}y^2.
\]
For example, \(\delta_1=(xy^3)^{-1}\) moves one cell west and three
cells south, with periodic wraparound. Each of the three translations
is one basic shift operation in the adopted BB architecture. Reading
from left to right and then continuing on the second line, the
preparation sequence is
\[
\begin{aligned}
 &M_{X_1}(a),\quad U_{\delta_1},\quad U_{\delta_2},\\
 &M_{X_7}(b),\quad U_{\delta_3},\quad M_{Z_1Z_7}(c).
\end{aligned}
\]

The \(X_1\) measurement prepares lane 1 in \(\lvert+\rangle\) or
\(\lvert-\rangle\), according to the bit \(a\). The first two shifts
transfer this state to lane 5. The \(X_7\) measurement prepares a
second superposition on lane 7, with sign determined by \(b\).
The final shift acts on the two logical \(X\) operators as
\[
\begin{aligned}
 U_{\delta_3}X_5U_{\delta_3}^\dagger
   &=X_1X_2X_3X_4,\\
 U_{\delta_3}X_7U_{\delta_3}^\dagger
   &=X_7X_8X_9X_{10}X_{11}X_{12}.
\end{aligned}
\]
On the otherwise zero-initialized lanes, the two superpositions
therefore become four- and six-qubit GHZ states. The final joint
measurement \(M_{Z_1Z_7}(c)\) compares one qubit from each group.
If \(c=0\), it retains the branches in which the two groups agree.
If \(c=1\), it retains the branches in which they disagree, so an
\(X\) on each qubit of the second group aligns them. The relative
sign of the joined state is \((-1)^{a\oplus b}\). Tracking
\[
 Z_1^{a\oplus b}
 \bigl(X_7X_8X_9X_{10}X_{11}X_{12}\bigr)^c
\]
gives
\[
 \lvert G_{10}\rangle
 =\frac{\lvert0\rangle^{\otimes10}+
         \lvert1\rangle^{\otimes10}}{\sqrt{2}}
\]
on the port and its nine leaves. Lanes 5 and 6 remain in
\(\lvert0\rangle\).

For a smaller IQFT fanout state, we measure the unused leaves in
\(X\), record a \(Z_1\) correction if the parity of their corrected
outcomes is odd, and reset those lanes before the next transversal
CNOT. Preparing the full 10-qubit resource requires three measurements
and three shifts, or \(3(15)+3(2)=51\) cycles. Four modules with
independent measurement interfaces can prepare the four states
concurrently.

\subsubsection{Bell pairs for selective CNOT attachment}

Let \(D_\ell\) be the live filter or phase control and \(G_1\) the
port of the prepared GHZ module. We require a CNOT from \(D_\ell\)
to \(G_1\). For this operation, \(R\) and \(S\) are auxiliary modules
that will both be measured. We initialize \(R\) in
\(\lvert+\rangle^{\otimes12}\) and \(S\) in
\(\lvert0\rangle^{\otimes12}\). We first measure \(X_{S_1}\) with
outcome \(a\), preparing \(S_1\) in \(\lvert+\rangle\) or
\(\lvert-\rangle\). We then measure \(Z_{R_\ell}Z_{S_1}\) with
outcome \(b\). This fixes the bit parity of the selected pair while
preserving its relative phase. Tracking \(Z_{R_\ell}^{a}X_{S_1}^{b}\)
prepares
\[
 \lvert\Phi^+\rangle_{R_\ell S_1}
 \bigotimes_{i\ne\ell}\lvert+\rangle_{R_i}
 \bigotimes_{i\ne1}\lvert0\rangle_{S_i}.
\]

During attachment, we apply the transversal CNOTs \(D\to R\) and
\(S\to G\) in parallel. The unselected targets of the first CNOT are
in \(\lvert+\rangle\), which is invariant under \(X\). The unselected
controls of the second are in \(\lvert0\rangle\). Thus only
\(D_\ell\) and \(G_1\) participate in the logical CNOT. After
accounting for the preparation frame, a \(Z\) readout of \(R_\ell\)
with corrected bit \(m\) and an \(X\) readout of \(S_1\) with
corrected bit \(n\) give the output frame
\(Z_{D_\ell}^{n}X_{G_1}^{m}\). The control and GHZ port remain in
their original modules. Preparing the Bell resource takes 30 cycles
if \(\ell\) is a native port, or at most 38 cycles when the \(ZZ\)
measurement requires shifts on \(R\).

\begin{figure}[t]
\centering
\includegraphics[width=1\linewidth]{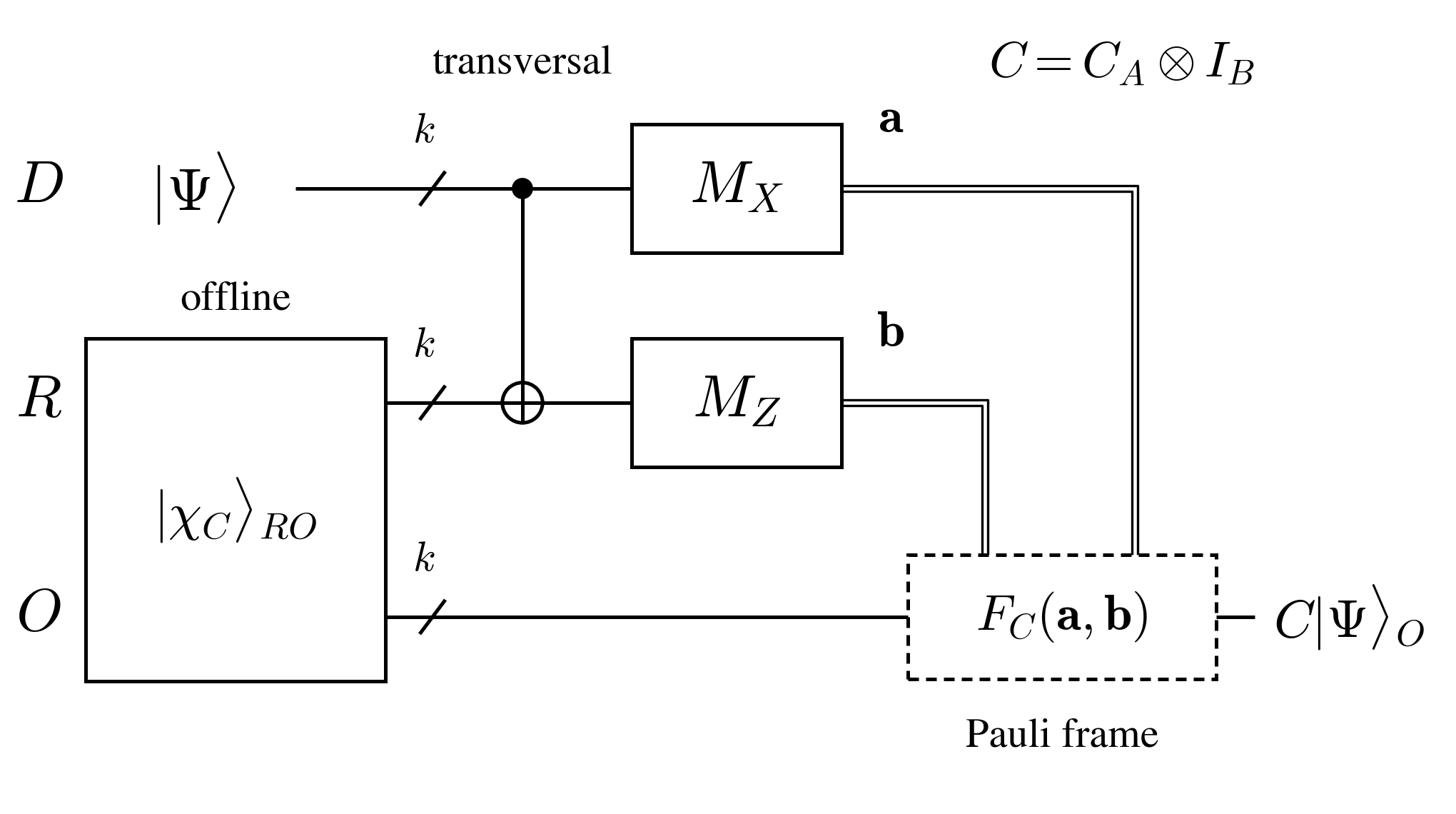}
\caption{Full-block Clifford gate teleportation for a BB code.
    Each register \(D\), \(R\), and \(O\) contains \(k\) logical
    qubits. The Choi resource
    \(\lvert\chi_C\rangle_{RO}
    =(I_R\otimes C_O)\lvert\Phi^+\rangle^{\otimes k}\)
    is prepared offline, with \(C=C_A\otimes I_B\) acting
    nontrivially only on the selected lanes \(A\).
    A transversal CNOT from \(D\) to \(R\), followed by
    destructive \(X\)-basis readout of \(D\) and \(Z\)-basis
    readout of \(R\), yields the decoded logical outcome
    vectors \(\mathbf a\) and \(\mathbf b\).
    The dashed box denotes the Pauli-frame update
    \(F_C(\mathbf a,\mathbf b)
    =C[\prod_{i=1}^{k} Z_i^{a_i}X_i^{b_i}]C^\dagger\),
    where the Pauli operators are logical.
    All \(k\) logical qubits are transferred to \(O\), including
    those on which \(C\) acts as the identity. The displayed
    output state is expressed in the corrected Pauli frame.}  
\label{fig:Choi}
\end{figure}

\subsubsection{Choi states for logical qubit permutations}

Let \(\mathcal L=\{1,\ldots,12\}\) denote all logical
lanes and \(\mathcal S\subseteq\mathcal L\) the nine
spin lanes. Let \(p(i)\) denote the output lane that
receives the state initially in input lane \(i\).
For the even horizontal and vertical bond matchings,
respectively, we use
\[
\begin{aligned}
 p_h&=(3\,2\,4)(8\,7\,9)(11\,10\,12),\\
 p_v&=(2\,7\,10)(3\,8\,11)(4\,9\,12).
\end{aligned}
\]
Each entry in a cycle moves to the next entry.
For example, \((3\,2\,4)\) sends \(3\to2\),
\(2\to4\), and \(4\to3\). Both permutations act
as the identity on the remaining lanes \(1,5,6\),
whose logical states must also be preserved.

We initialize the reference and output modules
\(R,O\) in \(\lvert0\rangle^{\otimes12}\).
For every \(i\in\mathcal L\), we measure
\(X_{R_i}X_{O_{p(i)}}\) with outcome \(c_i\)
and track \(Z_{R_i}^{c_i}\). Initialization already
fixes \(Z_{R_i}Z_{O_{p(i)}}\) to eigenvalue \(+1\).
These \(ZZ\) observables commute with all the
measured \(XX\) observables, so the twelve
measurements prepare, in the tracked Pauli frame,
\[
 \lvert\chi_p\rangle_{RO}
 =
 \bigotimes_{i=1}^{12}
 \lvert\Phi^+\rangle_{R_iO_{p(i)}}.
\]
The resource includes ordinary Bell pairs
\(\lvert\Phi^+\rangle_{R_iO_i}\) for the fixed
lanes \(i\in\{1,5,6\}\). Thus all logical lanes
are transferred, including those that do not
participate in the spin permutation.

To apply the targeted logical operation with the resource state, we apply a transversal
CNOT from the live data module \(D\) to \(R\),
followed by \(M_X\) on \(D\) and \(M_Z\) on \(R\).
Let \(\mathbf a,\mathbf b\) be the respective
decoded logical outcome vectors after accounting
for the preparation frame. The output Pauli frame is
\[
 F_p(\mathbf a,\mathbf b)
 =
 \prod_{i=1}^{12}
 Z_{O_{p(i)}}^{a_i}X_{O_{p(i)}}^{b_i}.
\]
For example, the horizontal resource pairs
\(R_3\) with \(O_2\), so teleportation transfers
the state of input lane \(D_3\) to output lane \(O_2\).

After computing the bond parity, applying the
rotation, and uncomputing the parity, we consume
a fresh resource prepared with \(p^{-1}\) to
restore the original logical lane ordering.
This second teleportation also preserves all
twelve logical lanes.

Under the assumed bound of 23 cycles per addressed
parity measurement, a serial schedule for the
twelve measurements takes at most
\[
 12(23)=276\ \text{cycles}
\]
per resource. This bound applies separately to
the forward and inverse resources, using the
initialization and latency conventions stated above.

\subsubsection{Choi states for selected Hadamard gates}

The seven phase lanes are
\(\mathcal P=\{2,7,8,9,10,11,12\}\).
Let \(j\in\mathcal P\) label the phase qubit on which
the Hadamard acts, and let
\(\mathcal L=\{1,\ldots,12\}\) denote all logical
lanes in the module. We use full-block teleportation
to preserve every lane, including those outside
the phase register.

We initialize the reference and output modules
\(R,O\) in \(\lvert0\rangle^{\otimes12}\).
For each \(i\in\mathcal L\setminus\{j\}\), we measure
\(X_{R_i}X_{O_i}\) with outcome \(s_i\) and track
\(Z_{R_i}^{s_i}\). Initialization already fixes
\(Z_{R_i}Z_{O_i}\) to eigenvalue \(+1\), so the
corrected \(XX\) measurement completes an ordinary
Bell pair.

On the selected lane \(j\), the required pair is
\[
 \lvert\chi_H\rangle
 = (I\otimes H)\lvert\Phi^+\rangle
 = \frac{\lvert0+\rangle+\lvert1-\rangle}{\sqrt{2}}.
\]
An ordinary Bell pair has stabilizers \(XX\) and
\(ZZ\). Since \(HXH=Z\) and \(HZH=X\), the
Hadamard resource instead has stabilizers \(XZ\)
and \(ZX\). We therefore measure the two commuting
observables
\[
 M_{X_{R_j}Z_{O_j}}(c_j),
 \qquad
 M_{Z_{R_j}X_{O_j}}(d_j).
\]
Tracking \(Z_{R_j}^{c_j}Z_{O_j}^{d_j}\) fixes
both stabilizer eigenvalues to \(+1\) in the
Pauli frame. Together, these measurements prepare
the full-block resource
\[
 \lvert\chi_{H_j}\rangle_{RO}
 =
 \lvert\chi_H\rangle_{R_jO_j}
 \otimes
 \bigotimes_{\substack{i=1\\i\ne j}}^{12}
 \lvert\Phi^+\rangle_{R_iO_i}.
\]

To consume the resource, we apply a transversal
CNOT from the live data module \(D\) to \(R\),
followed by \(M_X\) on \(D\) and \(M_Z\) on \(R\).
Let \(\mathbf a,\mathbf b\) denote the respective
decoded logical outcome vectors after accounting
for the preparation frame. The output correction is
\[
 F_{H_j}(\mathbf a,\mathbf b)
 =
 X_{O_j}^{a_j}Z_{O_j}^{b_j}
 \prod_{\substack{i=1\\i\ne j}}^{12}
 Z_{O_i}^{a_i}X_{O_i}^{b_i}.
\]
In the corrected Pauli frame, the output is
\(H_j\lvert\Psi\rangle_O\). The selected pair
implements the Hadamard, while the eleven ordinary
Bell pairs transfer all remaining logical qubits
coherently to \(O\).

The preparation requires eleven \(XX\) checks and
two mixed checks. Assuming that each check obeys
the stated 23-cycle bound, a serial schedule takes
at most
\[
 (11+2)(23)=299\ \text{cycles}
\]
per resource, using the initialization and latency
conventions stated above. The seven-qubit fanout
IQFT consumes one such full-block resource for each
of its seven Hadamard gates.

\subsection{Implementation of projective QPE on the BB architecture}
\label{sec:bb-pqpe-implementation}
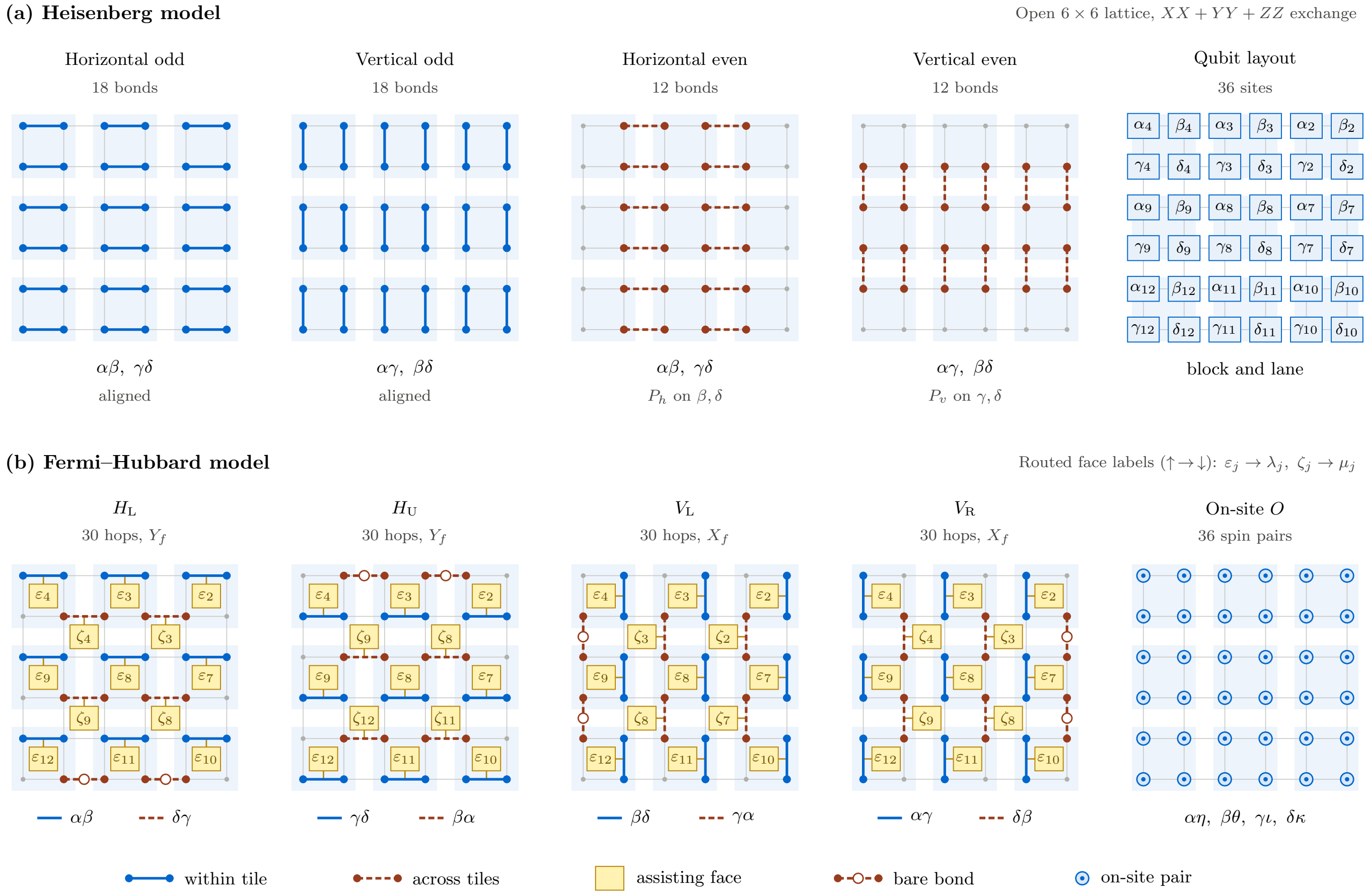
\begin{figure*}[t]
\centering
\resizebox{\textwidth}{!}{%
\begin{tikzpicture}[x=0.72cm,y=0.72cm,
  every node/.style={font=\small},
  grid/.style={draw=grayBorder!35, line width=0.4pt},
  site/.style={circle, fill=grayBorder!50, inner sep=0pt, minimum size=2.4pt},
  within/.style={draw=pjz, line width=1.3pt},
  across/.style={draw=coralBorder, line width=1.3pt, dash pattern=on 3pt off 1.6pt},
  wdot/.style={circle, fill=pjz, inner sep=0pt, minimum size=4pt},
  adot/.style={circle, fill=coralBorder, inner sep=0pt, minimum size=4pt},
  bare/.style={circle, draw=coralBorder, fill=white, line width=0.7pt,
               inner sep=0pt, minimum size=5pt},
  face/.style={draw=yellowBorder, fill=yellowFill, text=yellowText,
               line width=0.5pt, inner sep=0pt, minimum width=0.50cm,
               minimum height=0.42cm, font=\footnotesize},
  addr/.style={draw=pjz, fill=pjz!9, line width=0.5pt, inner sep=0pt,
               minimum width=0.56cm, minimum height=0.44cm, font=\footnotesize},
  pair/.style={circle, draw=pjz, fill=pjz!15, line width=0.7pt, inner sep=0pt,
               minimum size=6.5pt},
  note/.style={font=\footnotesize, text=grayText}]
\def\lattice{%
  \foreach \a in {0,2,4} \foreach \b in {0,2,4}
    \fill[pjz!7] (\a-0.28,-\b+0.28) rectangle (\a+1.28,-\b-1.28);
  \foreach \k in {0,...,5} {
    \draw[grid] (0,-\k) -- (5,-\k);
    \draw[grid] (\k,0) -- (\k,-5);}
  \foreach \a in {0,...,5} \foreach \b in {0,...,5}
    \node[site] at (\a,-\b) {};}
\def\bond#1#2#3#4#5#6{%
  \draw[#1] ({#3},{-(#4)}) -- ({#5},{-(#6)});
  \node[#2] at ({#3},{-(#4)}) {}; \node[#2] at ({#5},{-(#6)}) {};}
\def\W#1#2#3#4{\bond{within}{wdot}{#1}{#2}{#3}{#4}}
\def\A#1#2#3#4{\bond{across}{adot}{#1}{#2}{#3}{#4}}
\def\head#1#2{\node at (2.5,1.65) {#1}; \node[note] at (2.5,0.95) {#2};}
\def\foot#1#2{\node at (2.5,-5.95) {#1}; \node[note] at (2.5,-6.65) {#2};}
\def\keys#1#2{%
  \draw[within] (0.35,-5.95) -- (0.95,-5.95); \node[anchor=west] at (1.0,-5.95) {#1};
  \draw[across] (2.85,-5.95) -- (3.45,-5.95); \node[anchor=west] at (3.5,-5.95) {#2};}
\node[font=\normalsize, anchor=west] at (-0.6,2.75) {\textbf{(a) Heisenberg model}};
\node[note, anchor=east] at (32.9,2.75) {Open $6\times6$ lattice, $XX+YY+ZZ$ exchange};
\begin{scope}
  \lattice \head{Horizontal odd}{18 bonds} \foot{$\alpha\beta,\ \gamma\delta$}{aligned}
  \foreach \r in {0,...,5} {\W{0}{\r}{1}{\r} \W{2}{\r}{3}{\r} \W{4}{\r}{5}{\r}}
\end{scope}
\begin{scope}[xshift=4.95cm]
  \lattice \head{Vertical odd}{18 bonds} \foot{$\alpha\gamma,\ \beta\delta$}{aligned}
  \foreach \c in {0,...,5} {\W{\c}{0}{\c}{1} \W{\c}{2}{\c}{3} \W{\c}{4}{\c}{5}}
\end{scope}
\begin{scope}[xshift=9.90cm]
  \lattice \head{Horizontal even}{12 bonds} \foot{$\alpha\beta,\ \gamma\delta$}{$P_h$ on $\beta,\delta$}
  \foreach \r in {0,...,5} {\A{1}{\r}{2}{\r} \A{3}{\r}{4}{\r}}
\end{scope}
\begin{scope}[xshift=14.85cm]
  \lattice \head{Vertical even}{12 bonds} \foot{$\alpha\gamma,\ \beta\delta$}{$P_v$ on $\gamma,\delta$}
  \foreach \c in {0,...,5} {\A{\c}{1}{\c}{2} \A{\c}{3}{\c}{4}}
\end{scope}
\begin{scope}[xshift=19.80cm]
  \lattice \head{Qubit layout}{36 sites} \foot{block and lane}{}
  \foreach \a/\b/\l in {0/0/4,2/0/3,4/0/2,0/2/9,2/2/8,4/2/7,0/4/12,2/4/11,4/4/10} {
    \node[addr] at (\a,-\b) {$\alpha_{\l}$};
    \node[addr] at (\a+1,-\b) {$\beta_{\l}$};
    \node[addr] at (\a,-\b-1) {$\gamma_{\l}$};
    \node[addr] at (\a+1,-\b-1) {$\delta_{\l}$};}
\end{scope}
\begin{scope}[yshift=-7.95cm]
\node[font=\normalsize, anchor=west] at (-0.6,2.75) {\textbf{(b) Fermi--Hubbard model}};
\node[note, anchor=east] at (32.9,2.75) {Routed face labels ($\uparrow\,\to\,\downarrow$): $\varepsilon_j\to\lambda_j,\ \zeta_j\to\mu_j$};
\def\tiles{0/0/4,2/0/3,4/0/2,0/2/9,2/2/8,4/2/7,0/4/12,2/4/11,4/4/10}
\begin{scope}
  \lattice \head{$H_{\mathrm{L}}$}{30 hops, $Y_f$} \keys{$\alpha\beta$}{$\delta\gamma$}
  \foreach \a/\b/\l in \tiles {
    \draw[yellowBorder, line width=0.7pt] (\a+0.5,-\b) -- (\a+0.5,-\b-0.5);
    \W{\a}{\b}{\a+1}{\b}
    \node[face] at (\a+0.5,-\b-0.5) {$\varepsilon_{\l}$};}
  \foreach \a/\b/\l in {1/1/4,3/1/3,1/3/9,3/3/8} {
    \draw[yellowBorder, line width=0.7pt] (\a+0.5,-\b) -- (\a+0.5,-\b-0.5);
    \A{\a}{\b}{\a+1}{\b}
    \node[face] at (\a+0.5,-\b-0.5) {$\zeta_{\l}$};}
  \foreach \a in {1,3} {\A{\a}{5}{\a+1}{5} \node[bare] at (\a+0.5,-5) {};}
\end{scope}
\begin{scope}[xshift=4.95cm]
  \lattice \head{$H_{\mathrm{U}}$}{30 hops, $Y_f$} \keys{$\gamma\delta$}{$\beta\alpha$}
  \foreach \a/\b/\l in \tiles {
    \draw[yellowBorder, line width=0.7pt] (\a+0.5,-\b-1) -- (\a+0.5,-\b-0.5);
    \W{\a}{\b+1}{\a+1}{\b+1}
    \node[face] at (\a+0.5,-\b-0.5) {$\varepsilon_{\l}$};}
  \foreach \a/\b/\l in {1/2/9,3/2/8,1/4/12,3/4/11} {
    \draw[yellowBorder, line width=0.7pt] (\a+0.5,-\b) -- (\a+0.5,-\b+0.5);
    \A{\a}{\b}{\a+1}{\b}
    \node[face] at (\a+0.5,-\b+0.5) {$\zeta_{\l}$};}
  \foreach \a in {1,3} {\A{\a}{0}{\a+1}{0} \node[bare] at (\a+0.5,0) {};}
\end{scope}
\begin{scope}[xshift=9.90cm]
  \lattice \head{$V_{\mathrm{L}}$}{30 hops, $X_f$} \keys{$\beta\delta$}{$\gamma\alpha$}
  \foreach \a/\b/\l in \tiles {
    \draw[yellowBorder, line width=0.7pt] (\a+1,-\b-0.5) -- (\a+0.5,-\b-0.5);
    \W{\a+1}{\b}{\a+1}{\b+1}
    \node[face] at (\a+0.44,-\b-0.5) {$\varepsilon_{\l}$};}
  \foreach \a/\b/\l in {2/1/3,4/1/2,2/3/8,4/3/7} {
    \draw[yellowBorder, line width=0.7pt] (\a,-\b-0.5) -- (\a-0.5,-\b-0.5);
    \A{\a}{\b}{\a}{\b+1}
    \node[face] at (\a-0.56,-\b-0.5) {$\zeta_{\l}$};}
  \foreach \b in {1,3} {\A{0}{\b}{0}{\b+1} \node[bare] at (0,-\b-0.5) {};}
\end{scope}
\begin{scope}[xshift=14.85cm]
  \lattice \head{$V_{\mathrm{R}}$}{30 hops, $X_f$} \keys{$\alpha\gamma$}{$\delta\beta$}
  \foreach \a/\b/\l in \tiles {
    \draw[yellowBorder, line width=0.7pt] (\a,-\b-0.5) -- (\a+0.5,-\b-0.5);
    \W{\a}{\b}{\a}{\b+1}
    \node[face] at (\a+0.56,-\b-0.5) {$\varepsilon_{\l}$};}
  \foreach \a/\b/\l in {1/1/4,3/1/3,1/3/9,3/3/8} {
    \draw[yellowBorder, line width=0.7pt] (\a,-\b-0.5) -- (\a+0.5,-\b-0.5);
    \A{\a}{\b}{\a}{\b+1}
    \node[face] at (\a+0.56,-\b-0.5) {$\zeta_{\l}$};}
  \foreach \b in {1,3} {\A{5}{\b}{5}{\b+1} \node[bare] at (5,-\b-0.5) {};}
\end{scope}
\begin{scope}[xshift=19.80cm]
  \lattice \head{On-site $O$}{36 spin pairs}
  \node at (2.5,-5.95) {$\alpha\eta,\ \beta\theta,\ \gamma\iota,\ \delta\kappa$};
  \foreach \a in {0,...,5} \foreach \b in {0,...,5} {
    \node[pair] at (\a,-\b) {}; \fill[pjz] (\a,-\b) circle[radius=1.1pt];}
\end{scope}
\begin{scope}[yshift=-5.35cm]
  \W{2.6}{0}{3.6}{0} \node[anchor=west] at (3.8,0) {within tile};
  \A{8.2}{0}{9.2}{0} \node[anchor=west] at (9.4,0) {across tiles};
  \node[face] at (14.4,0) {}; \node[anchor=west] at (14.9,0) {assisting face};
  \A{20.0}{0}{21.0}{0} \node[bare] at (20.5,0) {}; \node[anchor=west] at (21.2,0) {bare bond};
  \node[pair] at (26.0,0) {}; \fill[pjz] (26.0,0) circle[radius=1.1pt];
  \node[anchor=west] at (26.3,0) {on-site pair};
\end{scope}
\end{scope}
\end{tikzpicture}%
}
\caption{\textbf{Parallel interaction batches for controlled time evolution
on open \(6\times6\) lattices encoded in bivariate bicycle (BB) blocks.}
Solid and dashed bonds connect sites within and between \(2\times2\)
tiles, respectively. Greek letters represent different BB blocks, and numerical
subscripts denote different logical qubits within a block.
(a) The four BB code blocks $\alpha$, $\beta$, $\gamma$,
and $\delta$ each encode nine lattice spins.
The horizontal-odd, vertical-odd, horizontal-even,
and vertical-even bond matchings contain 18, 18,
12, and 12 bonds, respectively. Each bond contributes
$XX$, $YY$, and $ZZ$ exchange interactions.
The permutations $P_h$ and $P_v$ align the logical
qubits for the horizontal-even and vertical-even
matchings, respectively. The rightmost diagram
illustrates the assignment of the 36 spins to the
four BB code blocks and their corresponding logical
qubits. Since $h=0$, no longitudinal-field layer
is required.
(b) For the Fermi--Hubbard model, the spin-up orbitals occupy blocks
\((\alpha,\beta,\gamma,\delta)\), and the corresponding spin-down
orbitals occupy \((\eta,\theta,\iota,\kappa)\), in the same order.
The face-qubit blocks are \((\epsilon,\zeta)\) for spin up and
\((\lambda,\mu)\) for spin down. Each hopping batch acts on 15 spatial
bonds in both spin sectors, giving 30 spin-resolved hops. The boxed
face labels show the spin-up addresses after routing. Their spin-down
counterparts are \(\epsilon_j\mapsto\lambda_j\) and
\(\zeta_j\mapsto\mu_j\). Horizontal and vertical face-assisted hops
use \(Y_f\) and \(X_f\), respectively. Open bond midpoints mark hops
that require no face qubit. The on-site batch \(O\) couples the
two spin orbitals at each of the 36 sites.}  
\label{fig:layout_BB}
\end{figure*}

Here, we describe the BB-code circuits underlying the resource
estimates in Table~\ref{tab: res} for the open $6\times6$ Heisenberg
and Fermi--Hubbard models. We follow one accepted shot from symmetry
projection through controlled time evolution to the final inverse
quantum Fourier transform. The projection stage targets the spin-singlet
sector of the Heisenberg model and the half-filled sector of the
Fermi--Hubbard model. For controlled evolution, we use the bond layouts
in Fig.~\ref{fig:layout_BB} to show where transversal CNOTs
can act directly and where a permutation Choi state must first align
logical qubits in different BB blocks.

\subsubsection{Symmetry projection}

For both models, one filter couples a symmetry generator $G$ to a
logical ancilla $a$ initialized in $\lvert0\rangle$. After applying
$\exp(-i\tau_n G\otimes Y_a)$, we measure $a$ in the computational
basis. Outcome zero applies the unnormalized operator
$\cos(\tau_n G)$ to the system. We keep a shot only if every filter
returns zero. In the serial circuit, the same ancilla couples to each
participating site in turn. With fanout, a basis change on the ancilla
and a GHZ register distribute its control across the sites, allowing
their rotations for a given $\tau_n$ to run in parallel.

For the 36-spin Heisenberg model, we alternate filters for
$J_z=\tfrac12\sum_i Z_i$ and $J_x=\tfrac12\sum_i X_i$. A Hadamard on
each spin before and after the $J_z$ circuit gives the $J_x$ circuit.
Each axis filter uses the six angles $\tau_n=\pi/2^n$, $n=1,\ldots,6$.
Table~\ref{tab: res} budgets eight pairs of axis filters to suppress
the remaining $J>0$ components. 

For the half-filled $6\times6$ Fermi--Hubbard model,
we first perform one particle-number projection
using the generator
$G=36-\hat{N}_e$, where
$\hat{N}_e=\sum_{i,\sigma}(1-Z_{i\sigma})/2$.
We subsequently apply the spin-projection circuit
illustrated in Fig.~3 to suppress the remaining
$J>0$ components.

For the resource estimates in Table~II, we assume
16 applications of the $J_z=0$ filter and 15
intervening spin-rotation layers
$R_{XY}(\pi/2)$.
Each filter uses six evolution angles
$\tau_n=\pi/2^n$, with $n=1,\ldots,6$,
and applies opposite rotations
$R_z(\mp\tau_n/2)$ to the spin-up and spin-down
orbitals, respectively.
Each spin-rotation layer acts on 36 pairs of
orbitals belonging to the same lattice site.

We perform the symmetry projection using the
site-interleaved Jordan--Wigner encoding before
mapping the accepted state to the Derby--Klassen
compact encoding for controlled time evolution.
The one-time encoding cost is excluded from the
reported online runtime.

\subsubsection{Controlled time evolution}

After an accepted projection, we reuse the ancilla register for QPE.
We prepare seven phase qubits in $\lvert+\rangle^{\otimes7}$ and use
qubit $k$ to control $U^{2^k}$, $k=0,\ldots,6$.
With base evolution time $t_0=\pi/32$ and Trotter step
$\delta t=\pi/2048$, one application of $U$ takes 64 steps, for a
total of $64(2^7-1)=8{,}128$ controlled steps. In the fanout schedule,
the GHZ register remains attached throughout each controlled power.
Figure~\ref{fig:layout_BB} identifies a BB block by a
Greek letter and a logical lane within it by a subscript. A
transversal CNOT couples corresponding lanes of two blocks. The serial
BB circuit uses native logical Pauli measurements to execute one
controlled interaction at a time. In the fanout circuit, when a
bond joins different lanes, we teleport the participating block
through a permutation Choi state to align them. The teleportation
carries every live lane to the output block, including spectators.

\textit{Heisenberg exchange.}
In Fig.~\ref{fig:layout_BB}(a), the first-order step
visits the horizontal-odd, vertical-odd, horizontal-even, and
vertical-even matchings, with 18, 18, 12, and 12 bonds, respectively.
Within each matching we apply the $XX$, $YY$, and $ZZ$ rotations in
turn. For a controlled $R_{ZZ}(\theta)=\exp(-i\theta Z_uZ_v/2)$,
a CNOT from $u$ to $v$ computes the bond parity. We apply a
controlled $R_z(\theta)$ to $v$ and repeat the CNOT to uncompute
the parity. The controlled rotation uses two control--target CNOTs
and two elementary rotations with angles $+\theta/2$ and $-\theta/2$.
Single-qubit basis changes give the $XX$ and $YY$ circuits.

The odd bonds already occupy matching lanes. On horizontal-even
bonds we apply $P_h$ to blocks $\beta,\delta$. On vertical-even bonds
we apply $P_v$ to $\gamma,\delta$. For example, $P_h$ moves the spin
in $\beta_3$ to lane 2 so that it can interact with $\alpha_2$.
After the rotation, we uncompute the parity and undo any basis
change. A fresh Choi state for $P_h^{-1}$ then returns the spin to
$\beta_3$. The vertical bond $\alpha_7\gamma_2$ follows the same
sequence with $P_v(2)=7$. The estimate charges this round trip for
each Pauli axis of each even matching, giving 12 permutation layers
per step. 

Consistent with the Hamiltonian defined in
Eq.~\eqref{eq:heisenberg_xxx}, we consider an
exchange coupling of $\mathcal{J}=-2$ and a vanishing
longitudinal magnetic field, $h=0$. Consequently,
each first-order Trotter step consists exclusively
of nearest-neighbor exchange interactions.

For a Trotter step of $\delta t=\pi/2048$, each
two-qubit exchange interaction is implemented as
\begin{equation}
    e^{-i2\delta t P_uP_v}
    = R_{PP}(4\delta t),
\end{equation}
where $P\in\{X,Y,Z\}$. The corresponding controlled
rotation is decomposed into two elementary
single-qubit rotations with angles
$\pm 2\delta t=\pm\pi/1024$.

The open $6\times6$ lattice contains 60
nearest-neighbor bonds, each contributing three
Pauli interactions. Therefore, each controlled
Trotter step requires 180 controlled two-qubit
rotations, corresponding to 360 elementary
single-qubit rotations. With GHZ-state fanout,
these rotations can be organized into 24 parallel
rotation layers, comprising 12 layers of width 18
and 12 layers of width 12. The BB-code implementation
additionally requires 12 permutation layers per
Trotter step to align the logical qubits involved
in the even bond matchings.

\textit{Fermi--Hubbard hopping and on-site interaction.}
In Fig.~\ref{fig:layout_BB}(b), each horizontal or
vertical batch contains 15 spatial bonds in each spin sector, giving
30 spin-resolved hops. For orbitals $p, q$ of the same spin, the
encoded hopping term is
\begin{equation}
 h_{pq}=-\frac{s_{pq}t_{\mathrm{hop}}}{2}
          (X_pX_q+Y_pY_q)F_{pq},
\end{equation}
where $s_{pq}=\pm1$ is fixed by the edge orientation. A boxed face
in the figure supplies $F_{pq}=Y_f$ on horizontal hops and $X_f$ on
vertical hops. An open midpoint marks a bare bond with $F_{pq}=I$.
For example, the spin-up vertical hop from site $(2,3)$ to $(3,3)$
uses orbitals $\gamma_3,\alpha_8$ and face $\zeta_4$. The $V_L$
layout moves $\alpha_8$ and $\zeta_4$ to lane 3 of their respective
blocks. With all three operands aligned, the circuit couples the
face through a controlled $X_f$, changes the orbital basis, and
applies the two diagonal orbital rotations under GHZ control.
Each controlled rotation splits into opposite half-angle rotations
on the orbital and its GHZ ancilla, giving four concurrent elementary
rotations per hop. The circuit then undoes the orbital and face
operations.

The on-site batch $O$ pairs the spin-up and spin-down orbitals at
each of the 36 sites. We compute their $ZZ$ parity, apply the
controlled rotation, and uncompute. At half filling, the on-site
term in Eq.~\ref{eq: fh_md} is $(U/4)\sum_i Z_{i\uparrow}Z_{i\downarrow}+9U$.
We add $9U$ to the energy inferred from the centered circuit.
One second-order Trotter step visits the batches in the order
\[
 V_L,\ V_R,\ H_L,\ O,\ H_U,\ O,\ H_L,\ V_R,\ V_L .
\]
The central $H_U$ uses a full step and every other factor uses a
half step. Adjacent $V_L$ half steps fuse within a controlled power.
The on-site batch uses the incoming layout. When the next hopping
batch requires a different layout, one Choi state per changed
block implements the transition $P_{\rm next}P_{\rm current}^{-1}$.
Thus we undo each bond's basis and parity operations immediately,
and restore the home lane ordering once at the end of each controlled
power. In Table~\ref{tab: res}, cases (i) and (ii) use Clifford+$T$
for the elementary rotations. Cases (iii) and (iv) use STAR for the
small angles in controlled evolution. All four projection circuits
use Clifford+$T$.

\subsubsection{Inverse quantum Fourier transform}

After controlled evolution, both models use the same coherent
seven-qubit inverse QFT. For phase qubits Separated by \(b\) register positions, \(b=1,\ldots,6\), the controlled phase is
$\operatorname{diag}(1,1,1,e^{-i\pi/2^b})$, $b=1,\ldots,6$.
The circuit contains seven Hadamards and 21 controlled phases.
Cases (i) and (iv) execute the phases serially. Cases (ii) and (iii)
use GHZ fanout within each of the six groups of controlled phases
that share a control. We retain the Hadamard ordering between groups.
In the fanout BB circuit, a selected-Hadamard Choi state applies
$H$ to the addressed phase lane while transferring the other phase
lanes coherently. All four cases implement the inverse QFT with
Clifford+$T$ and account for bit reversal when reading out the
register.

\section{Noise Models}

Quantum systems are susceptible to interactions with their environment
and imperfections in quantum operations, which can introduce errors
and affect the accuracy of quantum algorithms. In this work, we consider depolarizing noise.

\subsection{Depolarizing Noise}
\label{sec:depolarizing}

Depolarizing noise describes a process in which a quantum state loses information through mixing with the maximally mixed state. For a single-qubit density matrix $\rho$, the depolarizing channel is defined as

\[
\mathcal{E}_{\mathrm{dep}}(\rho)
=
(1-p)\rho+p\frac{I}{2},
\]

where $p\in[0,1]$ denotes the depolarizing strength and $I$ is the single-qubit identity operator. For $p=0$, the quantum state remains unchanged, whereas for $p=1$, the state becomes maximally mixed.

An equivalent representation of the depolarizing channel in terms of Pauli operators is given by

\[
\mathcal{E}_{\mathrm{dep}}(\rho)
=
\left(1-\frac{3p}{4}\right)\rho
+
\frac{p}{4}
\left(
X\rho X+Y\rho Y+Z\rho Z
\right),
\]

where $X$, $Y$, and $Z$ are the Pauli operators.

The corresponding Kraus operators are

\[
K_0=\sqrt{1-\frac{3p}{4}}\,I,
\]

\[
K_1=\sqrt{\frac{p}{4}}\,X,\qquad
K_2=\sqrt{\frac{p}{4}}\,Y,\qquad
K_3=\sqrt{\frac{p}{4}}\,Z.
\]

The action of the channel can therefore be expressed as

\[
\mathcal{E}_{\mathrm{dep}}(\rho)
=
\sum_{i=0}^{3}K_i\rho K_i^\dagger.
\]

In an alternative parameterization, the depolarizing channel is expressed as

\[
\mathcal{E}_{\mathrm{dep}}(\rho)
=
(1-p_{\mathrm{P}})\rho
+
\frac{p_{\mathrm{P}}}{3}
\left(
X\rho X+Y\rho Y+Z\rho Z
\right),
\]

where $p_{\mathrm{P}}$ denotes the total probability of applying a non-identity Pauli error. The two parameterizations are equivalent under the relation

\[
p_{\mathrm{P}}=\frac{3p}{4}.
\]

Throughout this work, we adopt the maximally mixed state convention so that the depolarizing
parameter $p$ is consistent with that used in the numerical simulations.

In the Bloch-sphere representation, the depolarizing channel transforms the Bloch vector according to

\[
\vec{r}\,'=(1-p)\vec{r}.
\]

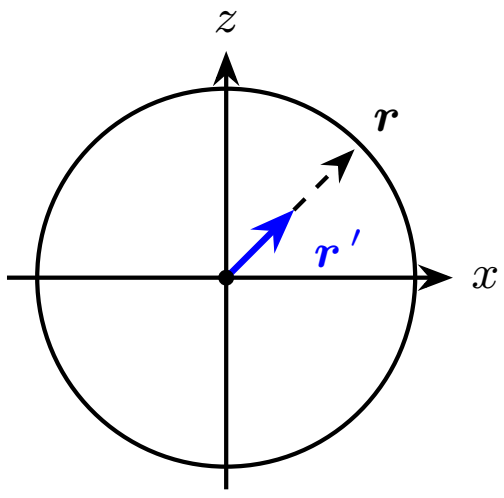
\begin{figure}[H]
\centering
\begin{tikzpicture}[scale=1.0,>=Stealth]

    \draw[thick] (0,0) circle (1.25);

    \draw[->,thick] (-1.45,0) -- (1.5,0)
        node[right] {$x$};
    \draw[->,thick] (0,-1.4) -- (0,1.5)
        node[above] {$z$};

    \draw[->,thick,dashed]
        (0,0) -- (0.85,0.85)
        node[above right] {$\vec r$};

    \draw[->,very thick,blue]
        (0,0) -- (0.45,0.45)
        node[below right] {$\vec r\,'$};

    \fill (0,0) circle (1.5pt);

\end{tikzpicture}
\caption{Schematic Bloch-sphere representation of depolarizing noise,
which maps the Bloch vector $\vec r$ to $\vec r\,'=(1-p)\vec r$,
uniformly reducing its magnitude while preserving its direction.
The dashed and solid arrows represent the initial and noisy Bloch
vectors, respectively.}
\label{fig:noise_bloch}
\end{figure}

Thus, depolarizing noise uniformly reduces the magnitude of the Bloch vector while preserving
its direction for $0\leq p<1$. At $p=1$, the Bloch vector vanishes, corresponding to the maximally mixed state, as illustrated in Fig.~\ref{fig:noise_bloch}.

\subsection{Noise Application in Quantum Phase Estimation}

We apply the single-qubit depolarizing channel defined
in Sec.~D\,1 independently to the estimation qubits
following each controlled time-evolution operation.
We distinguish between the depolarizing strength $p$
of the active estimation qubit and the depolarizing
strength $q$ of the idle estimation qubits.

In standard QPE, all $m$ estimation qubits are prepared
at the beginning of the circuit and retained until the
inverse quantum Fourier transform. Each estimation
qubit participates in one controlled time-evolution
operation and remains idle during the remaining $m-1$
operations. Since each application of the depolarizing
channel reduces the magnitude of the Bloch vector by
a factor of $1-p$ or $1-q$, the resulting interference
visibility is
\begin{equation}
    v_{\mathrm{QPE}}
    = (1-p)(1-q)^{m-1}.
\end{equation}

In IQPE, a single ancilla is prepared and measured
during each iteration. The corresponding interference
visibility is therefore
\begin{equation}
    v_{\mathrm{IQPE}} = 1-p.
\end{equation}

For an eigenstate of the Trotterized time-evolution
operator with eigenvalue $e^{2\pi i\theta}$, the
probability of obtaining the measurement outcome
$y\in\{0,\ldots,2^m-1\}$ is
\begin{equation}
    P(y|\theta)
    =
    \prod_{k=0}^{m-1}
    \frac{
    1+v\cos\left[
    2\pi 2^k\left(\theta-\frac{y}{2^m}\right)
    \right]
    }{2},
\end{equation}
where $v$ is the corresponding interference visibility.
For IQPE, the same expression is obtained by multiplying
the conditional measurement probabilities associated
with each iteration, including the classical phase
corrections determined by the previously measured bits.

For an arbitrary input state
\begin{equation}
    |\psi\rangle = \sum_j c_j |u_j\rangle,
\end{equation}
where $|u_j\rangle$ are orthonormal eigenstates of the
Trotterized time-evolution operator with eigenphases
$\theta_j$, the output probability distribution is
\begin{equation}
    P(y) = \sum_j |c_j|^2 P(y|\theta_j).
\end{equation}
Since the noise acts exclusively on the estimation
register, the controlled time-evolution operations
preserve the eigenspaces of the system register.

When $q=0$, the interference visibilities of QPE and
IQPE coincide, yielding identical output probability
distributions for any input state. For $q>0$, the
additional factor $(1-q)^{m-1}$ suppresses the
interference visibility of standard QPE.

For the numerical simulations in
Fig.~\ref{fig:phase_noise}, we use $m=10$ estimation
bits and obtain the eigenphases and orthonormal
eigenvectors using a complex Schur decomposition.
The projected states are prepared using an initial
$M=0$ projection followed by 16 cycles of collective
$\pi/2$ spin rotations and $M=0$ projections.
For the Fermi--Hubbard model, particle-number
projection precedes the spin projections.

We vary $p$ from $0$ to $0.10$ in increments of
$0.005$ at $q=0$, and vary $q$ from $0$ to $0.05$
in increments of $0.0025$ at $p=0.05$. The probability
distributions are evaluated directly without finite-shot
sampling. Each controlled time-evolution block is
assigned the same depolarizing strength, independently
of its physical duration.
\bibliography{Refs}

\end{document}